\let\SavedKernelLabel\label
\documentclass[aps,pre,reprint,superscriptaddress,amsmath,amssymb]{revtex4-2}
\usepackage[letterpaper,margin=0.75in,columnsep=0.25in]{geometry}
\usepackage[T1]{fontenc}
\usepackage{cancel}
\usepackage[utf8]{inputenc}
\usepackage{lmodern}
\usepackage{amsmath,amssymb,bm,mathtools}
\usepackage{graphicx,xcolor,tikz}
\usetikzlibrary{arrows.meta,calc}
\usepackage{comment}
\usepackage{algpseudocode}
\makeatletter
\let\label\SavedKernelLabel
\let\ltx@label\label
\makeatother
\usepackage[colorlinks=true,citecolor=blue,linkcolor=blue,urlcolor=blue]{hyperref}
\hypersetup{pdftitle={Phase transitions in deductive reasoning: the Sudoku problem on random graphs},pdfsubject={Extended manuscript draft}}
\graphicspath{{figures/}{main/figure/}}
\newcommand{\indi}{\mathbb{I}}
\newcommand{\Eq}[1]{Eq.~\eqref{#1}}
\newcommand{\mL}{\mathcal L}
\newcommand{\mR}{\mathcal R}
\newcommand{\mM}{\mathcal M}
\newcommand{\mP}{\mathcal P}
\renewcommand{\L}{L}
\newcommand{\E}{E}
\newcommand{\B}{B}
\newcommand{\X}{X}
\newcommand{\Y}{Y}
\newcommand{\Ts}{H^{(1)}}
\newcommand{\Tss}{H^{(2)}}
\newcommand{\Tsss}{H^{(3)}}
\newcommand{\Tssss}{H^{(4)}}
\newcommand{\Th}{H}

\newcommand{\Sp}{(V_{\rm hint}',\{x_i\}_{i\in V_{\rm hint}'})}
\newcommand{\So}{(V_{\rm hint},\{x_i\}_{i\in V_{\rm hint}})}
\newcommand{\Tsp}{T(G,V_{\rm hint}',\{x_i\}_{i\in V_{\rm hint}'})}

\newcommand{\papertitle}{Phase transitions in depth of deductive reasoning: \\ The Sudoku problem on random graphs}
\newcommand{\paperabstract}{%
How does the depth of a reasoning process depend on the information available to solve a problem? 
We study a Sudoku-like problem on sparse random graphs of $N$ vertices, where all available deductions are applied synchronously and the number $T$ of rounds defines the reasoning depth. 
For typical instances, lowering the hint density can produce a sharp transition from a shallow reasoning regime with $T\sim\log N$ to a deep reasoning regime with $T$ growing much faster. A backtracking dynamical cavity analysis locates the transition and yields the distribution of rescaled deduction times. Imposing a small reasoning depth, we find shallow trajectories even at hint densities where typical trajectories are deep, showing that reasoning depth depends strongly on how the available information is arranged.
These results provide a statistical-physics perspective on reasoning depth as a computational resource. The analyzed puzzles may offer a controlled setting for investigating how AI systems use intermediate deductions and supplied hints, including under a limited reasoning budget.
}

\definecolor{Lblue}{RGB}{70,145,210}
\definecolor{Rred}{RGB}{225,90,80}
\tikzset{
doodle/.style={
x=.175\linewidth,
y=.175\linewidth,
>=Stealth,
line cap=round,
line join=round
},
doodletitle/.style={
font=\fontsize{8}{9}\selectfont
},
doodlelabel/.style={
font=\fontsize{7}{8}\selectfont
}
}
\newcommand{\DoodleManifolds}{%
\path[use as bounding box] (0,0) rectangle (5.7,3.05);
\filldraw[
fill=Lblue!35,
draw=Lblue!80!black,
opacity=0.55,
line width=0.7pt
]
(0.35,0.35) --
(0.15,2.00) --
(1.15,2.25) --
(1.35,0.60) --
cycle;
\filldraw[
fill=Rred!35,
draw=Rred!80!black,
opacity=0.55,
line width=0.7pt
]
(4.25,0.55) --
(4.45,2.20) --
(5.45,1.95) --
(5.25,0.30) --
cycle;
\node[doodlelabel] at (0.75,2.52) {$\mathcal L$};
\node[doodlelabel] at (4.85,2.20) {$\mathcal R$};
\fill[Lblue!90!black] (1.10,1.20) circle (1.8pt);
\node[doodlelabel,anchor=west] at (1.50,1.10) {$S_t$};
\fill[Rred!90!black] (4.52,1.18) circle (1.8pt);
}
\newcommand{\FastDoodle}{%
\begin{tikzpicture}[doodle]
\DoodleManifolds
\coordinate (Saddle) at (2.85,1.20);
\fill[black] (Saddle) circle (2.4pt);
\node[
doodlelabel,
anchor=south west,
inner sep=2pt
] at ($(Saddle)+(0.08,0.06)$)
{Saddle};
\draw[
black,
dashed,
line width=0.95pt,
->,
shorten >=2pt
]
(1.12,1.20)
.. controls (1.70,1.62) and (2.28,1.50) ..
(Saddle);
\draw[
black,
dashed,
line width=0.95pt,
->,
shorten <=2pt,
shorten >=2pt
]
(Saddle)
.. controls (3.45,0.88) and (4.00,0.98) ..
(4.52,1.18);
\end{tikzpicture}%
}
\newcommand{\MarginalDoodle}{%
\begin{tikzpicture}[doodle]
\DoodleManifolds
\draw[
black,
dashed,
line width=0.95pt,
->,
shorten >=2pt
]
(1.12,1.20)
.. controls (1.35,1.42) and (1.55,1.58) ..
(1.75,1.66);
\draw[
black,
line width=1.15pt,
->,
shorten <=1pt,
shorten >=2pt
]
(1.75,1.66)
.. controls (2.35,1.98) and (3.35,1.92) ..
(4.05,1.48);
\draw[
black,
dashed,
line width=0.95pt,
->,
shorten <=1pt,
shorten >=2pt
]
(4.05,1.48)
.. controls (4.25,1.36) and (4.40,1.25) ..
(4.52,1.18);
\node[doodlelabel] at (2.85,2.02)
{$\chi=1$};
\end{tikzpicture}%
}
\newcommand{\MixedDoodle}{%
\begin{tikzpicture}[doodle]
\DoodleManifolds
\draw[
black,
dashed,
line width=0.95pt,
->,
shorten >=2pt
]
(1.12,1.20)
.. controls (1.35,1.42) and (1.55,1.58) ..
(1.75,1.66);
\draw[
black,
line width=1.15pt,
->,
shorten <=1pt,
shorten >=2pt
]
(1.75,1.66)
.. controls (2.15,1.92) and (2.55,1.92) ..
(2.90,1.72);
\node[doodlelabel] at (2.35,1.98)
{$\chi=1$};
\coordinate (Saddle) at (3.35,1.48);
\fill[black] (Saddle) circle (2.4pt);
\node[
doodlelabel,
anchor=south west,
inner sep=2pt
] at ($(Saddle)+(0.08,0.06)$)
{Saddle};
\draw[
black,
dashed,
line width=0.95pt,
->,
shorten <=1pt,
shorten >=2pt
]
(2.90,1.72)
.. controls (3.05,1.66) and (3.20,1.56) ..
(Saddle);
\draw[
black,
dashed,
line width=0.95pt,
->,
shorten <=1pt,
shorten >=2pt
]
(Saddle)
.. controls (3.75,1.28) and (4.10,1.12) ..
(4.52,1.18);
\end{tikzpicture}%
}

\usepackage{etoolbox}
\makeatletter
\patchcmd{\@bibdataout@aps}{author="08"}{author="48"}{}{}
\makeatother

\begin{document}

\title{\papertitle}

\author{Nil Fajas Descamps}
\thanks{These authors contributed equally to this work.}

\author{C\'edric Koller}
\thanks{These authors contributed equally to this work.}

\author{Dario Sergo}
\thanks{These authors contributed equally to this work.}
\affiliation{Statistical Physics of Computation Laboratory,
\'Ecole Polytechnique F\'ed\'erale de Lausanne (EPFL)}

\author{O. Duranthon}
\affiliation{Statistical Physics of Computation Laboratory,
\'Ecole Polytechnique F\'ed\'erale de Lausanne (EPFL)}
\affiliation{Department of Mathematics and Computer Science, University of Basel}

\author{Lenka Zdeborov\'a}

\affiliation{Statistical Physics of Computation Laboratory,
\'Ecole Polytechnique F\'ed\'erale de Lausanne (EPFL)}

\begin{abstract}
\paperabstract
\end{abstract}
\maketitle

\section{Introduction}\label{sec:introduction}
Advances in AI-driven mathematical reasoning call for a quantitative understanding of how reasoning proceeds.
This motivates studying tasks that require reasoning but are much simpler than advanced mathematics. Puzzles such as Sudoku provide a natural setting for studying reasoning in a simplified context. In Sudoku, the player starts with a grid with some cells already filled in as initial hints and needs to deduce the values of the remaining cells in order to obtain the unique solution of the puzzle. Reaching this solution requires a sequence of intermediate deductions~\cite{simon1971human,johnson1999deductive}. Filling one cell can make it possible to fill another, which in turn enables a further deduction. Some deductions can be made independently and at the same time, while others must wait for earlier ones. In this work, we will call reasoning depth the number of successive rounds needed to reach the solution when all available deductions are performed in parallel. We will explore the parameters that control this depth and show how it can exhibit a phase transition. 

Understanding how many steps a reasoning process requires has become particularly relevant with the development of chain-of-thought (CoT) reasoning in large language models (LLMs) \cite{merrill2023expressive,li2024chain}. CoT allows models to generate intermediate steps before producing an answer, extending the range of problems accessible to Transformer architectures \cite{merrill2023expressive,li2024chain}. The number of intermediate steps is therefore an important computational resource. Yet, the length of a generated reasoning trace is not determined by the task alone: different models may produce different reasoning lengths for the same problem, and longer traces do not necessarily improve accuracy \cite{su2025underthinking,takanami2026solvable,xu2025chain,lee2025well}. This motivates introducing a controlled setting for studying reasoning in which the inference rule is fixed, every intermediate deduction has an unambiguous meaning, and reasoning depth can thus be defined naturally.

To this end, we study a random-graph version of Sudoku. The puzzle is defined over a random graph, each node can take one of $q$ colors, and neighboring nodes must have distinct colors. The colors of some nodes are initially revealed as hints, in a way that is compatible with a unique global coloring. This problem has already been studied in graph theory, with particular attention to the minimum number of hints needed to uniquely determine a full coloring \cite{mahmoodian1997defining,mahmoodian1998defining,mahmoodian1999defining,mozhdeh2005defining,harary2007computational,cooper2014critical,maria2023sudoku,cambie2024bounds,nair2025k, dippel2025playing}. Here we will instead focus on the properties of the reasoning procedure used to deduce the full coloring.

\begin{figure}[t]
    \centering
    \includegraphics[width=\linewidth]{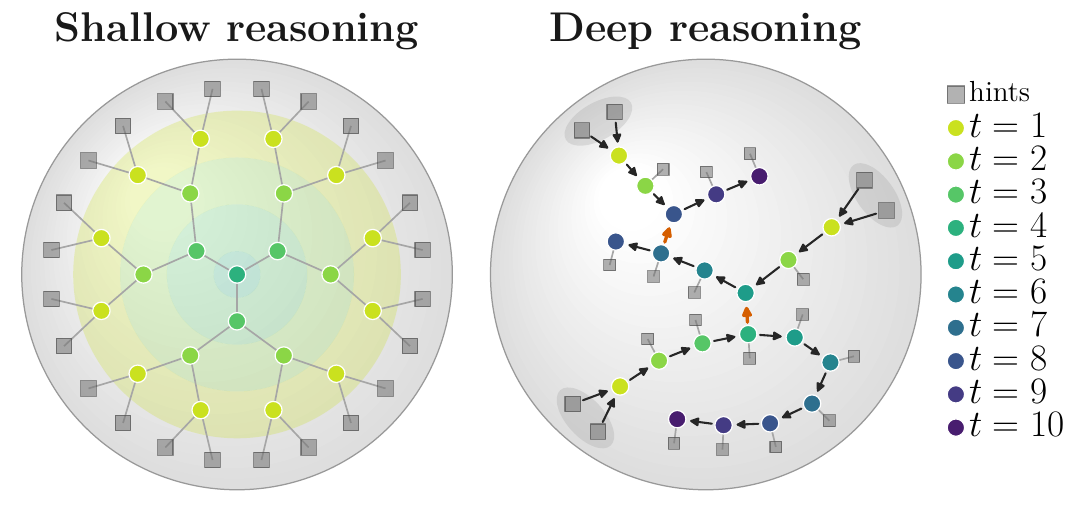}
 \caption{\textbf{Graphical representation of shallow and deep reasoning in Sudokus.}
Gray squares denote nodes whose colors are initially known (i.e., hints), while circles denote nodes whose colors are eventually deduced. $t$ indicates the deduction time.
In a shallow reasoning regime (left), deductions propagate rapidly, and many nodes are deduced at the same time.
In a deep regime (right), information propagates through long chains of dependent deductions, as new deductions become possible only after earlier ones have been made.
Arrows indicate deduction dependencies. The deduction rule is identical in both cases and is described in Section~\ref{sec: sampling sudokus on a random graph}.}
    \label{fig:cartoon}
\end{figure}

In particular, in Section~\ref{sec: sampling sudokus on a random graph} we conduct numerical experiments to investigate how the initial information shapes the depth of the deductions needed to solve the puzzle, and show that the same underlying problem can require shallow or deep reasoning depending on the number and arrangement of hints. In the \textit{deep reasoning regime}, relatively few deductions can be made at each round, as new deductions become possible only after earlier ones have been made. Determining the full coloring thus requires many successive rounds of deduction, making progress slow. In the \textit{shallow reasoning regime}, many deductions can be made independently and simultaneously at each round, allowing the full coloring to be determined much faster. We define this distinction precisely in the next section and illustrate these two deduction patterns schematically in Figure~\ref{fig:cartoon}.

We then provide in Section~\ref{sec:Analytical results} a statistical-physics description of typical Sudokus on random graphs. We obtain this description by applying and extending the methods developed in \cite{guggiola2015contagious,braunstein2016large} to perform a large-time analysis of the backtracking dynamical cavity equations \cite{behrens2023backtracking}, which are used to characterize this ensemble.

Finally, in Section~\ref{sec:finite_depth}, we investigate Sudokus that can be solved within a restricted reasoning depth. We show that such Sudokus exist even in settings where reasoning is typically deep, and investigate how they can be constructed. We then discuss their potential relevance for studying reasoning models under a limited reasoning budget.

\begin{figure*}[t]
\centering
\includegraphics[width=\linewidth]{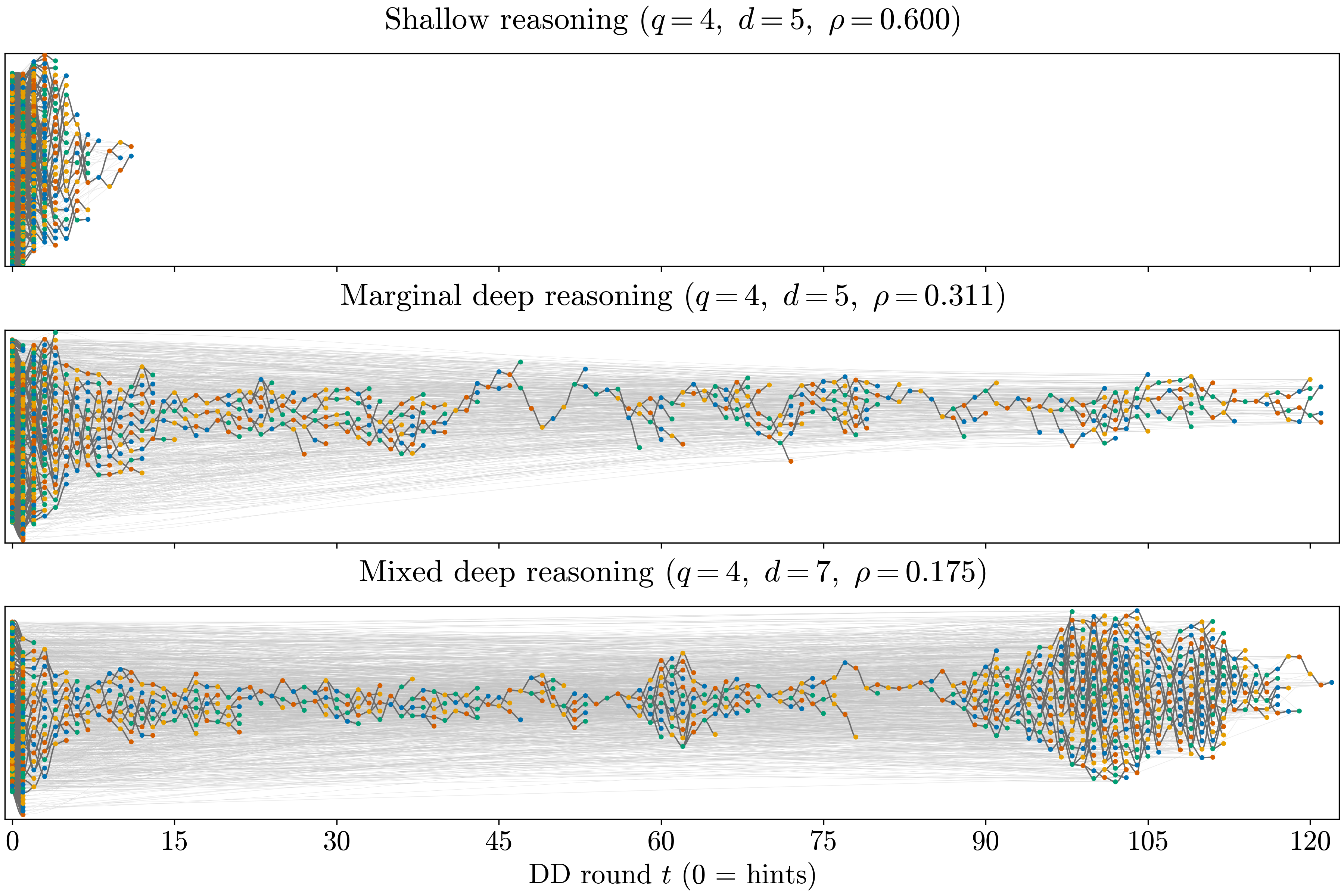}
\caption{ \textbf{Graphical representation of direct deduction.}
We show how direct deduction proceeds on greedily designed Sudokus with $N\approx 10^3$, at hint densities corresponding to the shallow reasoning regime (top) and the deep reasoning regime (center and bottom).
Each plotted dot corresponds to a node of the graph. Its horizontal position is the time $t$ at which its color becomes known ($t=0$ for hints), and its vertical position is arbitrary. Dot colors represent the colors of the nodes in the solution. At the end of the process, the full coloring is determined.
Lines between dots represent edges of the graph, and we highlight in dark gray those connecting two nodes deduced in consecutive rounds: an edge $(i,j)$ is dark gray if $t_j=t_i+1$, and light gray if $t_j>t_i+1$. 
We observe that in the shallow regime (top panel), the full coloring is determined in very few rounds, while in the deep reasoning regime (center and bottom), deductions propagate slowly through a long chain. However, two different behaviors can be observed within the deep regime depending on $q$ and $d$. In the middle panel ($q=4$, $d=5$), after an initial burst, all subsequent deductions proceed slowly. We call this the marginal deep regime. In contrast, in the bottom panel ($q=4$, $d=7$), a final burst of deductions occurs at the very end of the process. We call this the mixed deep regime. We characterize these different behaviors analytically in Section~\ref{sec:Analytical results}. 
}
\label{fig:DD_visualization}
\end{figure*}

\section{Empirical Phase Transition in Reasoning Depth in Random Sudokus}
\label{sec: sampling sudokus on a random graph}

\begin{figure*}[!t]
\centering
\includegraphics[width=0.85\linewidth]{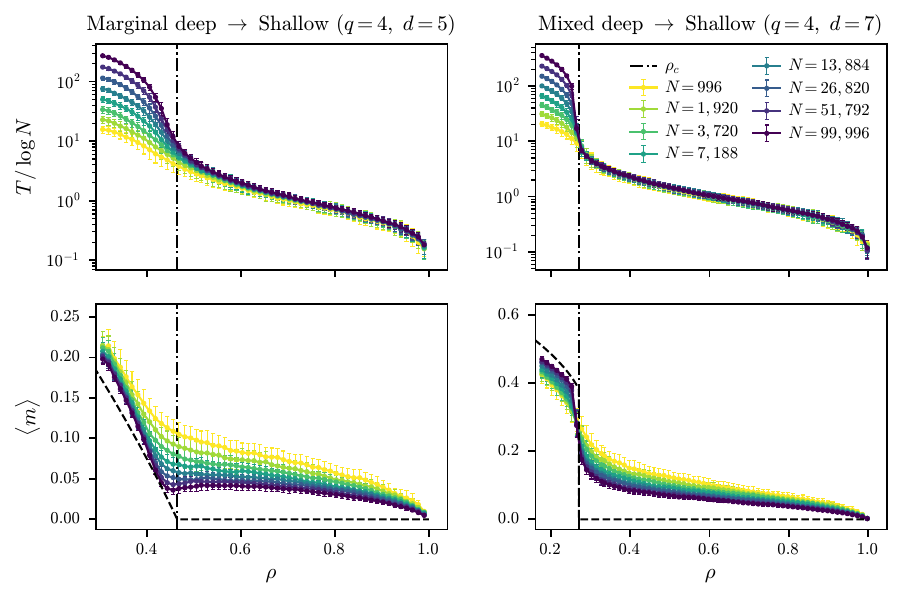}
\caption{\textbf{Reasoning depth and seriality.}
Observables measured on greedily designed Sudokus as functions of the hint density $\rho$, with $(q,d)=(4,5)$ in the left column and $(q,d)=(4,7)$ in the right column.
\textit{(Top row)} Rescaled reasoning depth $T/\log N$ for increasing system sizes $N$. The vertical dashed line marks the critical hint density $\rho_{\rm c}$ predicted in Section~\ref{sec:Analytical results}. The rescaling collapses the curves for $\rho_{\rm c}<\rho<1$.
\textit{(Bottom row)} Seriality order parameter $\langle m\rangle$, computed for each instance using its own reasoning depth $T$. The dashed curves show the $N\to\infty$ predictions for thermodynamically typical Sudokus from Section~\ref{sec:Analytical results}. The seriality changes continuously at the transition from marginal deep to shallow reasoning for $(q,d)=(4,5)$, and discontinuously at the transition from mixed deep to shallow reasoning for $(q,d)=(4,7)$.
Points show the mean and error bars the standard deviation over $n=72$ Sudoku instances.}
\label{fig:observables}
\end{figure*}

\textbf{Sudokus as a minimal model to study reasoning depth.}
We start by defining the precise setting that we will consider throughout this work. We consider a random $d-$regular graph $G=(V,E)$ with $N$ vertices and a subset $V_{\textrm{hint}}\subset V$ of nodes that we call hints. Each node in $V_{\rm hint}$ is assigned one of $q$ possible colors, which we denote by $x_i\in\{1,\dots, q\}$.  We call $\rho=\left|V_{\textrm{hint}}\right|/N$ the \textit{hint density}. A Sudoku is then a triplet $(G, V_{\textrm{hint}}, \{x_i\}_{i\in V_{\textrm{hint}}})$ such that the hints induce a unique proper $q-$coloring on the whole graph (i.e., a coloring in which no neighboring nodes have the same color). We will denote this (unique) global coloring as $\{x_i\}_{i\in V}$. 
We will restrict our attention solely to Sudokus which can be solved through a fixed \textit{direct-deduction} (DD) reasoning procedure. At each step, this procedure simultaneously assigns a color to every uncolored node whose neighbors display $q-1$ distinct colors (leaving only one possible choice). Newly deduced colors then provide the information needed for subsequent deductions, and the process continues until the full coloring is recovered. 

We note that the problem of finding a partial coloring that uniquely determines a global coloring has a long history in graph theory~\cite{farr1994problems,mahmoodian1997defining,mahmoodian1999defining,mozhdeh2005defining,cambie2024bounds,mahmoodian1998defining,farr2026forced}. In this literature, a set of hints $V_{\rm hint}$ that, together with their assigned colors, uniquely determines the global coloring of a graph is called a \textit{defining set}. A local deduction rule equivalent to DD was also introduced in this context~\cite{farr1994problems}, and a defining set from which the full coloring can be recovered by iterating this rule is called a \textit{strong defining set}~\cite{mahmoodian1999defining,mozhdeh2005defining}. Additionally, the minimum number of hints needed to uniquely determine a full coloring is called a ``defining'' \cite{mahmoodian1997defining} or ``Sudoku number'' \cite{maria2023sudoku,nair2025k} of the graph.

Given this procedure, we define the reasoning depth as the number of DD rounds, denoted by $T$, required to reconstruct the full coloring. Throughout, we will denote by $t_i$ the DD round at which node $i$ is colored, meaning that $T=\max_i t_i$. We use the convention that $t_i=0$ if node $i$ is a hint. The DD rule can be formulated in terms of the $t_i$ as follows: node $i$ is deduced at time $t_i$ if and only if $q-1$ colors different from $x_i$ appear among its neighbors by time $t_i-1$ but not yet at time $t_i-2$. 
We stress that in  DD all the available color deductions are performed in parallel at each round. The reasoning depth~$T$ depends on the Sudoku instance $(G,V_{\rm hint},\{x_i\}_{i\in V_{\rm hint}})$, but for notational simplicity we leave this dependence implicit. We will first investigate how $T$ scales with the system size $N$ and how it changes across different Sudoku instances as a function of the hint density $\rho$. 

The connection to mathematical reasoning can be expressed through the following analogy. The full coloring plays the role of a complete proof, while the initial hints represent axioms and previously established lemmas. The graph and its coloring constraints model the underlying structure of mathematics, specifying the relations through which known facts can imply new ones. The direct deduction procedure then aims to reconstruct the proof from the known facts by establishing intermediate results that become premises for subsequent deductions. Even when the graph and the final coloring remain fixed, changing which facts are initially available can change which deductions proceed in parallel and which must wait for intermediate results. This idea is developed more formally and in a more general setting in~\cite{barkeshli2026artificial}, where the deductive structure of a formal system is represented by a hypergraph in which each directed hyper-edge connects the premises of a deduction to its conclusions. 
More broadly, the idea that graph coloring can be used as a model for computation has also been explored in~\cite{daneshgar2013function}, where it was shown that any finite computation can be implemented through a procedure closely related to direct deduction.

\textbf{Designing Sudokus through a greedy scheme.} To generate specific Sudoku instances, we first draw (uniformly at random) a $d-$regular graph and construct a  \textit{fall \(q-\)coloring}, defined as a proper coloring in which every vertex has at least one neighbor of each of the other $q-1$ colors \cite{dunbar2000fall}. We select fall colorings so that every vertex can a priori be deduced by DD, since vertices whose neighbors display fewer than $q-1$ distinct colors must necessarily be revealed as hints. The fall $q-$colorings are constructed with a reinforced Belief-Propagation algorithm (see Appendix~\ref{app:colorings} for details). To design the Sudoku instance we start from all vertices revealed. 
We consider each vertex in turn, temporarily hide its color, and leave it hidden if DD still reconstructs the full coloring; otherwise, we reveal it again. The order in which we traverse the vertices is random. This scheme produces DD-solvable Sudokus at decreasing hint density. We call this procedure \textit{greedy sampling}. 
We study alternative design methodologies in Section~\ref{sec:finite_depth} and in Appendix~\ref{app:greddy_desing}.

\textbf{Visualizing how deductions proceed.} We first illustrate in Figure~\ref{fig:DD_visualization} how direct deduction proceeds for Sudokus designed with the greedy sampling methodology, at different hint densities and values of $q$ and $d$. The figure shows the round at which each node is colored and the dependencies between successive deductions. At high hint densities, many nodes are deduced at the same time in each round, allowing Direct Deduction to quickly find the solution (this corresponds to the shallow reasoning regime). At low hint densities, the process begins with a burst of deductions, but during most of the subsequent rounds only a few new nodes are colored, so progress toward the solution is slower (this corresponds to the deep reasoning regime).

Interestingly, within the deep reasoning regime, two different types of behaviors arise at the end of the deductive process depending on the values of $q$ and $d$. For some values (illustrated by $q=4$, $d=7$ in the figure), a final burst of deductions occurs, with many nodes deduced at the very end of the process. We call this the mixed deep regime (for reasons that will be clearer later). For others, illustrated by $q=4$, $d=5$, deductions continue to proceed slowly, with only a few nodes deduced per round until the very end. We call this the marginal deep regime.  
We now turn to a more quantitative characterization of these different reasoning behaviors.

\textbf{Reasoning depth undergoes a phase transition.}
 In the top row of Figure~\ref{fig:observables} we show the reasoning depth~$T$ needed to solve greedily designed Sudokus, normalized by $\log N$, as a function of  $\rho$ for different system sizes $N$. We consider the same values of $q$ and $d$ used in Figure~\ref{fig:DD_visualization} (see Appendix~\ref{app:add_numerical_results} for other values of $q$ and $d$). 
 As the hint density is lowered below some critical value $\rho_{\rm c}$, we observe a sharp change in the scaling of the reasoning depth with $N$. Indeed, for $\rho_{\rm c}<\rho<1$ we find that $T(N)\sim \log(N)$, while for $\rho<\rho_{\rm c}$ we find that $T(N)$ grows much faster than $\log(N)$. Specifically, for the minimal $\rho$ that this greedy procedure can achieve, empirical simulations suggest that the reasoning depth is compatible with a power-law scaling $T(N)\sim N^{3/4}$ for the tested values of $d>q$ shown in Figure~\ref{fig:T_vs_N} in Appendix~\ref{app:add_numerical_results}.

\textbf{The seriality: an order parameter defining the shallow or deep regimes.}
The reasoning depth measures only the time of the last deduction, but it does not provide any information about how deductions are organized in time. The analytical theory developed in Section~\ref{sec:Analytical results} suggests the introduction of the following order parameter, which we call the \textit{seriality}, to characterize the organization of the deductions
\begin{equation}
  \langle m\rangle=\frac1N\sum_{i=1}^{N}\frac{t_i}{T}\;\in[0,1],
  \label{eq:m}
 \end{equation}
where we set $\langle m \rangle =0$ if $T=0$ (i.e., when the full coloring is provided). 
The seriality $\langle m \rangle$ is thus the average value of the rescaled deduction time. 
The bottom row of Figure~\ref{fig:observables} shows $\langle m\rangle$ for the greedily designed Sudokus as a function of $\rho$ at different sizes $N$. For $\rho > \rho_{\rm c}$ the seriality $\langle m \rangle$ decreases as $N$ increases, while for $\rho < \rho_{\rm c}$ the seriality converges to a strictly positive value as $N$ increases. 
This means that, at the same threshold $\rho_{\rm c}$ at which  $T$ changes its scaling behavior, the seriality also undergoes a transition, and the way deductions are organized in time changes. We can thus identify $\rho_{\rm c}<\rho<1$ with shallow reasoning, while the behavior of the system for $\rho<\rho_{\rm c}$ corresponds to deep reasoning. Indeed, in the shallow reasoning regime, most nodes are deduced at early times, $t_i\ll T$, and thus $\langle m \rangle $ is small.  In the deep regime, deductions are spread throughout the interval $1\leq t\leq T$ and the seriality is positive. In other words, an extensive fraction of (non-hint) nodes needs to wait until times of order \(T\) to be deduced, and more generally deductions proceed in a highly serialized manner.

Furthermore, we observe that the two types of deep reasoning behavior (marginal  and mixed) identified in Figure~\ref{fig:DD_visualization} for different values of $q$ and $d$ are reflected in different types of transitions of the seriality at $\rho_{\rm c}$. In particular, for $q=4$, $d=5$, $\langle m\rangle$ vanishes continuously, while for $q=4$, $d=7$, $\langle m\rangle$ undergoes a discontinuous transition. We will characterize and interpret these two types of deep reasoning analytically in Section~\ref{sec:Analytical results}.

\textbf{Sudokus and Reasoning.}
These results illustrate how changing the amount of initial information (the hint density $\rho$) can substantially alter both the reasoning depth and the way deductions are organized, leading to deep or shallow reasoning even under the same fixed Direct Deduction rule. This provides a controlled complement to studies of chain-of-thought reasoning in LLMs, where prompting and reasoning strategies can lead to substantially different lengths of generated reasoning traces for the same task \cite{lee2025well,zhang2025long}.

\section{Analytical results}\label{sec:Analytical results} 

\textbf{Statistical Physics of Sudokus.}
In the previous section, we considered Sudokus designed by a specific greedy algorithm. We now look at the problem from the perspective of statistical physics. We consider a graph $G=(V,E)$ drawn uniformly at random from the ensemble of $d-$regular graphs with $N$ nodes. For a given realization of $G$, we consider Sudoku instances specified by a hint set $V_{\rm hint}$ and  partial coloring $\{x_i\}_{i\in V_{\rm hint}}$. We introduce the following micro-canonical measure over Sudokus that can be solved by Direct Deduction and have hint density $\rho$

\begin{multline}\label{eq:microcan}
\mathbb P_G\Bigl[\bigl(V_{\rm hint},\{x_i\}_{i\in V_{\rm hint}}\bigr)\Bigr]\propto \indi_{DD}\Bigl[\bigl(G,V_{\rm hint},\{x_i\}_{i\in V_{\rm hint}}\bigr)\Bigr]\\\times\indi[|V_{\rm hint}|=N\rho].
\end{multline}
Here, $\indi_{DD}$ is an indicator function equal to one if the Direct Deduction procedure, starting from the given hints, is able to reconstruct the full proper $q-$coloring of the graph $G$, and zero otherwise.

We are interested in studying this measure, and thus the associated micro-canonical ensemble, for $N\to\infty$. In this thermodynamic limit, we aim to characterize the properties of the Sudokus $\bigl(G,V_{\rm hint},\{x_i\}_{i\in V_{\rm hint}}\bigr)$ that dominate \Eq{eq:microcan} for typical realizations of the random $d-$regular graph $G$. We will refer to these as \textit{typical Sudokus}. We stress from the outset that the Sudokus designed with the greedy scheme described in the previous section do not coincide, a priori, with these typical Sudokus.
Still, we will see that the properties of the greedy-designed Sudokus seem to be close to the properties of the typical Sudokus that dominate this measure.

We also define the cumulative distribution of deduction times $\mP_N(t)$ for the typical Sudokus that dominate this measure at large $N$. It gives the probability that a node's color is known by time $t$, with $0\leq t\leq T(N)$, where $T(N)$ is the reasoning depth (i.e. the number of DD rounds needed to fully deduce a typical Sudoku). We use the same notation for the cumulative distribution of rescaled deduction times $m=t/T(N)$, denoting it by $\mP_N(m)$.

\textbf{The finite time horizon ensemble.}  
In order to make analytical progress, for a given  graph $G=(V,E)$, we restrict our attention to  Sudoku instances for which DD recovers the full coloring within a time horizon $\Th$.  Since DD is deterministic,  every such Sudoku instance on $G$ uniquely determines the sequence of deductions needed to recover the full proper $q-$coloring of the graph.  More precisely, DD assigns to each node $i\in V$ a color $x_i$ at a time $t_i\in\{0,\ldots,\Th\}$, with $t_i=0$ if  $i\in V_{\rm hint}$. Conversely, each set $\{(x_i,t_i)\}_{i=1}^N$ generated by DD uniquely identifies a Sudoku instance with hint set $V_{\rm hint}$ and partial coloring $\{x_i\}_{i\in V_{\rm hint}}$. We then introduce a Lagrange multiplier $\mu$ and define the canonical measure over  $\{(x_i,t_i)\}_{i=1}^N$
\begin{equation}\label{eq:eqmesure}
     \mathbb{P}^{(\Th)}(\{t_i,x_i\}_{i=1}^N)=\frac{\mathcal{C}(\vec{x})}{\mathcal Z^{(\Th)}} \prod_{i=1}^N e^{\mu \delta_{0,t_i}} \mathcal{A}^{(\Th)}(x_i,{x}_{j\in\partial i}, t_i,{t_{j\in\partial i}}), 
 \end{equation}
where  $\mathcal C$ enforces the coloring constraint, while $\mathcal A^{(\Th)}$  specifies the DD rule and that after $\Th$ steps everything is fully colored.
The free entropy associated with \Eq{eq:eqmesure} is defined as $\Phi(\mu)=\frac{1}{N}\log\mathcal{Z}^{(\Th)}$. The average hint density at a given $\mu$ is $\rho(\mu)=\partial_\mu\Phi(\mu)$.

\textbf{The dynamical cavity method.}
We now consider the thermodynamic limit $N\to\infty$, while keeping $q,d$ and $H$ fixed, which considerably simplifies the analysis. Indeed, in this limit the  $d-$regular random graphs are locally tree-like, and the cavity method and associated belief propagation can be applied \cite{mezard_bethe_2001,mezard2009information}. This is possible because the measure in Eq.~\eqref{eq:eqmesure} admits an edge dual factor graph representation \cite{behrens2023backtracking,behrens2024graphca}. Assuming replica symmetry, we can express the asymptotic free entropy and the observables in terms of cavity messages $\psi^{i\to j}(t_i,t_j)$. We assume that at the replica-symmetric level the problem is color symmetric, as done in the standard coloring problem \cite{zdeborova2007phase} and thus we can omit the color arguments from the messages. These messages give the cavity probability that nodes $i$ and $j$ are colored at times $t_i$ and $t_j$ in the cavity 
graph where all the edges $(jk)$ with $k\in\partial j\setminus i$ have been removed. On random regular graphs, moreover, we can take the messages to be uniform, i.e., $\psi^{i\to j}=\psi^{\to}$ for all $(i,j)$ edges of the graph. In particular, we show in Appendix~\ref{app:finiteT} that the message $\psi^{\to}(t,\tau)$ (where $t,\tau$  are two generic times) satisfies the following single-edge recursion
\begin{equation}\label{eq:mainth_uniform_messages}
\begin{aligned}
    \psi^{\to}(t,\tau)&=\frac{1}{Z^{\to }}e^{\mu\delta_{t,0}}\\ & 
    \!\sum_{\substack{\{x_k,\tau_k\}_{k=1}^{d-1}\\x_k\neq 1}}\!\mathcal A^{(\Th)}(\{x_k,
    \tau_k\}_{k=1}^{d-1}\cup t\cup \tau)\prod_{k=1}^{d-1}\psi^\to(\tau_k,t). 
\end{aligned}
\end{equation}

Furthermore, for $N\to\infty$, the realization of the graph $G$ does not matter (when $G$ is sampled at random from $d-$regular graphs), under the usual assumption that the observables of the system  concentrate around their average values (i.e. they are self-averaging). Thus, they correspond to quenched averages over the $d-$regular graph ensemble, and are representative of the values the observables take on a typical $d-$regular graph $G$.  In this limit, the entropy $s(\mu)$, which measures how many Sudokus that are fully deduced within the time horizon $\Th$ have a hint density $\rho(\mu)$, is given by $s(\mu)=\Phi(\mu)-\mu\rho(\mu)$ (see, for instance, \cite{behrens2023backtracking}). 

We will also consider the cumulative distribution $\mP^{(\Th)}(t)$ of deduction times relative to the measure in \Eq{eq:eqmesure} in the limit $N\to\infty$. This gives the probability that a node's color is known by time $t$, with $0\leq t\leq \Th$, and can be written in terms of the  messages as 
\begin{equation}
   \mP^{(\Th)}(t)\propto  \sum_{\ell=0}^t\!\sum_{\ell'=0}^{\Th} \psi^{\to}(\ell,\ell')\psi^\to (\ell',\ell),  \quad \mP^{(\Th)}(\Th)=1.
\end{equation}
Once the cumulative is determined, the seriality order parameter then follows as
\begin{equation}
    \langle m \rangle =\sum_{t=1}^{\Th}t\frac{\mP^{(\Th)}(t)-\mP^{(\Th)}(t-1)}{\Th}.
\end{equation}

\textbf{Simplifying the single-edge recursion.}
For any finite $\Th$, solving the recursion in \Eq{eq:mainth_uniform_messages} would require solving self-consistently a system of  $(\Th+1)\times(\Th+1)$ equations (one for each $t,\tau$ pair). Nevertheless, the problem can be simplified by introducing the two variables $\Y_t=\sum_{\ell=0}^{\Th}\psi(\ell,t)$ and $\X_t=\sum_{\ell=0}^{t}\psi(\ell,t)$, in terms of which all quantities of interest can be expressed.

This reparameterization of the messages is motivated by the fact that $\X_t$ and $\Y_t$ can be shown to define a dynamical system in which the value of $\X_{t+1}$ depends on the values of $\Y_{t+1}, \X_t$ and $\X_{t-1}$, while $\Y_{t-1}$ depends on $\Y_t, \Y_{t+1}$ and $\X_{t-1}$. We show in Appendix~\ref{app:finiteT} that this dynamical system is
\begin{equation}
\begin{aligned}\label{eq:system}
    \X_{t+1}
    &= \X_{t}
    + A\Bigl[
        f(\X_t ,\Y_{t+1})
        - f(\X_{t-1},\Y_{t+1})
    \Bigr],\\
    \Y_{t-1}
    &= \Y_t
    + A\Bigl[
        h(\X_{t-1},\Y_{t})
        - h(\X_{t-1},\Y_{t+1})
    \Bigr],
\end{aligned}
\end{equation}
for $1 \leq t\leq {\Th}-1$, with boundary conditions
\begin{equation}
\begin{aligned}\label{eq:boundary}
    \X_0
    &= A e^\mu \bigl[(q-1)\Y_0\bigr]^{d-1},
    \qquad
    \Y_{\Th} = \X_{\Th}, \\
    \X_1&= \X_0 + A f(\X_0,\Y_1),\\
    \Y_{{\Th}-1}&= \Y_{\Th} + A h(\X_{{\Th}-1},\Y_{\Th}).
\end{aligned}
\end{equation}
The functions $f$ and $h$ are  homogeneous polynomials,
\begin{equation}
\begin{aligned}
    f(x,y)&=\sum_{c=0}^{q-1}\binom{q-1}{c}(-1)^c[(q-1)y-cx]^{d-1},\\
    h(x,y)&=\sum_{c=0}^{q-2}\binom{q-2}{c}(-1)^c[(q-1)y-cx]^{d-1}-f(x,y)
    \end{aligned}
\end{equation}
which satisfy the identity $\partial_x f(x,y)=\partial_y h(x,y)$,  while the constant $A=\frac 1{Z^{\to}}$ is instead the message normalization.
We notice that the system in \Eq{eq:system}, together with the boundary conditions in \Eq{eq:boundary}, constitutes a \textit{shooting problem} (see for instance \cite{ascher1995numerical}), as determining $\X_t$ and $\Y_t$ for every $t$ is equivalent to finding the initial conditions $\Y_0$ and $\Y_1$ so that in $\Th-1$ steps of the dynamics in \Eq{eq:system} the boundary conditions \Eq{eq:boundary} are met.  

The free entropy $\Phi(\mu)$ is then given by
\begin{equation}
\begin{aligned}
\Phi(\mu)&=\ln Z_{\rm fac}-\frac d2\ln Z_{\rm var}\\
Z_{\rm var} &= q(q-1)\Biggl\{2\sum_{\ell=0}^{\Th}\Y_\ell(\X_\ell-\X_{\ell-1})-\bigl(\X_{\Th}\bigr)^2\Biggr\},\\
Z_{\rm fac} &= q(q-1)^d e^\mu(\Y_0)^d+\\&q\sum_{t=1}^{\Th}\Bigl[W(\X_{t-1},\Y_t)-W(\X_{t-2},\Y_t)\Bigr],
\end{aligned}
\end{equation}
where $W(x,y)$ is the following polynomial
\begin{equation}
   W(x,y)=\sum_{c=0}^{q-1}\binom{q-1}{c}(-1)^c[(q-1)y-cx]^{d}.
\end{equation}
The cumulative $\mP^{(\Th)}(t)$ can also be expressed in terms of $\X_t$ and $\Y_t$ (see Appendix~\ref{app:finiteT}). In the preceding equations, we take $\X_t$ and $\Y_t$ to be zero for $t<0$.

The main benefit of this $\X_t$, $\Y_t$ reparameterization is that the system in \Eq{eq:system} can actually be solved analytically in the limit $\Th\to\infty$. To take this limit, we build on an approach that was introduced to study similar systems of equations arising in bootstrap percolation and whitening dynamics \cite{guggiola2015contagious,braunstein2016large}. This method is quite general and applies any time the system can be written as in \Eq{eq:system}, with the specific $f$ and $h$ not mattering as long as they are homogeneous functions that satisfy $\partial_x f(x,y)=\partial_y h(x,y)$. Apart from applying this method to a new problem, we extend it by determining the cumulative distribution and the seriality for $\Th\to\infty$. To do this, we will need  to expand to second order in $1/\Th$ the evolution equations in \Eq{eq:system}. We will denote the cumulative distribution in this limit as 
\begin{equation}
    \mP^{(\infty)}(\cdot)=\lim_{\Th\to\infty}\mP^{(\Th)}(\cdot).
\end{equation}
For notational simplicity, we will use this same notation for the cumulative distributions of deduction times $t$ and rescaled deduction times $m=t/\Th$, denoting them by $\mP^{(\infty)}(t)$ and $\mP^{(\infty)}(m)$, respectively. 

Before describing the $\Th\to\infty$ analysis, we recall that \Eq{eq:mainth_uniform_messages} and \Eq{eq:system} are obtained by taking $N\to\infty$ at fixed $\Th$. In Appendix~\ref{app:limits}, we argue that the entropy density associated with \Eq{eq:microcan} in the thermodynamic limit coincides with the entropy density $s(\rho)$ associated with \Eq{eq:eqmesure} when $N\to\infty$ is taken first and $\Th\to\infty$ afterward. Thus, the number of DD-solvable Sudokus at hint density $\rho$ scales as $e^{Ns(\rho)}$. We further conjecture that, in these limits, the Sudokus that dominate \Eq{eq:microcan} (i.e. the typical Sudokus) have the same properties as those that dominate \Eq{eq:eqmesure}, in analogy with previous large time analyses of similar systems~\cite{guggiola2015contagious,braunstein2016large,braunstein2016network}. In particular, this conjecture allows us to assume that $\mP^{(\infty)}\sim\mP_N$ for $N\gg1$.

\textbf{The infinite time horizon limit.}
To take the $\Th\to\infty$ limit analytically, we start by introducing the four-dimensional vector $S_t=(\X_{t-1},\X_t,\Y_t,\Y_{t+1})$. Its evolution from $t$ to $t+1$ is governed by \Eq{eq:system}, and thus $S_t$ can be viewed as the state of a discrete-time dynamical system. The boundary conditions in Eq.~\eqref{eq:boundary} constrain the initial state of $S_t$ to lie on the manifold \[
\mathcal L=(0,\X_0,\Y_0,\Y_1),
\] and the final state after ${\Th}-1$ steps to lie in the manifold 
\[
\mathcal R=(\X_{{\Th}-2},\X_{{\Th}-1},\Y_{{\Th}-1},\X_\Th).
\]
The goal is to find trajectories of $\X_t,\Y_t$ so that $S_t$ connects $\mL$ to $\mR$ in $\Th\to\infty$ steps of Eq.~\eqref{eq:system}.
Away from the boundaries and in the limit ${\Th}\to\infty$, the dynamical system admits a manifold of fixed points given by \[\mM=\{(x,x,y,y)\mid 0\le x\le y\}.\] Note that $x\le y$ is a physicality condition, since $\X_t\le\Y_t$ by definition. For each point of $\mM$, we define the linear stability parameter $\chi(x,y)=A\partial_x f(x,y)$, which controls how trajectories approach and leave the fixed point.

We now describe three possible ways (called \textit{branches}) of connecting $\mL$ to $\mR$ for ${\Th}\to\infty$, corresponding to different solutions of BP and thus different behaviors for typical Sudokus. For each choice of $q$, $d$, and $\mu$ considered here, a single one of these branches will be \textit{physical} and thus describe the system. Here, by \textit{physical} we mean that the branch satisfies a set of consistency conditions specific to that branch (we are going to call them \textit{physicality conditions}). We outline these conditions below and derive them in detail in Appendix~\ref{T_infty}. We then prove in Appendix~\ref{app:exlusivity} that the physicality conditions are mutually exclusive. These different branches will thus describe the shallow reasoning regime, and the two forms of deep reasoning regime (mixed and marginal) that we presented via the numerical experiments in Section \ref{sec: sampling sudokus on a random graph}.

\paragraph{Fast branch.} One way of connecting $\mL$ to $\mR$ is through a saddle fixed point $(x^*,x^*,y^*,y^*)$ with $\chi^*\equiv\chi(x^*,y^*)<1$. In particular, $S_t$ leaves $\mL$ and approaches the saddle along its stable manifold, remains close to the saddle for $O({\Th})$ steps, and then departs along the saddle's unstable manifold to reach $\mR$. We recall that the stable manifold of a saddle fixed point can be (informally) defined as the set of points that go to the saddle, while the unstable one as the set of points that ``depart" the saddle (see \cite{meiss2007differential} for a proper definition). 
For the fast branch to be \textit{physical}, a saddle of the kind just described must first exist and must also be \textit{dynamically accessible} from $\mL$. This means that its stable manifold must intersect the manifold $\mL$. If no such saddle is accessible from $\mL$, the fast branch is ruled out for those parameter values.

We call this the \textit{fast branch} because it corresponds to a solution of Belief Propagation characterized by having a cumulative distribution that approaches one exponentially fast. Indeed, the cumulative distribution can be shown to satisfy
\begin{equation}
    \label{eq:chi_cum}
    1-\mP^{(\infty)}(t)\propto e^{t\log\chi^*} \quad {\rm for }\quad t\gg 1.
\end{equation}
From this it follows that the average of  $m=t/{\Th}$  (the seriality) vanishes in the limit ${\Th}\to \infty$, i.e., on the fast branch 
\begin{equation}
\langle m \rangle=0 \quad\text{for}\quad \Th\to\infty.
\end{equation}

We can now see how these properties are reflected in typical Sudokus. In particular, we can estimate the reasoning depth $T(N)$ of a typical Sudoku. If the exponential decay $e^{t\log\chi^*}$ of $1-\mP^{(\infty)}(t)$ persists until only $O(1)$ nodes remain undeduced, then $e^{T(N)\log\chi^*}\sim 1/N$, giving the heuristic estimate $T(N)\sim -\log N/\log\chi^*$. Thus, in the fast branch, an extensive fraction of the vertices is deduced in the first few rounds, while the remaining fraction decays exponentially, leading to a total reasoning depth of order $\log N$. All the details to obtain the fast branch solution are provided in Appendix~\ref{app:fast}.

\paragraph{Marginal branch.}
A second branch is described by the scaling Ansatz $\X_t=x(t/{\Th})$ and $\Y_{t}=y(t/{\Th})$ for $\Th\gg1$. This corresponds to a trajectory of $S_t$ connecting $\mL$ to $\mR$ by moving for $O({\Th})$ steps along fixed points of $\mM$ characterized by $\chi(x,y)=1$, which are called marginal fixed points. Indeed, substituting this Ansatz into Eq.~\eqref{eq:system} and expanding to leading order in $1/{\Th}$ yields $\chi(x(m),y(m))=1$.
The boundary conditions in \Eq{eq:boundary} impose a discontinuity in $x(m)$ at $m=0$ and in $y(m)$ at $m=1$. 

In order for this branch to be physical $x(m)$ must be non-decreasing and $y(m)$ must be non-increasing. This follows from Eqs.~\eqref{eq:system}-\eqref{eq:boundary}, together with the fact that $h(x,y)$ is non-decreasing in $y$ at fixed $x$ and $f(x,y)$ is non-decreasing in $x$ at fixed $y$. To determine $x(m)$ and $y(m)$, we also use the relation $\dot x(m)\dot y(m)=K$, where $K<0$ is a constant. This follows from expanding $x(t/{\Th})$ and $y(t/{\Th})$ in Eq.~\eqref{eq:system} to second order in $1/{\Th}$. We can then show that all relevant quantities can be expressed in terms of $r(m)=x(m)/y(m)$. The entropy and hint density depend only on the boundary values of $r(m)$ at $m\to0,1$. To describe how deductions are distributed in time, we consider  the cumulative distribution for the rescaled deduction times $m=t/\Th$, namely $\mP^{(\infty)}(m)$.
To obtain this cumulative, the full function $r(m)$ is needed (the expression is given in Appendix~\ref{T_infty}).

We find that $\mP^{(\infty)}(m)$ is discontinuous at $m=0$, which implies that at $t=O(1)$ an extensive number of nodes are deduced.  It is instead continuous at $m=1$.

By computing the average value of $m$ with respect to $\frac{d}{dm}\mP^{(\infty)}(m)$ we then determine the seriality in this branch as  
\begin{equation}\label{eq:avgseriality}
    \langle m \rangle =\int_{0^{+}}^{1}dm\, m\frac{d\mP^{(\infty)}(m)}{dm}.
\end{equation}

\begin{figure}[t]
    \centering
    \includegraphics[width=\linewidth]{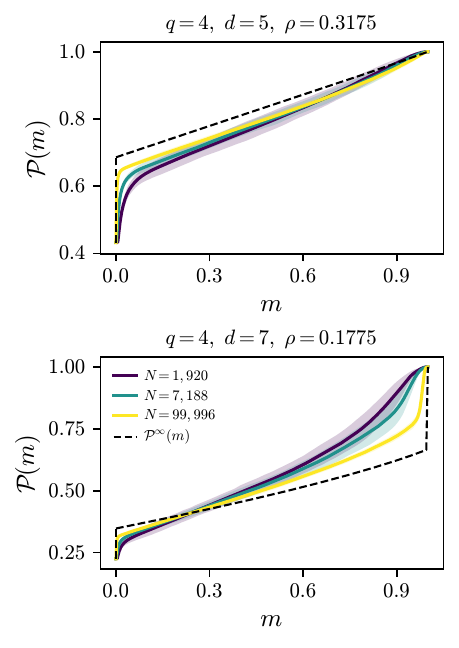}
    \caption{\textbf{Comparison of cumulative distributions of rescaled deduction times in the marginal and mixed branches.} 
    We compare $\mP^{\infty}(m)$ with analogous cumulative distributions obtained from greedily designed Sudokus, using parameter values $(d,q,\rho)$ corresponding to the marginal branch (top) and the mixed branch (bottom). Each cumulative is computed on a single Sudoku instance, using $m=t/T$, with $T$ measured on that instance (curves are averages over 72 instances, the shaded area is the standard deviation). As $N$ increases, the cumulative distributions of greedily designed Sudokus approach $\mP^{\infty}(m)$. The two discontinuities at $m=0$ and $m=1$ in the mixed branch can be appreciated. They correspond to extensive fractions of nodes being deduced at the beginning and at the end of the deductive process.
    }
    \label{comparisoncumulative}
\end{figure}

 We report in Figure~\ref{comparisoncumulative} the cumulative distribution $\mP^{(\infty)}(m)$ for values of $q,d,\rho(\mu)$ corresponding to the marginal branch, and we compare it with the cumulative distribution of the rescaled deduction times obtained from greedily sampled Sudokus at finite $N$. As $N$ increases, the cumulative distributions of greedily designed Sudokus approach the prediction $\mP^{(\infty)}(m)$ for typical Sudokus.

After the initial transient, only $o(N)$ nodes are deduced per DD round. Indeed,  the number of nodes deduced per round of DD at rescaled time $m$ is approximately $\frac{N}{{T}(N)}\frac{d}{dm}\mP^{(\infty)}(m)$, with ${T}(N)\to\infty$ as $N\to\infty$. 
 All the details needed to obtain the marginal branch are reported in Appendix~\ref{app:marginal}.

\paragraph{Mixed branch.}
A third branch, which we call the mixed branch, combines the two mechanisms described above. The trajectory $S_t$ leaves $\mL$ and reaches the marginal fixed points in $O(1)$ steps. It then moves along them according to the scaling functions $x(m),y(m)$, as in the marginal branch, until reaching a point $(x_m,x_m,y_m,y_m)$. From there, it approaches a saddle fixed point $(x_s,x_s,y_s,y_s)$, and from this saddle it subsequently reaches $\mR$. 
The physicality conditions for the mixed branch then reflect the two parts of this trajectory. As in the marginal branch, $x(m)$ must be non-decreasing and $y(m)$ non-increasing during the marginal motion. As in the fast branch, the saddle $(x_s,x_s,y_s,y_s)$ must satisfy $\chi(x_s,y_s)<1$ and be dynamically accessible. Here, it must be accessible from the vicinity of the endpoint of the marginal motion, $(x_m,x_m,y_m,y_m)$. We then compute the entropy, the average hint density, and the rescaled cumulative distribution $\mP^{(\infty)}(m)$ using the same approach as before. We find  that $\mP^{(\infty)}(m)$  is discontinuous both at $m=0$ and $m=1$.  These two discontinuities imply that an extensive number of nodes are deduced initially at $t=O(1)$, and that another extensive number is deduced near completion at $t\simeq T(N)$. Thus,  taking into account the discontinuity at $m=1$, the seriality is given by
\begin{equation}\label{eq:avgserialitymixed}
    \langle m \rangle =\int_{0^{+}}^{1^{-}}dm\, m\frac{d\mP^{(\infty)}}{dm}+1-\mP^{(\infty)}(1^-).
\end{equation}

 For $m\in(0,1)$, deductions proceed slowly, with only $o(N)$ new deductions per DD  round, as in the marginal branch. For parameter values corresponding to the mixed branch, Figure~\ref{comparisoncumulative} also compares the cumulative distribution $\mP^{(\infty)}(m)$ with the analogous distributions obtained for greedily designed Sudokus at finite $N$. The two discontinuities at $m=0,1$ become increasingly apparent also in the cumulative distributions of greedily designed Sudokus as $N$ grows.
 All the details needed to obtain the mixed branch are reported in Appendix~\ref{app:mixed}.

\textbf{Summary of the procedure.} 
To characterize the system for a fixed $d,q$ pair we need to scan over the values of $\mu\in (-\infty,\infty)$, determine the branch that describes the system and compute the hint density $\rho$, the entropy $s(\rho)$, the cumulative $\mP^{(\infty)}$, and the seriality $\langle m \rangle$ (the equations are summarized in Appendix~\ref{general_summary_T_infty}). 
We now have all the ingredients needed to describe the phenomenology of typical Sudokus.

\textbf{Phase transition in reasoning depth and deduction organization in typical Sudokus.}
We now discuss the reasoning phase transition in typical Sudokus as a function of the hint density $\rho$. The phenomenology is consistent across all cases considered. 

For $q=d$, we find no transition. The system is always described by the fast branch, and the seriality $\langle m\rangle$ vanishes. Reasoning is therefore always shallow. $O(N)$ nodes are deduced at each fixed round of direct deduction, and the reasoning depth scales as $T(N)\sim\log N$.

For $d>q$, typical Sudokus at high $\rho$ are described by the fast branch and thus exhibit shallow reasoning. As $\rho$ decreases below a critical hint density $\rho_{\rm c}$, the fast branch becomes nonphysical and the physicality conditions select either the mixed or marginal branch, depending on $q$ and $d$. Thus, provided that the entropy $s(\rho_{\rm c})$ is positive (as in all the cases with $d>q$ reported in Table~\ref{tab:table_main}), the system enters a deep reasoning phase below $\rho_{\rm c}$. One key difference between the mixed deep and marginal deep reasoning concerns the end of the deductive process. The marginal branch has a burst of deductions only at the beginning, whereas the mixed branch has an additional burst at $t\sim T(N)$. These two different deduction patterns are also visible for the greedily designed Sudokus in  Figure~\ref{fig:DD_visualization}. 
This difference in deduction patterns is also reflected in the behavior of the seriality at $\rho_{\rm c}$. In particular the  derivative of the cumulative $\frac{d\mP^{(\infty)}}{dm}$ vanishes for any $m\in(0,1)$ in the limit $\rho\to \rho_{c}^{-}$, and  the integrals in Eqs.~\eqref{eq:avgseriality} and~\eqref{eq:avgserialitymixed} also vanish (see Appendix~\ref{app:continuosvsdiscontinuos}). It then follows from \Eq{eq:avgseriality} that on the marginal branch \begin{equation} \langle m\rangle\to 0 \qquad\text{as }\rho\to\rho_{\rm c}^{-}. \end{equation} meaning that the seriality exhibits a continuous transition in this case. On the other hand, if at $\rho_c$ the system transitions to the mixed branch we have \begin{equation}\langle m\rangle\to 1-\mP^{(\infty)}(1^-), \end{equation} where the term $1-\mP^{(\infty)}(1^-)$ is the fraction of nodes deduced at the end of the process (as $\rho\to\rho_{\rm c}^{-}$ in this case). This quantity tends to a positive value, and thus the transition in seriality is discontinuous in this case.

This continuous and discontinuous behavior of the seriality is illustrated in Figure~\ref{fig:observables}~(bottom). The distinction between the two transitions is also visible in the finite-size effects in Figure~\ref{fig:observables}. Near $\rho_{\rm c}$, increasing $N$ lowers the seriality on both sides of the transition in the marginal case. In the mixed case, the seriality increases below $\rho_{\rm c}$ and decreases above it, leading to a discontinuous phase transition.

Finally, we also report in Table~\ref{tab:table_main} the replica symmetric prediction of the \textit{minimal hint density}. We denote by $\rho_{\rm min}$ the lowest hint density reached by the RS solution with nonnegative entropy. The entropy density~$s$ quantifies the number of DD-solvable Sudokus. The RS approximation thus predicts that no DD-solvable Sudokus exist below this hint density. For all the cases with $d>q$ reported in Table~\ref{tab:table_main} and in Table~\ref{tab:additional_rs_thresholds} of Appendix~\ref{app:add_numerical_results}, $\rho_{\rm min}<\rho_{\rm c}$. This is not the case in general, for sufficiently large $q$ (in particular, $q\geq 14$) and $d=q+1$, we find $\rho_{\rm c}<\rho_{\rm min}$, and thus the system always exhibits shallow reasoning at all thermodynamically accessible Sudokus (see Appendix~\ref{A4} for more details). Another observation is that $\rho_{\rm min}$ is, in general, non-monotonic in $d$ at fixed $q$. This can be seen both for $q=5$ in Table~\ref{tab:table_main} and for $q=6$ and $q=7$ in Table~\ref{tab:additional_rs_thresholds} in Appendix~\ref{app:add_numerical_results}.

As a curiosity, we mention that for a standard Sudoku on a $9\times9$ grid, at least $17$ hints are needed for a unique solution (without requiring DD solvability) \cite{mcguire2014there}, corresponding to a minimal hint density of $\frac{17}{81}\approx0.2098$. Each cell takes a value between $1$ and $9$ and is connected to $20$ other cells ($8+8+4$). In our setting, mimicking standard Sudoku by considering the case $q=9, d=20$, the replica symmetric prediction of $\rho_{\rm min}$ is 0.1796. Of course, ordinary Sudokus are defined on a finite grid with loops, while in our setting the topology is a locally tree-like infinite graph. 

\begin{table}[t]
\centering
\begin{tabular}{c c c c c}
\hline
$q$ & $d$ & $\rho_{\rm c}$ & Transition & $\rho_{\rm min}$ \\
\hline
3 & 3 & -- & -- & $\mathbf{\frac 14}$ \\
3 & 4 & \textbf{0.2299}& $\text{Mixed}\leftrightarrow \text{Fast}$& 0.0614\\
3 & 5 & \textit{0.1107}& $\text{Mixed}\leftrightarrow \text{Fast}$& 0.0252\\

\hline
4 & 4 & -- & -- & 0.3342\\
4 & 5 & \textbf{0.4638} &$\text{Marginal}\leftrightarrow \text{Fast}$& 0.1921\\
4 & 6 & \textbf{0.3710} &$\text{Mixed}\leftrightarrow \text{Fast}$& 0.1097\\
4 & 7 & \textbf{0.2705}&$\text{Mixed}\leftrightarrow \text{Fast}$& 0.0673\\
4 & 8 & \textbf{0.2029} &$\text{Mixed}\leftrightarrow \text{Fast}$&0.0479\\
4 & 9 & \textit{0.1575} &$\text{Mixed}\leftrightarrow \text{Fast}$&0.0427\\

\hline
5 & 5 & -- & -- &  0.4142 \\
5 & 6 & \textbf{0.5528} &$\text{Marginal}\leftrightarrow \text{Fast}$& 0.2927\\
5 & 7 & \textbf{0.5392} &$\text{Marginal}\leftrightarrow \text{Fast}$&0.2083\\
5 & 8 &\textbf{0.4730} &$\text{Marginal}\leftrightarrow \text{Fast}$&0.1500 \\
5 & 9 &\textbf{0.3922} &$\text{Mixed}\leftrightarrow \text{Fast}$& 0.1107\\
5 & 10 & \textbf{0.3270} &$\text{Mixed}\leftrightarrow \text{Fast}$& 0.0849\\
5 & 11 & \textbf{0.2757} &$\text{Mixed}\leftrightarrow \text{Fast}$& 0.0689\\
5 & 12 & \textbf{0.2354}&$\text{Mixed}\leftrightarrow \text{Fast}$& 0.0598\\
5 & 13 & \textit{0.2034} &$\text{Mixed}\leftrightarrow \text{Fast}$& 0.0562\\
5 & 14 & \textit{0.1779} &$\text{Mixed}\leftrightarrow \text{Fast}$& 0.0573\\

\hline

\hline
\end{tabular}
\caption{Critical hint densities $\rho_{\rm c}$ for different values of $q$ and $d$, together with the type of transition, either from the fast to the marginal branch  ($\text{Marginal}\leftrightarrow \text{Fast}$), or from the fast to the mixed branch ($\text{Mixed}\leftrightarrow \text{Fast}$). We also report the minimal hint density $\rho_{\rm min}$ predicted by the Replica Symmetric theory. A dash indicates that no transition occurs, as the system is described by the fast branch for all $\mu$. The numbers in bold correspond to values that we conjecture to be correct, since we performed the RSB analysis described in Appendix~\ref{app:rsb} for these values and found no correction.
For $(q,d)=(4,9),(3,5), (5,13), (5,14)$, the static WP analysis detects dynamical 1RSB above the RS prediction for $\rho_{\rm c}$. The corresponding estimates of $\rho_{\rm c}$ are shown in italics.
The numbers in regular type are replica-symmetric estimates.
} 
\label{tab:table_main} 
\end{table}

\textbf{A static formulation of the fast branch.} 
The fast branch also admits a description in terms of Warning Propagation (WP) \cite{braunstein2005survey} without keeping track of deduction times. We consider a static ensemble of colorings, hints, and directed warnings satisfying the WP fixed-point equations, with every node's color forced by its hint or incoming warnings.  The cavity equations for this static ensemble reduce to the fast branch equations (see Appendix~\ref{app:WP_fast_branch} for the derivation). However, these static constraints do not ensure that the fully forced fixed point is reached by DD starting from the hints. Curiously, the appearance of these self-consistent but inaccessible fixed points marks the onset of the marginal or mixed branch. The fast branch therefore describes the regime in which static self-consistency is sufficient to capture reconstruction from the hints whereas the marginal and mixed branches require retaining the temporal structure of the deductions. 

This static WP formulation is powerful because it inspires alternative algorithms for designing Sudokus on the fast branch. In particular, we consider a reinforced version of WP, in which we impose the existence of a consistent fully forced fixed point; the algorithm and numerical results are presented in Appendix~\ref{app:WP_fast_branch}. Using this approach for $q=d$, where only the fast branch is present, we can design Sudokus on random regular graphs with hint densities much closer to the predicted minimum $\rho_{\rm min}$ than those obtained by the greedy algorithm (see Table~\ref{tab:rwp_vs_greedy} in the Appendix). For $q=d=3$, the hint density converges to $1/4$ as $N$ grows, providing numerical support for the conjecture of Dippel et al.~\cite{dippel2025playing} on the asymptotically minimal hint density (note that for $q=d$, every defining set is strong~\cite{mozhdeh2005defining}).

\textbf{Assessing replica-symmetry-breaking effects.} 
The analytical predictions above assume replica symmetry (RS). To assess their reliability near the critical hint density $\rho_{\rm c}$, we perform a one-step replica-symmetry-breaking (1RSB) analysis of the static WP formulation of the fast branch. For most $(q,d)$ pairs studied, including $(4,5)$ and $(4,7)$, we detect RSB only below $\rho_{\rm c}$. This supports the conjecture that the RS predictions near $\rho_{\rm c}$ are exact in these cases. For $(q,d)=(4,9)$ and $(5,14)$, the underlying coloring problem already exhibits RSB~\cite{zdeborova2007phase}, so the RS description may fail even at high hint density. The pairs $(3,5)$ and $(5,13)$ both lie at the survey-propagation threshold of the underlying coloring problem~\cite{zdeborova2007phase}. For $(3,5)$, the coloring problem also lies at the boundary between the RS and dynamical 1RSB phases, where the RS solution is marginally stable~\cite{zdeborova2007phase}. In both cases, the static WP analysis detects RSB above $\rho_{\rm c}$.

The static WP and finite-$\Th$ 1RSB calculations detect RSB at low hint densities in the cases studied. For $q=d=3$, the static WP calculation detected no RSB at finite $\mu$. Thus, as the entropy approaches zero, RSB may modify the predicted minimum hint densities $\rho_{\rm min}$. The reported values of $\rho_{\rm min}$ should therefore be regarded as replica-symmetric estimates, except for $q=d=3$, where RSB yields no correction to the RS prediction. See Appendix~\ref{app:rsb} for details.

\section{Reasoning at finite depth: engineering the hints}\label{sec:finite_depth}

In this section, we study Sudokus that DD can solve within a prescribed reasoning depth $\Th$. We show that such instances exist even at hint densities where typical Sudokus require deep reasoning, and describe numerical strategies to construct them. Related finite-depth reconstruction problems for graph coloring have also been considered in~\cite{daneshgar2008sequential}, using sequential scans in arbitrary graphs versus synchronous deduction rounds and large random graphs in this work. In our setting, such finite-depth Sudokus are of interest for two reasons.

Firstly, LLMs operate with finite reasoning budgets, constrained by the available computational resources \cite{muennighoff2025s1,han2025token}. Sudokus with a small DD reasoning depth could therefore provide a controlled setting for testing whether models can learn to apply DD (in order to recover the coloring within their available budget).

Secondly, we will show that revealing the colors of some well-chosen non-hint nodes can greatly reduce the number of DD rounds needed to solve an initially deep Sudoku. This motivates the question of whether learned reasoners could infer these intermediate colors from the original hints and use them to shorten their reasoning traces. Indeed, understanding how to shorten the reasoning traces of LLMs is an active research direction~\cite{lee2025well,han2025token,aggarwal2025l1,zhang2025long}.

\begin{figure}[t]
    \includegraphics[width=\linewidth]{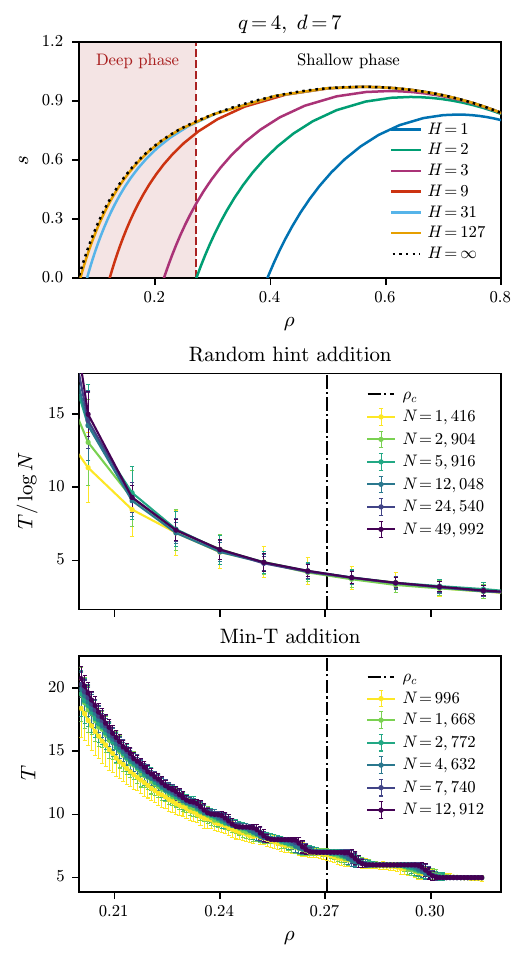}
\caption{
    \textbf{Sudokus at finite reasoning depth.}
    \textit{(Top)} Entropy density $s$ of DD-solvable Sudokus as a function of the hint density $\rho$, for different maximum reasoning depths $H$. The entropy remains positive in part of the deep reasoning phase even for $H=3$. \textit{(Middle)} Reasoning depth $T$, normalized by $\log N$, for Sudokus generated by Random hint addition. \textit{(Bottom)} Reasoning depth $T$, without normalization by $\log N$, for Sudokus generated by Min-$T$ hint addition (see Figure~\ref{fig:app_procedures} in Appendix~\ref{app:greddy_desing} for additional comparisons). For each numerical experiment with a greedy method, we average over $72$ Sudoku instances (error bars indicate one standard deviation).
}
\label{fig:entropy_vs_rho}
\end{figure}

\textbf{Existence of Sudokus that are fully deduced within a finite time horizon.}
The formalism introduced in Section~\ref{sec:Analytical results} allows us to also consider Sudokus in the limit $N\to\infty$ with a bounded reasoning depth~$\Th$. Figure~\ref{fig:entropy_vs_rho} (top) shows the entropy of these finite-reasoning-depth Sudokus as a function of $\rho$ for different values of $\Th$. We find that, even for small values of $\Th$, the entropy remains positive at hint densities below $\rho_{\rm c}$. Such instances are therefore still exponentially numerous, although exponentially less numerous than typical Sudokus at the same hint density. This also provides an additional confirmation that reasoning depth is determined not only by the number of hints, but also by their arrangement: Sudokus with the same hint density can have drastically different depths.

We want to understand whether one can design Sudokus whose reasoning depth $T(N)$ scales differently from that of typical Sudokus. To this end, we consider two design methods. Both start from a greedily designed Sudoku at $\rho\simeq\rho_{\rm min}^{\rm greedy}$ and add hints by revealing the colors of hidden nodes. They differ in how these nodes are selected.

\paragraph{Random hint addition.}
We select hidden nodes uniformly at random and reveal their colors. The resulting Sudokus have $\rho>\rho_{\rm min}^{\rm greedy}$ and a reasoning depth $T(N)$ that appears to grow logarithmically with $N$, as shown in Figure~\ref{fig:entropy_vs_rho} (middle). This scaling persists even below $\rho_{\rm c}$, where typical Sudokus are in the deep reasoning phase. The generated Sudokus are therefore not typical in this regime.

\paragraph{Min-$T$ hint addition.} At each step, we compute the reasoning depth that would result from revealing each hidden node, then select and reveal the one that minimizes $T(N)$. Repeating this procedure produces instances with $\rho\leq\rho_{\rm c}$ whose reasoning depth appears compatible with $T(N)=O(1)$, as shown in Figure~\ref{fig:entropy_vs_rho} (bottom).

\textbf{Can a reasoner with a finite reasoning budget beat the direct deduction strategy?}

The Min-$T$ results above show that a suitable choice of additional hints can indeed produce a large reduction in reasoning depth. In Appendix~\ref{app:limits}, we argue more generally that revealing a small fraction of well-chosen hidden nodes can make the DD reasoning depth independent of~$N$. If a reasoner can infer correct colors without following the full chains of deductions imposed by DD, only a few further DD rounds might then be needed to complete the coloring. It is thus conceivable that a suitably trained neural network could infer useful intermediate colors from the original hints, shortening the overall reasoning process.

An interesting way of interpreting this possibility is that, when one wants to prove a statement or compute a quantity, the most effective strategy may not be to follow a long sequence of direct deductions. It may instead be to “guess” a nontrivial intermediate result or make an Ansatz, then use a limited number of deductions to work out its consequences and check the consistency of the result. The selected intermediate colors would play the role of such an Ansatz, opening a shorter route to the solution.

\section{Conclusions and Related Works}

In this work, we studied how a fixed deductive process, Direct Deduction (DD), reconstructs the coloring of a partially colored random graph. After defining reasoning depth as the number of rounds of the deductive process needed to reconstruct the full coloring, we identified, using a combination of analytical and numerical approaches, a phase transition in this reasoning depth. We show that this transition separates different reasoning regimes. When the amount of initial information is limited (in this work, we measure it by the number of hints, i.e., initially colored nodes), reasoning is usually in a deep phase: few nodes are deduced each round, and reasoning proceeds through long sequences of intermediate deductions. When the amount of initial information is large, reasoning is typically in a shallow phase. Many deductions can be performed at the same time, and the solution of the Sudoku can be computed in few rounds. 

Factors that influence reasoning depth have also been extensively explored in the context of reasoning models (such as LLMs with CoT), see e.g. \cite{ramezanali2025seqbench, wei2022cot, wang2026logicaldepth, li2024chain}. 
In particular, a similar phenomenology in which changes in problem difficulty lead to different reasoning regimes has also been observed experimentally in LLMs \cite{shojaee2026illusion,zhang2026logical}.

In the Sudoku setting considered, reasoning depth is naturally defined. 
In a reasoning large language model, reasoning length is operationally defined as the number of generated tokens. But this is not necessarily an effective measure of how much reasoning is required to solve a task. Different prompts can produce substantially different reasoning lengths even for the same model \cite{lee2025well,zhang2025long,renze2024benefits,liang2025thinkswitcher}. Shortening the reasoning trace does not necessarily lead to a significant reduction in accuracy \cite{xu2025chain}, and generated reasoning traces may not reflect how the answer is actually obtained \cite{turpin2023language,pfau2024lets,chen2025reasoning,lanham2023measuring}. Earlier notions of computational depth relate complexity to the time required to reproduce an object from a short description~\cite{bennett1988logical}, or to the parallel computational steps needed to simulate a system \cite{machta2006complexity}. These quantities are difficult to determine in general. In the approach presented here, the inference rule is fixed, making reasoning depth immediately identifiable and directly measurable.

We also considered what happens when the reasoning depth is bounded. We show that Sudoku instances solvable within a prescribed small number of deduction rounds exist and can be constructed efficiently, even at hint densities where typical instances require deep reasoning. Thus, reasoning depth depends not only on the number of hints but also on their arrangement. Related work on LLMs has shown that supplying hints can improve reasoning performance \cite{mao2024champ}. Related finite iteration problems on graphs have been explored in~\cite{daneshgar2008sequential,cicalese2014latency}. The first considers reconstructing a graph coloring through a finite number of iterations of a general reconstruction procedure on finite graphs, while the second considers a finite-time threshold-activation process closely related to bootstrap percolation.

We now discuss how the Sudoku problem is related to other dynamical processes studied in the literature. From a technical standpoint, the DD dynamics can be characterized by the round at which each node's color is deduced. In this respect, the problem considered here is closely related to other dynamical processes, such as bootstrap percolation \cite{guggiola2015contagious}, $k$-core pruning \cite{baxter2015critical,iwata2009dynamics,goltsev2006k},  decycling \cite{braunstein2016network} and whitening processes in hypergraph bicoloring \cite{braunstein2016large}.
Among these processes, bootstrap percolation and $k$-core pruning near its critical threshold are also particularly close to DD from a phenomenological point of view~\cite{guggiola2015contagious,baxter2015critical}. In suitable regimes, both display a behavior reminiscent of the mixed branch. Despite the connection in the technical analysis, none of these dynamical systems constitute a natural model for reasoning, which is the main motivation of the present work. 

Local deduction rules, in which initially known information is progressively propagated until a solution is reached, have been studied in the context of random $K$-SAT problems. In particular, the unit-propagation (UP) rule studied, for instance, in~\cite{cocco2001trajectories,cocco2004heuristic,deroulers2006criticality} is a close relative of the Direct Deduction rule considered here. These works connect UP dynamics to the success probability and computational cost of solving random $K$-SAT instances with heuristic search algorithms. Here, we consider instances for which DD always leads to a complete solution, and we focus on the transition between fast and slow deduction.

\section{Future Perspectives}\label{sec:future_directions}
A natural future research direction is to use the framework introduced in this paper to study how learned reasoning models operate. Games, puzzles, and mathematical problems have already been used as benchmarks for reasoning \cite{yao2023tree,shojaee2026illusion,lai2026fractal}. Since we can construct Sudokus with small DD reasoning depths (Section~\ref{sec:finite_depth}), we can investigate if and how models deduce the coloring. We could then move on and  study the more challenging case of whether learned models can solve typically deep Sudokus within their limited reasoning budget, thereby investigating their ability to perform inferences that go beyond this natural direct deduction procedure.

A second, more technical direction concerns the difference between defining sets and strong defining sets. In this work, we considered only strong defining sets, i.e., Sudokus whose full coloring can be inferred by DD. It has been shown in~\cite{mozhdeh2005defining} that for $q \ge d$ every defining set on a $d$-regular graph is strong. In Appendix~\ref{app:app_H}, we consider an example on a large $d-$regular graph in which the hints determine a unique proper coloring that DD fails to recover (i.e. a defining set that is not strong). Still, adding a single hint makes the defining set strong. In the case $d>q$, it could thus be that on typical random regular graphs the minimum hint density for DD-solvable Sudokus coincides, in the thermodynamic limit, with the minimum over all defining sets. We leave this as an interesting open question for future work.

Thirdly, an interesting extension would be to consider Sudokus on random hypergraphs, where the vertices in each hyperedge must have distinct colors. This is closer in spirit to standard Sudoku, where the entries in each row, column, and $3\times 3$ box must all be distinct. This could allow us to study more sophisticated deductive rules, beyond the simple Direct Deduction procedure considered here, while retaining the possibility of generating instances whose solutions can be obtained through a deterministic procedure. Such problems could also provide useful benchmarks for studying reasoning in LLMs, while also being closer in spirit to more refined models of reasoning such as the one proposed in \cite{barkeshli2026artificial}.

\section*{Acknowledgments}
We thank Guilhem Semerjian for insightful discussions on bootstrap percolation, the decycling problem, and their relation to the Sudoku problem; Vittorio Erba for valuable discussions and his involvement in the early stages of this project; and Chris Moore for his insight about design on real Sudoku problems and valuable suggestions for extensions of this work. 

We acknowledge funding from the Simons Collaboration on the Physics of Learning and Neural Computation via the Simons Foundation grant (\#1257413 (LZ)), and the Swiss State Secretariat for Education, Research and Innovation (SERI), which funded the ERC Advanced Grant SPASM-net.

\section*{Data availability statement}
The code and data needed to reproduce the results can be found on \href{https://github.com/SPOC-group/Phase-transitions-in-deductive-reasoning-the-Sudoku-problem-on-random-graphs}{GitHub}. 

\section*{AI USAGE STATEMENT}

The authors used OpenAI's ChatGPT (versions 5.6--6.2, including Sol and Astra) and Anthropic's Claude (Opus and Sonnet models in the 4--5.5 series) to identify and summarize relevant literature, discuss the interpretation of results, and draft and revise some of the scientific explanations. The authors directed these exchanges, fully verified all material used, and decided which suggestions to incorporate. They take full responsibility for the final text and its scientific content.

\clearpage
\onecolumngrid

\appendix

\section{Supporting procedures for the empirical results}
\label{app:greedy}

\subsection{Generating the coloring used in the greedy sampling method}\label{app:colorings}
The greedy design scheme starts with a proper $q-$coloring of the graph, as we build the Sudokus by progressively hiding the colors of some nodes. We now describe two possible approaches to build such colorings. We note from the outset that a node can be deduced by DD only if its neighbors display all $q-1$ other colors. Otherwise, more than one color remains possible under DD, so the node must be a hint. Thus to be able to reach small values of  $\rho$ we consider, whenever possible, fall $q-$colorings. For some values of $q,d$ fall colorings may not exist, in those cases we consider standard random colorings.

\textbf{Constructing a fall $q-$coloring on a random $d-$regular graph.}
We look for a proper $q-$coloring $x\in\{0,\dots,q-1\}^N$ that is also a fall $q-$coloring. We use a reinforced belief propagation approach~\cite{braunstein2006learning,braunstein2007encoding}. We start from the uniform  measure over fall $q-$coloring
\begin{equation}\label{eq:measure_fall_colorings} P(x)\propto\prod_{i=1}^N A_i(x_i,\{x_j\}_{j\in \partial i})\prod_{j\in\partial i}\indi[x_i\neq x_j],\quad A_i=\indi[\forall c\neq x_i,\ \exists j\in\partial i:\ x_j=c]\end{equation}
In the edge dual factor graph representation~\cite{behrens2022dis}, the reinforced Belief Propagation (BP) equations for each directed edge read
\begin{equation}
\chi^{i\to j}(x_i,x_j)=\frac{\indi[x_i\neq x_j]\,h_i(x_i)}{Z^{i\to j}}
\sum_{\{x_k\}_{k\in\partial i\setminus j}}
A_i\big(x_i,\{x_k\}_{k\in\partial i\setminus j}\cup\{x_j\}\big)
\prod_{k\in\partial i\setminus j}\chi^{k\to i}(x_k,x_i),
\label{eq:BP_reinf_fall_coloring}
\end{equation}
where $Z^{i\to j}$ normalizes $\chi^{i\to j}$ and $h_i$ is the reinforcement field.
The unbiased measure is invariant under permutations of the colors, so the exact marginals are uniform, $1/q$, and carry no information on which coloring to choose. The role of the  reinforcement field (also known as bias) $h_i$ is to progressively tilt the BP measure. Evaluating the sum over neighbor colors naively costs a number of operations exponential in $d$. It can instead be computed by dynamic programming  (see for instance~\cite{behrens2023backtracking, behrens2024graphca}). The $h_i$ are defined with the following scheme, so to favor the most probable color of each node.
\begin{equation}
h_i(x)=1+b\,\indi\!\big[x=\arg\max_{x'}m_i(x')\big],\qquad
m_i(x)\propto\prod_{k\in\partial i}\sum_{c=0}^{q-1}\chi^{k\to i}(c,x)\,\chi^{i\to k}(x,c),
\label{eq:rein}
\end{equation}
where $m_i(x)$ is the score used to select the color $x$ that is reinforced at node $i$, following~\cite{jankola2026minority}, and $b$ is the bias strength. At iteration $\tau$, each node independently refreshes its field with probability $1-(1+\tau)^{-\gamma}$~\cite{zdeborova2008constraint, jankola2026minority}. We use $\gamma=0.1$ and try $b\in\{0.7,1.0,1.5\}$, keeping the best coloring. The color of each node is read from the final field. Note that Reinforced BP is a heuristic solver, and even when it produces a proper coloring, this coloring is not guaranteed to be typical w.r.t the unbiased measure \cite{dall2008entropy, koller2024counting}.

Reinforced BP may also fail to produce a proper coloring. In that case, we repair the proposed solution through a local search algorithm inspired by the Tabucol algorithm described in~\cite{hertz1987using}. As already mentioned, in some cases we are not able to find proper fall $q-$colorings. We discuss the existence and clustering of the fall colorings (that might be linked to algorithmic accessibility) in Appendix~\ref{app:additional_results_RSB_coloring}.
Note that if one sets $h_i=1$ then the equations in \Eq{eq:BP_reinf_fall_coloring} are the replica symmetric equations that describe the measure \Eq{eq:measure_fall_colorings}.

\textbf{Random $q-$colorings by planting.}
To obtain a random proper $q-$coloring together with its graph, we use the planted construction~\cite{krzakala2009hiding,achlioptas2008algorithmic}: each node gets a color drawn uniformly from $\{0,\dots,q-1\}$, and a random $d-$regular graph is then built by pairing half-edges sequentially, only between nodes of different colors and without creating self-loops or multiple edges, restarting if a half-edge cannot be paired. Below the condensation threshold, this planted coloring is expected to be indistinguishable from a uniformly random graph with a uniformly random proper coloring~\cite{krzakala2009hiding}.

In the main sections, we do not consider random colorings since sampling the Sudokus with the greedy procedure (see Appendix~\ref{app:greedy}) on these colorings gives a larger $\rho^\mathrm{greedy}_\mathrm{min}$ than with fall $q-$colorings. This is because in random colorings, a non-zero fraction of nodes do not satisfy the $q-$fall constraint (i.e. these nodes do not have $q-1$ colors in their neighborhood). Such nodes cannot be unrevealed by the greedy procedure (because they cannot be deduced by DD). Hence, the fraction of $q-$fall violating nodes defines a lower-bound for greedily sampled Sudokus.

\subsection{Additional numerical  comparisons on reasoning depths and its properties}\label{app:add_numerical_results}

Once a graph and a proper coloring have been produced the greedy Sudoku design procedures can be applied. Recall that in the main text (see Section~\ref{sec: sampling sudokus on a random graph}) we mainly considered the following procedure: we start from the fully revealed coloring,  visit the vertices in random order, hide each color, and keep it hidden if DD still reconstructs the full coloring. Since the hint density decreases monotonically along the procedure, stopping it at the target density $\rho$, if reached, yields a DD-solvable Sudoku at that $\rho$.  We now illustrate some additional numerical results.

\textbf{Comparison between greedily sampled Sudokus on fall $q-$colorings and random $q-$colorings.} 

\begin{figure}
    \centering
    \includegraphics[width=\linewidth]{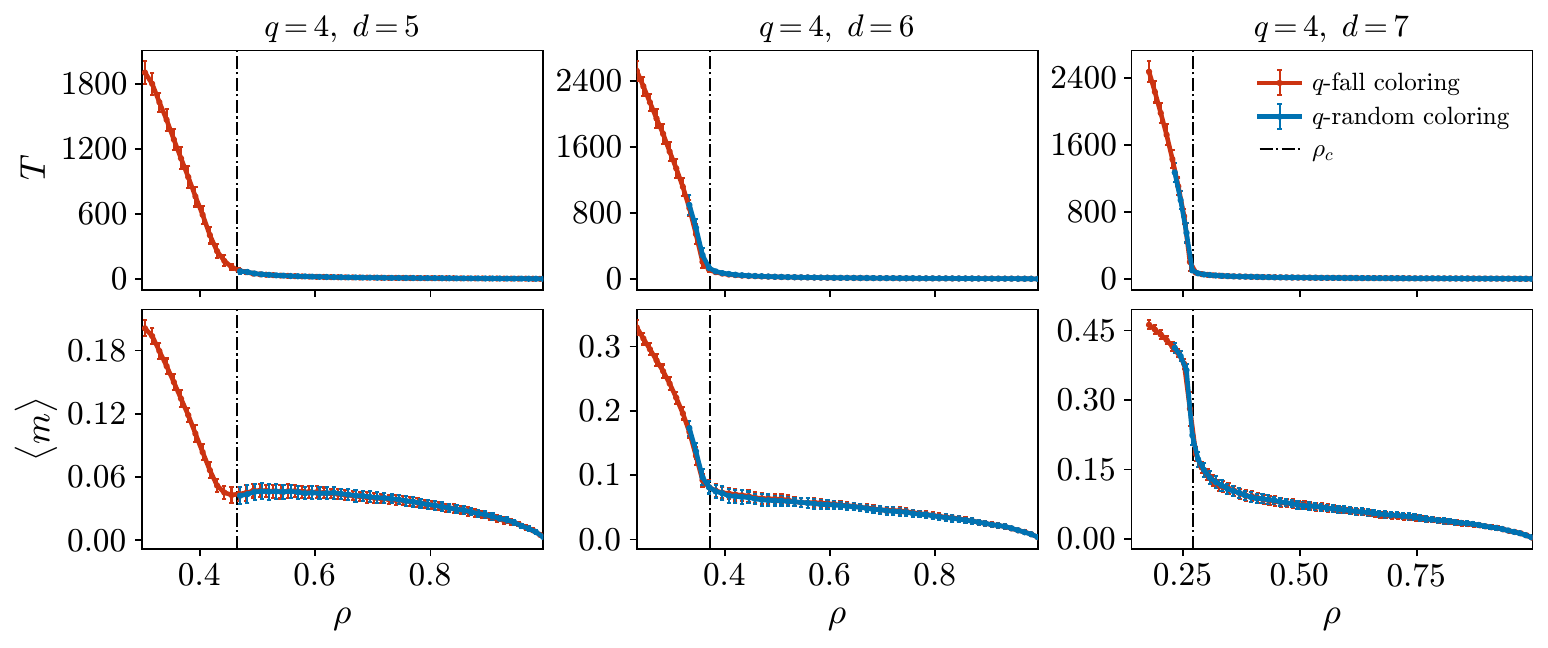}
    \caption{\textbf{Random $q$-colorings versus fall $q$-colorings.}
   Reasoning depth $T$ (top) and Seriality $\langle m\rangle$ (bottom) as functions of the hint density $\rho$, for greedily sampled Sudokus on fall $q$-colorings and on random $q$-colorings, superimposed. We consider $(q,d)=(4,5)$, $(4,6)$ and $(4,7)$, with $N=5\times10^4$. Each point is an average over $n=72$ Sudoku instances, and error bars represent the standard deviation over instances.}
    \label{fig:random_vs_fall}
\end{figure}

We compare in Figure~\ref{fig:random_vs_fall} the reasoning depth and seriality as functions of $\rho$ for Sudokus obtained by initializing the greedy procedure described in Section~\ref{sec: sampling sudokus on a random graph} of the main with fall $q-$colorings and random $q-$colorings. This means that we start to remove hints starting either from a fall $q-$coloring or a random coloring. At hint densities $\rho$ for which the procedure finds Sudokus from both types of initial coloring, the reasoning depth $T$ and seriality $\langle m \rangle$ agree within error bars. Furthermore, in Table~\ref{tab:critical_rho} we compare the minimal $\rho_{\rm min}^{\rm greedy}$ obtained by initializing the greedy procedure on the fall $q-$colorings and the random colorings. It can be observed that fall $q-$colorings allow to obtain consistently lower values for the minimal hint density.

\begin{table}[t]
\centering
\begin{tabular}{|c c c c c | c c c c c|}
\hline
$q$ & $d$ & $\rho_{\rm min}$ & $\rho_{\rm min}^{\mathrm{greedy, } q-\rm fall}$ & $\rho_{\rm min}^{\mathrm{greedy, random} }$ &
$q$ & $d$ & $\rho_{\rm min}$ & $\rho_{\rm min}^{\mathrm{greedy, } q-\rm fall}$ & $\rho_{\rm min}^{\mathrm{greedy, random} }$ \\
\hline
3 & 3 & $\frac 14$ & $0.311(2)$ & $0.405(2)$ &
5 & 5 & 0.4142 & -- & $0.810(3)$ \\
3 & 4 & 0.0614 & $0.139(2)$ & $0.186(2)$ &
5 & 6 & 0.2927 & -- & $0.685(3)$ \\
3 & 5 & 0.0252 & -- & $0.090(2)$ &
5 & 7 & 0.2083 & $0.352(2)$ & $0.557(4)$ \\
4 & 4 & 0.3342 & -- & $0.657(3)$ &
5 & 8 & 0.1500 & $0.292(2)$ & $0.438(4)$ \\
4 & 5 & 0.1921 & $0.311(2)$ & $0.478(4)$ &
5 & 9 & 0.1107 & $0.247(2)$ & $0.343(3)$ \\
4 & 6 & 0.1097 & $0.227(2)$ & $0.326(4)$ &
5 & 10 & 0.0849 & $0.212(2)$ & $0.275(2)$ \\
4 & 7 & 0.0673 & $0.171(2)$ & $0.227(2)$ &
5 & 11 & 0.0689 & $0.185(3)$ & $0.224(2)$ \\
4 & 8 & 0.0479 & $0.139(2)$ & $0.163(2)$ &
5 & 12 & 0.0598 & $0.171(3)$ & $0.186(2)$ \\
4 & 9 & 0.0427 & -- & $0.122(2)$ &
5 & 13 & 0.0562 & -- & $0.157(2)$ \\
\hline

\hline
\end{tabular}
\caption{We report the minimal hint density $\rho_{\rm min}$ predicted by the Replica Symmetric theory for typical Sudokus (same as in Table~\ref{tab:table_main}) and the minimal density obtained using the greedy procedure on graphs with $N=10^4$ nodes. We denote as $\rho_{\rm min}^{\mathrm{greedy, } q-\rm fall}$ (resp. $\rho_{\rm min}^{\mathrm{greedy, random} }$) the minimal hint density obtained by starting from the fall coloring (resp. random coloring). Greedy values are averages over $n=72$ instances; the number in parentheses is the standard deviation over instances, given on the last digit. A dash indicates that no fall coloring was found for that $q,d$ value.
} 
\label{tab:critical_rho} 
\end{table}

\begin{figure}[t]
    \centering
    \includegraphics[width=\linewidth]{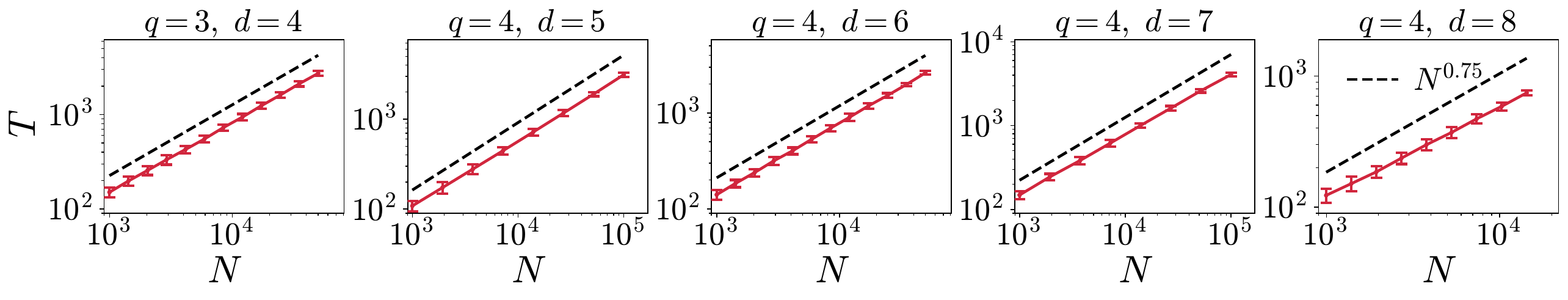}
    \caption{\textbf{Reasoning depth $T$ vs $N$ for different $(q,d)$ at the greedy endpoint $\rho_{\rm min}^{\rm greedy}$.} The black dashed lines show the reference scaling $T\propto N^{3/4}$. We generate Sudokus using the greedy methodology discussed in Section~\ref{sec: sampling sudokus on a random graph} and Appendix~\ref{app:greedy}, and we run it until the minimal achievable $\rho_{\rm min}^{\rm greedy}$. Each point is an average over $n=72$ Sudoku instances, and error bars represent the standard deviation over instances.
    }
    \label{fig:T_vs_N}
\end{figure}

\textbf{Scaling of the reasoning depth $T$ with the size $N$ of the graph. }
We show evidence in Figure~\ref{fig:T_vs_N} that greedily designed Sudokus at $\rho\sim\rho_{\rm min}^{\rm greedy} $ have a reasoning depth compatible with $T\sim N^{3/4}$ for the tested pairs $(q,d)$. Of course this depends on the algorithm used, and there is a priori no guarantee that thermodynamically typical Sudokus (or Sudokus generated with other methods) share this scaling.

\begin{figure}[t]
    \centering
    \includegraphics[width=\linewidth]{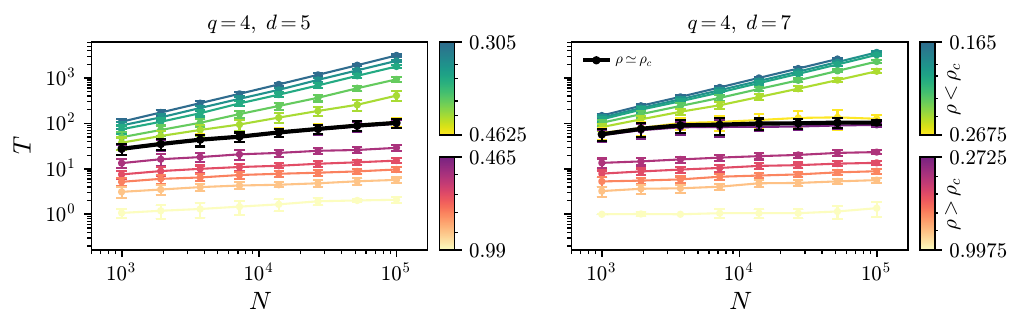}
    \caption{\textbf{Reasoning depth $T$ vs $N$ for different $\rho$.}
    We consider greedily designed Sudokus with $(q,d)=(4,5)$ and $(4,7)$ and plot $T$ vs $N$ for different hint densities, both above and below $\rho_c$.}
    \label{fig:T_vs_N_diff_rhos}
\end{figure}

Then,  we complement Figure~\ref{fig:T_vs_N} and Figure~\ref{fig:observables} by showing in Figure~\ref{fig:T_vs_N_diff_rhos} the reasoning depth $T$ with increasing $N$ for various hint densities and for $(q,d)=(4,5)$, $(q,d)=(4,7)$. With this representation, the transition between the deep reasoning and shallow reasoning phase appears sharper for $(q,d)=(4,7)$ than for $(q,d)=(4,5)$, highlighting again the differences in the nature of the phase transitions for these two parameters (continuous for $(q,d)=(4,5)$ and discontinuous for $(q,d)=(4,7)$).

\begin{figure}
    \centering
    \includegraphics[width=0.83\linewidth]{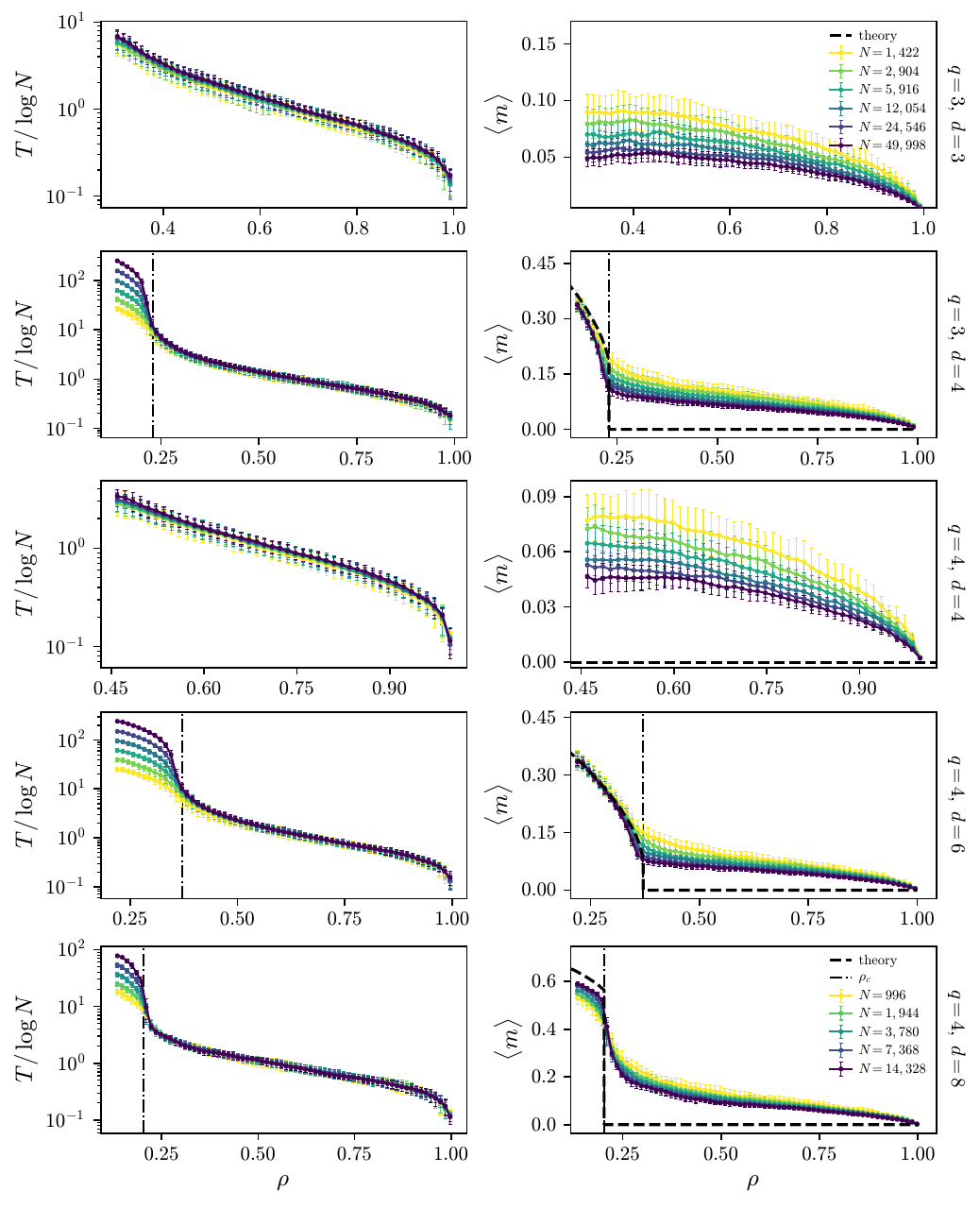}
    \caption{\textbf{Reasoning depth and seriality for additional $(q,d)$ values.}
    Observables measured on greedily designed Sudokus as functions of the hint density $\rho\geq\rho_{\rm min}$. Each row corresponds to one $(q,d)$ pair.
    \textit{(Left column)} Rescaled reasoning depth $T/\log N$ for increasing system sizes $N$.
    \textit{(Right column)} Seriality order parameter $\langle m\rangle$, computed for each instance using its own reasoning depth $T$. The dashed curves show the $N\to\infty$ predictions for thermodynamically typical Sudokus from Section~\ref{sec:Analytical results}. For $q=d$, the system is always described by the fast branch and exhibits only shallow reasoning, with $\langle m\rangle\to0$ as $N\to\infty$ and $T\sim\log N$.
    All $(q,d)$ pairs shown share the same values of $N$, except for $(q,d)=(4,8)$, which has its own legend.
    Points show the mean and error bars the standard deviation, with the same number of samples per point as in Figure~\ref{fig:observables}.}
    \label{fig:additionnal_q_d_values}
\end{figure}

\textbf{Reasoning depth $T$ and seriality $\langle m \rangle$ vs $\rho$ for more $(q,d)$ values.}
To complement Figure~\ref{fig:observables} in Section~\ref{sec: sampling sudokus on a random graph}, we report in Figure~\ref{fig:additionnal_q_d_values} for additional $(q,d)$ values the reasoning depth of greedily designed Sudokus and compare their seriality $\langle m \rangle$ with that of typical Sudokus as a function of $\rho$. Depending on $q$ and $d$, we observe a continuous or discontinuous seriality transition, corresponding to a transition of typical Sudokus to the deep marginal or deep mixed reasoning regimes, respectively (see Table~\ref{tab:table_main} in Section~\ref{sec:Analytical results} of the main text). Additionally, Table~\ref{tab:additional_rs_thresholds} reports the critical hint density $\rho_{\rm c}$, the minimal hint density $\rho_{\rm min}$, and the type of transition for additional values of $q$ and $d$.

\begin{table*}[t]
\centering
\begin{tabular}{ccccc@{\qquad}ccccc}
\hline
$q$ & $d$ & $\rho_{\rm c}$ & Transition & $\rho_{\rm min}$
& $q$ & $d$ & $\rho_{\rm c}$ & Transition & $\rho_{\rm min}$ \\[3pt]
\hline
6 &  6 & --     & -- & 0.4828
& 7 &  9 & 0.6651 & $\text{Marginal}\leftrightarrow\text{Fast}$ & 0.3677 \\
6 &  7 & 0.5993 & $\text{Marginal}\leftrightarrow\text{Fast}$ & 0.3749
& 7 & 10 & 0.6616 & $\text{Marginal}\leftrightarrow\text{Fast}$ & 0.3063 \\
6 &  8 & 0.6191 & $\text{Marginal}\leftrightarrow\text{Fast}$ & 0.2938
& 7 & 11 & 0.6397 & $\text{Marginal}\leftrightarrow\text{Fast}$ & 0.2566 \\
6 &  9 & 0.5952 & $\text{Marginal}\leftrightarrow\text{Fast}$ & 0.2321
& 7 & 12 & 0.6054 & $\text{Marginal}\leftrightarrow\text{Fast}$ & 0.2164 \\
6 & 10 & 0.5485 & $\text{Marginal}\leftrightarrow\text{Fast}$ & 0.1851
& 7 & 13 & 0.5606 & $\text{Marginal}\leftrightarrow\text{Fast}$ & 0.1838 \\
6 & 11 & 0.4861 & $\text{Mixed}\leftrightarrow\text{Fast}$ & 0.1494
& 7 & 14 & 0.5098 & $\text{Mixed}\leftrightarrow\text{Fast}$ & 0.1575 \\
6 & 12 & 0.4278 & $\text{Mixed}\leftrightarrow\text{Fast}$ & 0.1226
& 7 & 15 & 0.4635 & $\text{Mixed}\leftrightarrow\text{Fast}$ & 0.1364 \\
6 & 13 & 0.3777 & $\text{Mixed}\leftrightarrow\text{Fast}$ & 0.1027
& 7 & 16 & 0.4222 & $\text{Mixed}\leftrightarrow\text{Fast}$ & 0.1196 \\
6 & 14 & 0.3353 & $\text{Mixed}\leftrightarrow\text{Fast}$ & 0.0883
& 7 & 17 & 0.3857 & $\text{Mixed}\leftrightarrow\text{Fast}$ & 0.1063 \\
6 & 15 & 0.2995 & $\text{Mixed}\leftrightarrow\text{Fast}$ & 0.0782
& 7 & 18 & 0.3535 & $\text{Mixed}\leftrightarrow\text{Fast}$ & 0.0960 \\
6 & 16 & 0.2691 & $\text{Mixed}\leftrightarrow\text{Fast}$ & 0.0716
& 7 & 19 & 0.3252 & $\text{Mixed}\leftrightarrow\text{Fast}$ & 0.0882 \\
6 & 17 & 0.2433 & $\text{Mixed}\leftrightarrow\text{Fast}$ & 0.0679
& 7 & 20 & 0.3002 & $\text{Mixed}\leftrightarrow\text{Fast}$ & 0.0825 \\
6 & 18 & 0.2213 & $\text{Mixed}\leftrightarrow\text{Fast}$ & 0.0669
& 7 & 21 & 0.2781 & $\text{Mixed}\leftrightarrow\text{Fast}$ & 0.0787 \\
6 & 19 & 0.2023 & $\text{Mixed}\leftrightarrow\text{Fast}$ & 0.0683
& 7 & 22 & 0.2585 & $\text{Mixed}\leftrightarrow\text{Fast}$ & 0.0765 \\
7 &  7 & --     & -- & 0.5396
& 7 & 23 & 0.2410 & $\text{Mixed}\leftrightarrow\text{Fast}$ & 0.0759 \\
7 &  8 & 0.6280 & $\text{Marginal}\leftrightarrow\text{Fast}$ & 0.4445
& 7 & 24 & 0.2255 & $\text{Mixed}\leftrightarrow\text{Fast}$ & 0.0768 \\
\hline
\end{tabular}
\caption{Critical hint density $\rho_{\rm c}$, minimum hint density
$\rho_{\rm min}$, and type of transition for $q=6$ and $q=7$,
from the infinite-horizon RS calculation.
We report all degrees $q\leq d<d_{\rm UNCOL}$, where
$d_{\rm UNCOL}=20$ for $q=6$ and $d_{\rm UNCOL}=25$ for $q=7$.
Dashes indicate that the system is described by the fast branch
(shallow reasoning) for all $\mu$. For these values 1RSB was not checked.}
\label{tab:additional_rs_thresholds}
\end{table*}

\begin{figure}
    \centering
    \includegraphics[width = 1.0\linewidth]{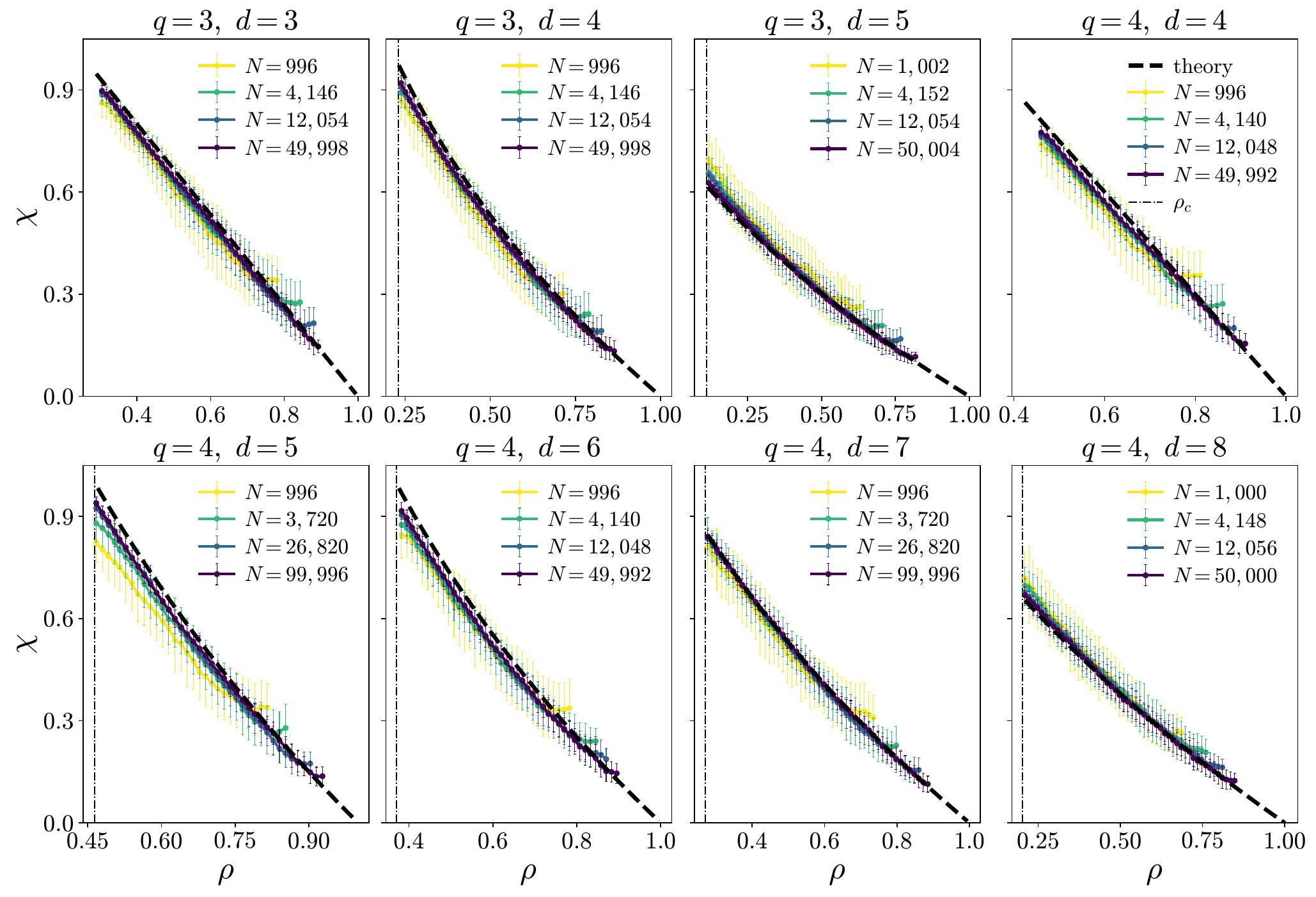}
    \caption{\textbf{Experimental vs theoretical $\chi$ parameter.} For $(q,d)=(3,3),(3,4),(3,5),(4,4),(4,5),(4,6),(4,7),(4,8)$, we consider $n=72$ different greedily sampled Sudokus for different sizes $N$ and extract $\chi$ at different densities $\rho$ by fitting the tails $1-\mP(t)$ (see Eq.~\eqref{eq:exp_cum}). We average the fitted slopes over instances and exponentiate the result to obtain $\chi$. The error bars are the standard deviation of the slope over instances, propagated to $\chi$. Note that when the theoretical prediction can not be easily seen is because it is superimposed to the experimental values.}
    \label{fig:exp_vs_th_chi}
\end{figure}

\textbf{Comparison between the experimental and the theoretical $\chi$ parameter.}
In Section~\ref{sec:Analytical results}, we link the stability parameter $\chi$ of the saddle point associated to the fast branch to the shape of the cumulative in the shallow reasoning regime (see Eq.~\eqref{eq:chi_cum}). We want to  extract an experimental measurement of the $\chi$ parameter. To do this we consider the experimental cumulative distribution $\mP(t)$ ($t$ being the deduction time). Thus, to extract an experimental measurement of $\chi$ we fit
\begin{equation}
    \label{eq:exp_cum}
    1-\mP(t)\propto e^{t\log\chi}.
\end{equation}
Note that this description is only valid in the shallow reasoning regime, so we restrict ourselves to $\rho>\rho_{\rm c}$. We report in Figure~\ref{fig:exp_vs_th_chi} the $\chi(\rho)$ curves obtained for the $(q,d)$ pairs considered. The experimental curves are close to the theoretical ones, but deviate slightly as $\rho$ decreases and gets close to $\rho_{\mathrm{c}}$. Near the transition, the experimental cumulatives are not exactly exponential, and they are then harder to fit. We observed a similar behavior in Figure~\ref{fig:observables}, where, in the continuous transition case $q=4,d=5$, the scaling of the reasoning depth $T$ is no longer well defined. The cumulatives also have tails, due to finite-size effects. These tails become more important as $\rho$ decreases. Some details on how we fit the data, and on how this can affect the estimation of the error, are given below.

\begin{figure}
    \centering
    \includegraphics[width = 1.0\linewidth]{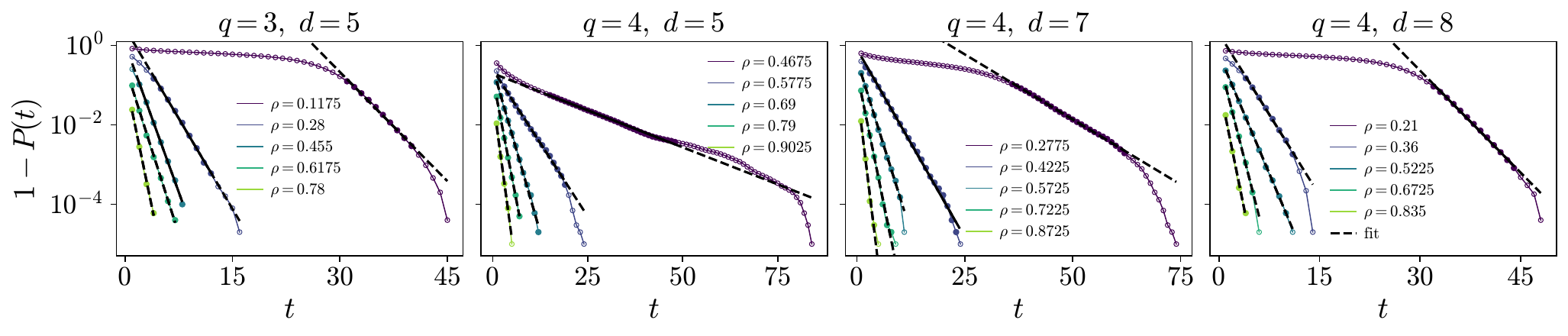}
    \caption{\textbf{Fits to the tails of the empirical cumulative distributions.} For $(q,d)=(3,5),(4,5),(4,7),(4,8)$, we show the empirical tails $1-\mP(t)$ for a single Sudoku instance at different $\rho$, along with the fitted curves. Plain dots represent the points considered for the fitting. Empty dots represent the points discarded for the fitting. The sizes of the Sudokus are $N=5\times10^4$ for $(q,d)=(3,5),(4,8)$ and $N=10^5$ for $(q,d)=(4,5),(4,7)$.
    }
    \label{fig:fitting}
\end{figure}

\textit{Comments on the fitting.}
In order to fit Eq.~\eqref{eq:exp_cum} at a given $\rho$ and for a given Sudoku instance, we draw the log-rescaled cumulative and select the linear region of interest (i.e. where the cumulative exhibits an exponential behavior). This is done automatically in the code by selecting a window of times $[t_\mathrm{min}, t_\mathrm{max}]$ on which the log-rescaled cumulative is linear, up to a small tolerance. Among the possible windows, we keep the one that determines the slope most precisely, with the constraint that the window is long enough and located in the middle of the decay of the cumulative. We consider this as a reasonable choice since the last rounds, where only a few cells remain undetermined, are dominated by finite size effects, and the first rounds are not yet in the exponential regime. We do this for different $(q,d)$, $N$, $\rho$ and $n=72$ greedily sampled Sudoku instances. Each fit gives a slope, and $\chi$ is the exponential of this slope. We average the slope over the Sudoku instances and exponentiate the result to obtain the $\chi(\rho)$ curves. The error bars are the standard deviation of the slope over the instances, propagated to $\chi$. Note that these error bars only account for the variability between instances, and not for the systematic uncertainty due to the choice of the fitting window, so the actual error may be larger, especially close to $\rho_{\rm c}$ where the cumulative is not exactly exponential. See in Figure~\ref{fig:fitting} some representative examples on how we fit the experimental cumulatives.

\subsection{Description of all the greedy design methodologies}\label{app:greddy_desing}

\begin{figure}[t]
    \centering
    \includegraphics[width=\linewidth]{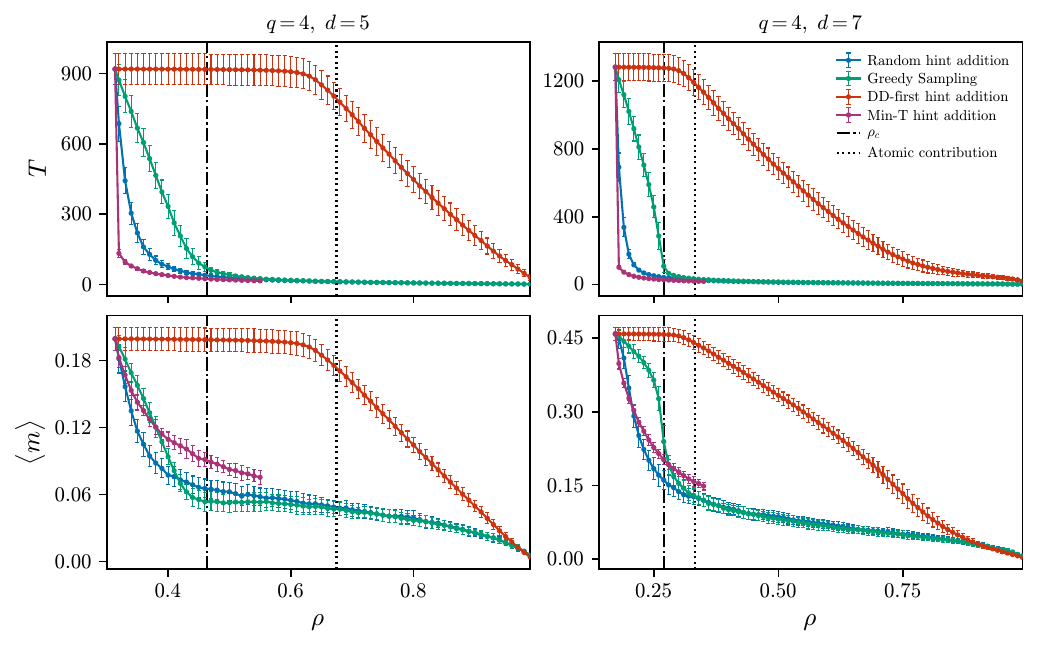}
    \caption{\textbf{Comparison of the greedy sampling procedures. }
    \textit{Left column.} $q=4$, $d=5$. \textit{Right column.} $q=4$, $d=7$. \textit{Top row.} Reasoning depth $T$ vs $\rho$ for the different sampling procedures. \textit{Bottom row.} Seriality order parameter $\langle m\rangle$ vs $\rho$. It can be appreciated that for DD-first generated Sudokus the deep vs shallow reasoning transition is not present. The dash-dotted line marks $\rho_{\rm c}$. The dotted line marks $\mP^{(\infty)}(0^+)$ for a typical Sudoku at hint density $\rho_{\rm min}^{\rm greedy}$: it is the hint density at which the nodes deduced in the first rounds have all been revealed, and where we expect $T$ to start decreasing for DD-first generated Sudokus. The size of the graphs considered in this figure is $N=25000$. }
    \label{fig:app_procedures}
\end{figure}
The greedy procedure described above reliably reaches hint densities within the deep reasoning phase, where the reasoning depth is large. In this section, we provide a further comparison of different numerical design procedures. For the reader's convenience, we recall the two procedures introduced in Section~\ref{sec:finite_depth} and describe a third, DD-first hint addition. All three start from a greedily designed Sudoku at $\rho\simeq\rho_{\rm min}^{\rm greedy}$ and reveal hidden nodes one at a time until a target hint density $\rho$ is reached. They differ only in which node is revealed at each step.
\begin{enumerate}
\item[\textit{a)}] \textit{Random hint addition}. The first procedure is \textit{Random hint addition}, which reveals uncolored nodes uniformly at random until the desired hint density is reached. This is the procedure used to produce the second plot in Figure~\ref{fig:entropy_vs_rho}, and it produces Sudokus with a reasoning depth $T$ smaller than that of greedily designed Sudokus at the same hint density. In particular, these Sudokus have a reasoning depth compatible with a $\log N$ scaling for $\rho\leq\rho_{\rm c}$.
\item[\textit{b)}] \textit{Min-$T$ addition.} The second procedure is called Min-$T$ hint addition. At each iteration, we reveal the node that gives the smallest reasoning depth $T$. This is the procedure used to produce the third plot in Figure~\ref{fig:entropy_vs_rho}. Sudokus designed with this approach have  a reasoning depth that is compatible with a $T=O(1)$ scaling, even at $\rho\leq \rho_{\rm c}$. This is  numerically the slowest of all the procedures, as choosing a node requires comparing the depth obtained by revealing each of the hidden nodes. 

\item[\textit{c)}] \textit{DD-first hint addition.} For comparison we also consider a procedure that reveals the hidden nodes in the order in which DD deduces them, starting from those deduced at the first round. This procedure requires no search over the hidden nodes, and revealing all the nodes of the first $r$ rounds reduces $T$ by exactly $r$. Since an extensive number of nodes is deduced in the first rounds (Section~\ref{sec:Analytical results}), $T$ decreases slowly and stays large over a wide range of hint densities. Note that this procedure does not exactly maximize $T$.
\end{enumerate}

In Figure~\ref{fig:app_procedures}, we compare $T$ vs $\rho$ and the seriality $\langle m\rangle$ vs $\rho$ for the four procedures, for $q=4$ with $d=5$ and $d=7$, on graphs of identical size $N=2.5\times10^4$. Starting from $\rho^{\rm greedy}_{\rm min}$, Min-$T$ makes $T$ decrease fast as $\rho$ increases, and well within the deep reasoning phase it reaches smaller $T$ than DD-first does near $\rho=1$. Moreover, at such densities the depth of Min-$T$ Sudokus seemingly scales as $O(1)$ with $N$ (see Section~\ref{sec:finite_depth}). This shows once again by how much the reasoning depth can change depending on the way the Sudokus are sampled, even at the same hint  density. This makes it even more surprising that the simple \textit{greedy sampling} procedure is able to produce Sudokus that have a seriality close to the seriality of thermodynamically typical Sudokus (see  Figure~\ref{fig:observables}). Note also that Sudokus generated with DD-first hint addition present a plateau in the reasoning depth. This is expected for these values of $q$ and $d$ (assuming that the Sudokus at $\rho_{\rm min}^{\rm greedy}$ are close to typical Sudokus). Indeed, typical Sudokus are in the deep reasoning regime (they are described by either the mixed or marginal branch) for these values of $\rho$, $q$, and $d$. We showed that at the beginning of a deep deductive process (i.e. at $t=O(1)$) an extensive fraction of nodes is deduced. The fraction of nodes known after the first rounds is $\mP^{(\infty)}(0^+)$, including the original hints. The fraction of nodes newly deduced in the first rounds is therefore $\mP^{(\infty)}(0^+)-\rho$ (see Figure~\ref{comparisoncumulative}). In DD-first hint addition we progressively reveal the nodes that would be deduced in subsequent DD rounds. Thus, until we reach a hint density equal to $\lim_{m\to 0}\mP^{(\infty)}(m)$, the reasoning depth is expected to remain approximately constant.

\subsection{Critical and minimal hint densities at larger \texorpdfstring{$q$}{q}.}\label{A4}

We now briefly discuss the RS predictions for $\rho_{\rm c}$ and $\rho_{\rm min}$ in different regimes of $d$ as $q$ grows. In particular, we show that, for some choices of $d$, increasing $q$ leads to $\rho_{\rm min}>\rho_{\rm c}$. In these cases, the system is described by the fast branch for all thermodynamically accessible hint densities $\rho>\rho_{\rm min}$. This differs from the case $d=q$, for which the fast-branch solution satisfies both the accessibility and linear stability conditions of the fast branch for every $\mu\in(-\infty,\infty)$ (and thus no reasoning transition is present). If instead $\rho_{\rm c}$ exist but $\rho_{\rm min}>\rho_{\rm c}$, the marginal branch or the mixed branch describe the system below $\rho_{\rm c}$, but $s(\rho_{\rm c})$ is negative, so the reasoning transition is not thermodynamically accessible.

We illustrate this behavior by plotting $\rho_{\rm min}$ and $\rho_{\rm c}$ as functions of $q$ for $d=q+k$, with fixed $k\geq1$. For the values of $k$ considered, the two thresholds cross as $q$ increases, after which $\rho_{\rm min}>\rho_{\rm c}$ and the system exhibits shallow reasoning at all thermodynamically accessible hint densities. The crossing shifts to larger $q$ as $k$ increases, so the reasoning transition remains accessible over a wider range of $q$ when $d-q$ is larger.

\begin{figure}[t]
    \centering
    \includegraphics[width=\linewidth]{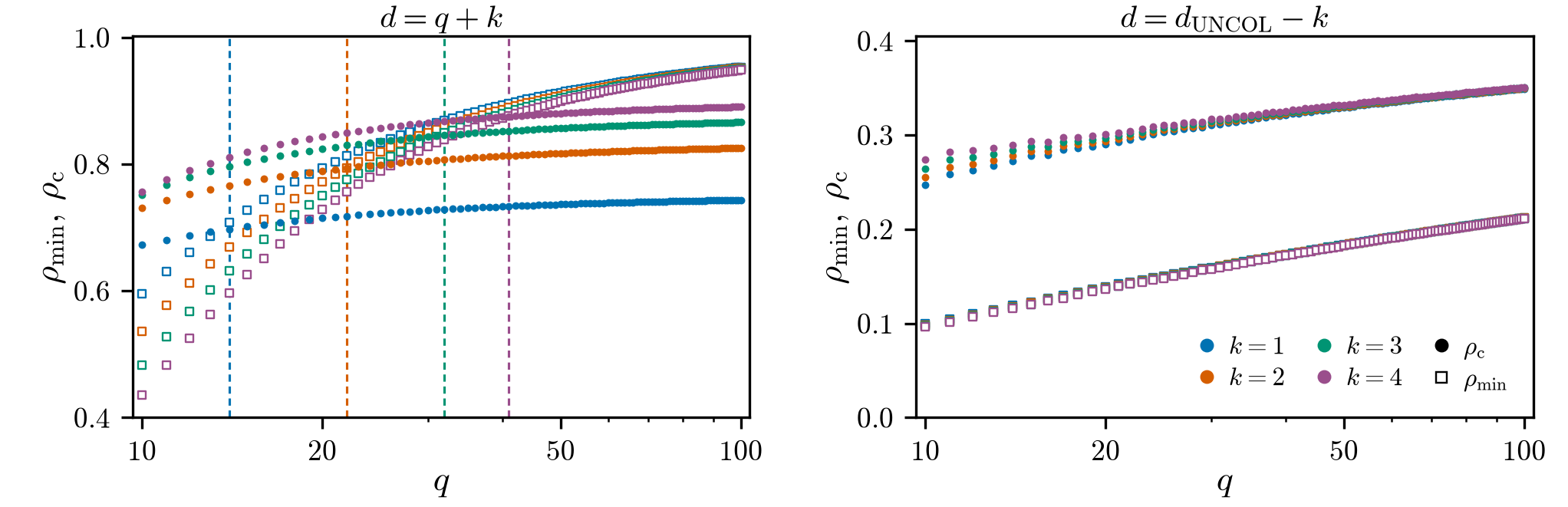}
    \caption{\textbf{$\rho_{\rm min}$ and $\rho_{\rm c}$ as functions of $q$ for different scalings of $d$.}
    \textit{(Left)} $\rho_{\rm min}$ and $\rho_{\rm c}$ for $d=q+k$, with fixed $k\geq1$. Open squares mark $\rho_{\rm min}$ and filled circles mark $\rho_{\rm c}$. Each vertical dashed line marks the first plotted $q$ with $\rho_{\rm min}>\rho_{\rm c}$. When $\rho_{\rm min}>\rho_{\rm c}$, the system is described by the fast branch at all thermodynamically accessible hint densities.
    \textit{(Right)} The same thresholds for $d=d_{\rm UNCOL}-k$, with fixed $k$, where $d_{\rm UNCOL}$ is the colorability threshold. For all cases shown, $\rho_{\rm min}<\rho_{\rm c}$, so typical Sudokus exhibit deep reasoning in the thermodynamically accessible interval $\rho_{\rm min}<\rho<\rho_{\rm c}$.
    All results are obtained from the RS theory introduced in Section~\ref{sec:Analytical results}.}
    \label{fig:highq}
\end{figure}

We also plot the same thresholds for $d=d_{\rm UNCOL}-k$, with $k$ fixed as $q$ grows, where we estimate the colorability threshold $d_{\rm UNCOL}$ using the method of \cite{zdeborova2007phase}. In this regime, we find $\rho_{\rm min}<\rho_{\rm c}$ throughout the range of $q$ considered, so the reasoning transition remains thermodynamically accessible. All of this is shown in Figure~\ref{fig:highq}.

\section{Dynamical cavity method and the shooting equations for finite-time-horizon}
\label{app:finiteT}

We now detail the analytical methods used to obtain the order parameter and the quantity of interest. The starting point of this theory is the Backtracking Dynamical Cavity Method \cite{behrens2023backtracking,behrens2024graphca}. We will then take the $\Th\to\infty$ limit of dynamical cavity equations by building upon the work  developed in \cite{guggiola2015contagious,braunstein2016large}. This first appendix details the procedure used to obtain the finite $\Th$ dynamical system \Eq{eq:system} in the main.

\textbf{The Backtracking Dynamical Cavity Method.} The probability distribution in \Eq{eq:eqmesure} of the main admits an edge dual factor graph representation, and thus the entropy and relevant observables can be computed through Belief Propagation (under the RS assumption), and they can be written down in terms of cavity messages (the probability distribution has the same form as the one in \cite{behrens2023backtracking,behrens2024graphca}). The messages $\psi^{i\to j}(z_i,z_j)$, where we write $z_i=(t_i,x_i)$ for compactness, obey the backtracking dynamical cavity equations

\begin{equation}\label{eq:BP}
\begin{aligned}
 \psi^{i\to j}(z_i,z_j)=\frac{1}{Z^{i\to j }}\indi[x_i\neq x_j]e^{\mu\delta_{t_i,0}}
 \times\sum_{\{z_k\}_{k\in \partial i/j}}
 \mathcal A^{(\Th)}(\{z_k\}_{k\in\partial i }\cup z_i)
 \times\prod_{k\in\partial i/j}\psi^{k\to i}(z_k,z_i).
\end{aligned}
\end{equation}
See \cite{behrens2023backtracking,behrens2024graphca} for more details. The messages are color symmetric, meaning that for every $x_i\neq x_j$ the messages are the same. Thus, we can only consider the messages with $x_i=1$, $x_j=2$. Therefore, we can write the messages in terms of $t_i$ and $t_j$ only and we denote them as $\psi^{i\to j}(t_i,t_j)$. The free entropy  can be written as (see again \cite{behrens2023backtracking,behrens2024graphca} for the derivation)
\begin{equation}
\begin{aligned}
   \Phi(\mu)&=\frac 1N\sum_i \ln Z_i-\frac 1N\sum_{ij} \ln 
   Z_{ij},\\
   Z_i&=q\sum_{t_i}\sum_{\substack{\{x_j,t_j\}_{j\in\partial i}\\x_j\neq 1}}e^{\mu\delta_{t_i,0}}\mathcal{A}^{(\Th)}(\{t_j,x_j\}_{j\in\partial i}\cup t_i)\prod_{j\in\partial i}\psi^{j\to i}(t_j,t_i),\\
   Z_{ij}&=q(q-1)\sum_{t_i,t_j}\psi^{i\to j}(t_i,t_j)\psi^{j\to i}(t_j,t_i).
   \end{aligned}
   \label{eq:free_entropy_Z_i_Z_ij}
\end{equation}
The factors $q$ and $q(q-1)$ come from the fact that the expressions for these quantities still contain sums over colors $\sum_{x_i}$  $\sum_{x_i,x_j}$. The specific colors do not matter for the messages, but we must still sum over all possible color assignments (keeping in mind the coloring constraint). We note that in the expression above a global multiplying  constant (of the messages) does not change the value of the free entropy $\Phi$ (i.e. the normalization does not matter). The average hint density is given by $\rho(\mu)=\partial_\mu\Phi(\mu)$, while the entropy density is $s(\rho(\mu))=\Phi(\mu)-\mu\rho(\mu)$. Note that the entropy here depends on $\mu$ (this $\mu$ plays the role of a chemical potential that determines the hint density). We therefore scan over $\mu\in(-\infty,\infty)$, computing the corresponding values of $\rho(\mu)$ and $s(\mu)$. The latter gives the logarithm of the number of Sudokus per node at hint density $\rho(\mu)$, thus allowing us to obtain $s(\rho)$ parametrically. This method also allows to determine the properties of the typical Sudokus (in the thermodynamic limit $N\to\infty$) at a certain $\rho$. As we work on $d-$regular graphs the messages can be taken uniform, and thus $\psi^{i\to j}=\psi^\to$ for each $(i,j)\in E$ (we recall that $G=(V,E)$ is the graph). The free entropy reads in particular 
{\small
\begin{equation}
\begin{aligned}
   \Phi(\mu)&=\ln Z_{\rm fac}\!-\!\frac{d}{2}\ln Z_{\rm var},\,\, 
   Z_{\rm fac}=q\!\sum_{t}\!\sum_{\substack{\{x_k,\tau_k\}_{k=1}^{d}\\x_k\neq 1}}\!e^{\mu\delta_{t,0}}\mathcal{A}^{(\Th)}(\{\tau_k,x_k\}_{k=1}^{d}\cup t)\prod_{k=1}^{d}\psi^{\to}(\tau_k,t), \,\,  Z_{\rm var}=q(q-1)\!\sum_{\tau,t}\!\psi^{\to}(t,\tau)\psi^{\to }(\tau,t),
   \end{aligned}
\end{equation}
}
while the messages are given by
\begin{equation}\label{eq:th_uniform_messages}
    \psi^{\to}(t,\tau)=\frac{1}{Z^{\to }}e^{\mu\delta_{t,0}}\!\sum_{\substack{\{x_k,\tau_k\}_{k=1}^{d-1}\\x_k\neq 1}}\!\mathcal A^{(\Th)}(\{x_k,
    \tau_k\}_{k=1}^{d-1}\cup t\cup \tau)\prod_{k=1}^{d-1}\psi^\to(\tau_k,t).
\end{equation}
Where again the proportionality constant does not matter. This is called a single edge recursion. We will refer to the node previously denoted by $i$ as the center, and to its singled-out neighbor, previously denoted by $j$, as the neighbor (we assume that the color of the center is $1$, the color of the neighbor when needed is $2$).
The quantity we are mainly interested in  is the cumulative distribution of deduction times $\mP^{(\Th)}(t)$, for the typical Sudokus at a certain $\rho$: 
\begin{equation}
\mP^{(\Th)}(t)=\frac{q(q-1)}{Z_{\rm var}}\sum_{\ell=0}^t\!\sum_{\ell'=0}^{\Th} \psi^{\to}(\ell,\ell')\psi^\to(\ell',\ell).  
\end{equation}
Equivalently, we will also consider the corresponding cumulative distribution of rescaled deduction times $m=t/\Th$, still denoted as  $\mP^{(\Th)}(m)$ (with a slight overload of notation).

\textbf{Reduced representation of the Belief Propagation equations. }
To solve these equations, we first observe that the full dependence on the deduction times $t$ and $\tau$ is not needed, as a neighbor's deduction time $\tau$ matters only through its position relative to the time $t-1$ of the center (again, the center is the node that we previously called $i$). We can therefore distinguish between Early neighbors ($\tau\leq t-2$), Boundary neighbors ($\tau=t-1$), and Late neighbors ($\tau\geq t$). The messages can then be decompose in 3 \textit{sectors} as:
\begin{equation}
    \psi^{\to}(t,\tau)=\begin{cases}
       \E_t \quad {\rm if } \quad \tau\leq t-2,\\
        \B_t \quad {\rm if } \quad \tau= t-1,\\
        \L_t \quad {\rm if } \quad \tau\geq t. \\
    \end{cases}
\end{equation}
We now derive the expression of $\E_t$, $\B_t$ and $\L_t$. We note that for the early sector $t$ starts from 2, for the boundary sector $t$ starts from $1$, for the late sector $t$ starts from $0$. 
\paragraph{The late sector $\L_t$.}
We start from the expression of $\L_t$. If $t=0$ then the node is a hint, and the neighbors can be deduced at any time (i.e $\mathcal{A}^{(\Th)}$ does not enforce any constraint). Thus, from \Eq{eq:th_uniform_messages} we compute $\L_0$ as \begin{equation}\L_0=Ae^\mu \bigl[(q-1)\sum_{\tau=0}^{\Th}\psi^\to(\tau,0)\bigr]^{d-1}=Ae^\mu\bigl[\Y_0(q-1)\bigr]^{d-1},\end{equation} where $A={1}/{Z^\to}$, and we recognized the definition of $\Y_{t}$ from the main. We also note that $\X_0=\L_0$. 

We now consider $t\geq 1$.
We  notice that if a neighbor is late the constraint matrix can be written as
\begin{equation}\label{eq:th_A}
 \mathcal A^{(\Th)}(\{\tau_k,x_k\}_{k=1}^{d-1}\cup t\cup{\tau})
 =\prod_{\substack{a=2}}^{q}[1-M_a^{d-1}(t-1)]
 \times\left[1-\prod_{\substack{a=2}}^{q}[1-M_a^{d-1}(t-2)]\right], \,\,\tau\geq t, \,\, t\geq 1,
\end{equation}
where $M_a^{d-1}(u)=\prod_{k=1}^{d-1}\bigl(1-\indi[\tau_k\leq u]\delta_{a,x_k}\bigr)$ (we leave the dependence on $\tau_k$ and $x_k$ implicit). We also recall that the center has color $1$ and the singled-out neighbor has color $2$. To understand the expression above, note that, since the singled-out neighbor is Late, the remaining $d-1$ neighbors must collectively display all colors in ${2,\dots,q}$ by time $t-1$, but not yet by time $t-2$, for the center to be deduced precisely at time $t$. Now, $1-M_a^{d-1}(u)$ is equal to one if color $a$ is present among the remaining $d-1$ neighbors by time $u$. Therefore, the constraint $\mathcal{A}^{(\Th)}$ (for $\tau\geq t$) is equal to one precisely when all colors in ${2,\dots,q}$ are present by time $t-1$, but at least one of them is still missing at time $t-2$. It also follows that 
\begin{equation}\label{eq:th_AB}
 \mathcal A^{(\Th)}(\{\tau_k,x_k\}_{k=1}^{d-1}\cup t\cup{\tau})
 =\Bigr[\prod_{\substack{a=2}}^{q}[1-M_a^{d-1}(t-1)]\Bigl]
 -\Bigl[\prod_{\substack{a=2}}^{q}[1-M_a^{d-1}(t-2)]\Bigr]\indi[t\geq 2], \,\,\tau\geq t,\,\, t\geq 1,
\end{equation}
from the fact that if all the colors are present by time $t-2$, they are present at time $t-1$ also (and if $t=1$ the second term does not appear).
Substituting this expression in \Eq{eq:th_uniform_messages} we obtain, for $t\geq 1$
\begin{equation}\label{eq:th_partial_1}
    \frac {\L_t}A=\!\sum_{\substack{\{x_k,\tau_k\}_{k=1}^{d-1}\\x_k\neq 1}}\Bigr[\prod_{\substack{a=2}}^{q}[1-M_a^{d-1}(t-1)]\Bigl]\prod_{k=1}^{d-1}\psi(\tau_k,t)
 -\!\sum_{\substack{\{x_k,\tau_k\}_{k=1}^{d-1}\\x_k\neq 1}}\Bigl[\prod_{\substack{a=2}}^{q}[1-M_a^{d-1}(t-2)]\Bigr]\prod_{k=1}^{d-1}\psi(\tau_k,t)\indi[t\geq 2].
\end{equation}
We consider only the first term (the second one is equivalent). 
We start by noting that by the principle of inclusion exclusion,
\begin{equation}
   \prod_{\substack{a=2}}^{q}[1-M_a^{d-1}(t-1)]= \sum_{S\subseteq\{2,\dots q\}}(-1)^{|S|}\prod_{l\in S}M_l^{d-1}(t-1).
\end{equation}
This can be  proven immediately by induction over $q$ (or, intuitively, by expanding  the product and looking at how the different terms can be organized).   
Thus, with $u=t-1$, the first term in \Eq{eq:th_partial_1} can be written as
\begin{equation}\label{eq:th_derivation}
\begin{aligned}
\sum_{\substack{\{x_k,\tau_k\}_{k=1}^{d-1}\\x_k\neq 1}}\Bigr[\prod_{\substack{a=2}}^{q}[1-M_a^{d-1}(u)]\Bigl]&\prod_{k=1}^{d-1}\psi(\tau_k,t) = \sum_{\substack{\{x_k,\tau_k\}_{k=1}^{d-1}\\x_k\neq 1}} \sum_{S\subseteq\{2,\dots q\}}(-1)^{|S|}\prod_{l\in S}M_l^{d-1}(u)\prod_{k=1}^{d-1}\psi(\tau_k,t)\\
&=\sum_{S\subseteq\{2,\dots q\}}\sum_{\substack{\{x_k,\tau_k\}_{k=1}^{d-1}\\x_k\neq 1}}(-1)^{|S|}\prod_{l\in S}M_l^{d-1}(u)\prod_{k=1}^{d-1}\psi(\tau_k,t)\\
&=\sum_{S\subseteq\{2,\dots q\}}\sum_{\substack{\{x_k,\tau_k\}_{k=1}^{d-1}\\x_k\neq 1}}(-1)^{|S|}\prod_{k=1}^{d-1}\left( \psi(\tau_k,t)\prod_{l\in S}\bigl[1-\indi[\tau_k\leq u]\delta_{l,x_k}\bigr] \right)\\
&=\sum_{S\subseteq\{2,\dots q\}}(-1)^{|S|}\prod_{k=1}^{d-1}\left( \sum_{x_k\neq 1,\tau_k} \psi(\tau_k,t)-|S|\sum_{\tau_k=0}^{u} \psi(\tau_k,t)\right)\\
&=\sum_{S\subseteq\{2,\dots q\}}(-1)^{|S|}\bigl[(q-1) \Y_{t}-|S|\X_u\bigr]^{d-1},\\
&=\sum_{c=0}^{q-1}\binom{q-1}{c}(-1)^c[(q-1)\Y_{t}-c\X_u]^{d-1}.
\end{aligned}
\end{equation}
where we used the definition $\X_t=\sum_{\tau=0}^t\psi^\to(\tau,t)$, together with the identity $\X_t=\sum_{\tau=0}^t\psi^\to(\tau,t)=\sum_{\tau=0}^t\psi^\to(\tau,t+1)=\sum_{\ell=0}^t \L_\ell$, which follows from the fact that, for $\tau\leq t$, both $t$ and $t+1$ correspond to Late neighbors relative to $\tau$. Furthermore, we used the identity $\prod_{l\in S}\bigl[1-\indi[\tau_k\leq u]\delta_{l,x_k}\bigr]=1-\indi[\tau_k\leq u]\sum_{l\in S}\delta_{l,x_k}$, since all higher-order terms contain factors of the form $\delta_{l_1,x_k}\delta_{l_2,x_k}=0$ for $l_1\neq l_2$. Thus, defining $f(x,y)$ as
\begin{equation}\label{eq:def_f}
    f(x,y)=\sum_{c=0}^{q-1}\binom{q-1}{c}(-1)^c[(q-1)y-cx]^{d-1},
\end{equation}
we obtain 
\begin{equation}
   \L_t=A[f(\X_{t-1},\Y_{t})-\indi(t >1)f(\X_{t-2},\Y_{t})]\quad  t\geq 1.
\end{equation}
Note that  $f$ is a homogeneous polynomial of degree $d-1$, since $f(x,y)=y^{d-1}f\left(\frac{x}{y},1\right )$.
For simplicity, we note that $f(0,y)=0$ and thus by convention set $\X_{-1}=0$ in order to be able to remove the $\indi[t>1]$ term. 
Thus to summarize we  have for the late neighbors
\begin{equation}\label{eq:th_l}
    \L_0=\X_0=Ae^\mu[\Y_0(q-1)]^{d-1},\quad  \L_t=A[f(\X_{t-1},\Y_{t})-f(\X_{t-2},\Y_{t})]\quad  t\geq 1.
\end{equation}
\paragraph{The boundary sector $\B_t$.} The same analysis can be applied to the boundary sector $\B_t$, for $t\geq 1$. When the singled-out neighbor is Boundary, the constraint matrix reads
\begin{equation}
\mathcal A^{(\Th)}(\{\tau_k,x_k\}_{k=1}^{d-1}\cup t\cup\{\tau=t-1\})
=\prod_{a=3}^{q}[1-M_a^{d-1}(t-1)]
\times\left[1-\prod_{a=2}^{q}[1-M_a^{d-1}(t-2)]\right],
\qquad \tau=t-1,\quad t\geq 1.
\end{equation}
Indeed, since the singled-out neighbor is deduced at time $\tau=t-1$ and has color $2$, the remaining $d-1$ neighbors only need to display the colors $\{3,\dots,q\}$ by time $t-1$ for the center to be deduced at time $t$. However, at least one of the colors $\{2,\dots,q\}$ must still be missing at time $t-2$, as in the late sector. For $t=1$, the second factor is again equal to one.

Carrying out the same algebra as before, we obtain
\begin{equation}
\label{eq:B_t_g}
\B_t=A[g(\X_{t-1},\Y_t)-f(\X_{t-2},\Y_t)],
\qquad
g(x,y)=\sum_{c=0}^{q-2}\binom{q-2}{c}(-1)^c[(q-1)y-cx]^{d-1}.
\end{equation}
The only difference from the late sector is that, in the first term, the inclusion-exclusion sum runs over subsets $S\subseteq\{3,\dots,q\}$ rather than $S\subseteq\{2,\dots,q\}$, since color $2$ is already provided by the singled-out neighbor.
\paragraph{The Early Sector $\E_t$.} In this case $t\geq 2$, given that if a neighbor is early $\tau\leq t-2$. The singled out neighbor provides the color 2 both at time $t-1$ and $t-2$. Thus the constraint matrix is 
\begin{equation}
\mathcal A^{(\Th)}(\{\tau_k,x_k\}_{k=1}^{d-1}\cup t\cup\tau)
=\prod_{a=3}^{q}[1-M_a^{d-1}(t-1)]
\times\left[1-\prod_{a=3}^{q}[1-M_a^{d-1}(t-2)]\right],
\qquad \tau\leq t-2,\quad t\geq 2,
\end{equation}
given that all the colors $\{3,\dots ,q\}$ must be present at time $t-1$ but one must be missing at time $t-2$. 
So we obtain that, following the same algebra as before,
\begin{equation}
    \E_t=A[g(\X_{t-1},\Y_t)-g(\X_{t-2},\Y_t)] \quad t\geq 2.
\end{equation}

\paragraph{The reduced representation of the free entropy and the cumulative distribution of deduction times.}
The free entropy and the cumulative can also be written down in terms of $\X_t$ and $\Y_t$. We start from the cumulative distribution, and in particular we compute
\begin{equation}
\begin{aligned}
    &\sum_{\ell=0}^t\!\sum_{\ell'=0}^{\Th} \psi^{\to}(\ell',\ell)\psi^\to(\ell,\ell')=\sum_{\ell=0}^t\sum_{\ell'=0}^{\Th} \Bigl[\indi[\ell\geq \ell']\L_{\ell'}+\B_{\ell+1}\indi[\ell=\ell'-1]+\E_{\ell'}\indi[\ell\leq \ell'-2 ]\Bigr ]\psi^\to(\ell,\ell')\\
&=\sum_{\ell=0}^t\sum_{\ell'=0}^\ell \L_{\ell'}\psi^{\to}(\ell,\ell')+\sum_{\ell=0}^{t}\B_{\ell+1}\psi^{\to}(\ell,\ell+1)+\sum_{\ell=0}^t\sum_{\ell'=\ell+2}^{\Th}\E_{\ell'}\psi^{\to}(\ell,\ell')\\
    &=\sum_{\ell=0}^{t}\!\Bigl[\E_\ell\sum_{\ell'=0}^{\ell-2}\L_{\ell'}+\B_{\ell+1}\L_\ell+\L_\ell\sum_{\ell'=\ell+2}^{\Th}\E_{\ell'}+\bigl(\L_\ell\bigr)^2+\L_{\ell-1}\B_\ell\Bigr]\\
    &=\sum_{\ell=0}^{t}\!\Bigl[\E_\ell \X_{\ell-2}+\B_{\ell+1}\L_\ell+\L_\ell\biggl(\Y_\ell-\X_{\ell}-\B_{\ell+1}\biggr)+\bigl(\L_\ell\bigr)^2+\L_{\ell-1}\B_\ell\Bigr]\\
    &=A\sum_{\ell=2}^{t}\Bigl[\X_{\ell-2}\bigl(g(\X_{\ell-1},\Y_\ell)-g(\X_{\ell-2},\Y_\ell)\bigr)\Bigr]+\sum_{\ell=0}^t\L_\ell\!\biggl(\Y_\ell-\X_\ell+\L_\ell\biggr)+\sum_{\ell=0}^t\L_{\ell-1}\B_\ell\\
    &=A\sum_{\ell=2}^{t}\Bigl[\X_{\ell-2}\bigl(g(\X_{\ell-1},\Y_\ell)-g(\X_{\ell-2},\Y_\ell)\bigr)\Bigr]+\sum_{\ell=1}^t(\X_\ell-\X_{\ell-1})(\Y_\ell-\X_{\ell-1}) +\X_0\Y_0\\ &\quad\quad\quad\quad\quad\quad\quad\quad\quad\quad\quad\quad\quad\quad\quad\quad +A\sum_{\ell=0}^t(\X_{\ell-1}-\X_{\ell-2})\bigl(g(\X_{\ell-1},\Y_\ell)-f(\X_{\ell-2},\Y_\ell)\bigr),
    \end{aligned}
\end{equation}
where we used $\Y_t=\sum_{\ell=0}^{\Th}\psi(\ell,t)=\X_t+\B_{t+1}+\sum_{\ell=t+2}^{\Th}\E_\ell$, and for notational simplicity we set $\E_\ell$ and $\B_\ell$ to zero outside their ranges of definition, and $\X_\ell$ and $\L_\ell$ to zero for $\ell<0$.
Thus all in all $\mP^{(\Th)}(t)$ reads
\begin{multline}
    \mP^{(\Th)}(t)=\frac{q(q-1)}{Z_{\rm var}}\Biggl\{A\sum_{\ell=2}^{t}\Bigl[\X_{\ell-2}\bigl(g(\X_{\ell-1},\Y_\ell)-g(\X_{\ell-2},\Y_\ell)\bigr)\Bigr]+\sum_{\ell=1}^t(\X_\ell-\X_{\ell-1})(\Y_\ell-\X_{\ell-1}) +\X_0\Y_0\\  +A\sum_{\ell=1}^t(\X_{\ell-1}-\X_{\ell-2})\bigl(g(\X_{\ell-1},\Y_\ell)-f(\X_{\ell-2},\Y_\ell)\bigr)\Biggr\}.
\end{multline}
Regarding the entropy, $Z_{\rm var}$ can be obtained by noting that $\mP^{(\Th)}(\Th)=1$.  Still, for $Z_{\rm var}$ a more compact expression can be obtained by setting $t=\Th$ in the second line of the previous derivation
\begin{equation}
\begin{aligned}
    Z_{\rm var}&= q(q-1)\sum_{\ell=0}^{\Th}\sum_{\ell'=0}^{\Th}\psi^{\to}(\ell,\ell')\psi^{\to}(\ell',\ell)\\
    &=q(q-1)\Biggl\{2\sum_{\ell=0}^{\Th}\sum_{\ell'=\ell}^{\Th}\psi^\to(\ell,\ell')\psi^\to(\ell',\ell)-\sum_{\ell=0}^{\Th}\bigl(\L_{\ell}\bigr)^2\Biggr\}\\
    &=q(q-1)\Biggl\{2\sum_{\ell=0}^{\Th}\L_\ell\sum_{\ell'=\ell}^{\Th}\psi^\to(\ell',\ell)-\sum_{\ell=0}^{\Th}\bigl(\L_{\ell}\bigr)^2\Biggr\}\\
    &=q(q-1)\Biggl\{\sum_{\ell=0}^{\Th}\Bigl[2\L_\ell\bigl(\Y_\ell-\X_{\ell-1}\bigr)-\bigl(\L_{\ell}\bigr)^2\Bigr]\Biggr\}\\
    &=q(q-1)\Biggl\{\sum_{\ell=0}^{\Th}\Bigl[2\Y_\ell\bigl(\X_\ell-\X_{\ell-1}\bigr)-\bigl(\X_{\ell}\bigr)^2+\bigl(\X_{\ell-1}\bigr)^2\Bigr]\Biggr\}\\
    &=q(q-1)\Biggl\{\sum_{\ell=0}^{\Th}2\Bigl[\Y_\ell\bigl(\X_\ell-\X_{\ell-1}\bigr)\Bigr]-\bigl(\X_{\Th}\bigr)^2\Biggr\},
    \end{aligned}
\end{equation}
given that the term $\psi^{\to}(\ell,\ell')\psi^{\to}(\ell',\ell)$ is symmetric.

Regarding $Z_{\rm fac}$, we can follow the same reasoning used to derive the $\L_t$. The only difference is that, in this case, there is no singled-out neighbor to consider: 
\begin{equation}
    \begin{aligned}
        Z_{\rm fac}&=q\!\sum_{t=0}^\Th \!\sum_{\substack{\{x_k,\tau_k\}_{k=1}^{d}\\x_k\neq 1}}\!e^{\mu\delta_{t,0}}\mathcal{A}^{(\Th)}(\{\tau_k,x_k\}_{k=1}^{d}\cup t)\prod_{k=1}^{d}\psi^{\to}(\tau_k,t)\\
        &=q(q-1)^{d}e^{\mu}\bigl(\Y_0\bigr)^{d}+q\sum_{t=1}^{\Th}\sum_{\substack{\{x_k,\tau_k\}_{k=1}^{d}\\x_k\neq1}}\!\mathcal{A}^{(\Th)}(\{\tau_k,x_k\}_{k=1}^{d}\cup t)\prod_{k=1}^{d}\psi^{\to}(\tau_k,t).
    \end{aligned}
\end{equation}
The constraint matrix is  virtually identical to the one in Eq.~\eqref{eq:th_A}, with the only difference being that instead of having $M_a^{d-1}$ we have now $M_a^{d}$ (because we do not have a singled out neighbor). So carrying out  the same exact derivation as in \Eq{eq:th_derivation} we find 
\begin{equation}\label{eq:Z_fac_W}
        Z_{\rm fac}
        =q(q-1)^{d}e^{\mu}\bigl(\Y_0\bigr)^{d}+q\sum_{t=1}^{\Th}\Bigl[W(\X_{t-1},\Y_t)-W(\X_{t-2},\Y_{t})\Bigr].
\end{equation}
 $W(x,y)$ is defined similarly as $f(x,y)$:
\begin{equation}\label{eq:def_W}
    W(x,y)=\sum_{c=0}^{q-1}\binom{q-1}{c}(-1)^c[(q-1)y-cx]^{d},
\end{equation}
where again $W(0,y)=0$ and in the expression \eqref{eq:Z_fac_W} above we stick for notational simplicity to the convention $\X_{-1}=0$.
Thus, once $\X_t$ and $\Y_t$ are known, all observables of interest can be computed directly, without explicitly determining $\E_t$, $\L_t$, and $\B_t$.

\textbf{From the $\E_t$, $\L_t$, and $\B_t$ equations to a  dynamical system for $\X_t$ and $\Y_t$.}
We want to determine some expressions for $\X_t$ and $\Y_t$.  We note that (this has been used above multiple times)
\begin{equation}
    \X_0=\L_0=Ae^\mu\bigl[\Y_0(q-1)\bigr]^{d-1},\quad \X_1-\X_0=\L_1,\quad \X_t-\X_{t-1}=\L_t \quad \rm{for} \quad t\geq 2
\end{equation}
and substituting the expression of $\L_t$ from \Eq{eq:th_l} one obtains the recursion (and the boundary conditions) for $\X_t$ given in  \Eq{eq:system}.
Similarly for $\Y_t$ we use (for $1\leq t\leq \Th-1$)
\begin{equation}
\begin{aligned}
    \Y_t-\Y_{t-1}&=\bigl(\X_t+\B_{t+1}+\sum_{\ell=t+2}^{\Th}\E_\ell-\X_{t-1}-\B_{t}-\sum_{\ell=t+1}^{\Th}\E_\ell\bigr) \\
    &=\bigl(\X_t-\X_{t-1}+\B_{t+1}-\B_{t}-\E_{t+1}\bigr)\\
    &=A\bigl(f(\X_{t-1},\Y_{t})-f(\X_{t-2},\Y_{t})+g(\X_{t},\Y_{t+1})-f(\X_{t-1},\Y_{t+1})-\\& \quad\quad\quad g(\X_{t-1},\Y_{t})+f(\X_{t-2},\Y_{t})-g(\X_{t},\Y_{t+1})+ g(\X_{t-1},\Y_{t+1})\bigr)\\
    &=A\bigl(f(\X_{t-1},\Y_{t})-f(\X_{t-1},\Y_{t+1})-g(\X_{t-1},\Y_{t})+ g(\X_{t-1},\Y_{t+1})\bigr)\\
    &=A\bigl[-h(\X_{t-1},\Y_t)+h(\X_{t-1},\Y_{t+1})\bigr], \quad 1\leq t\leq \Th-1
    \end{aligned}
\end{equation}
where we defined $h=g-f$.
For $t=\Th$ one has $\Y_{\Th}=\X_{\Th}$, while for $\Th\geq1$ it also holds that \begin{equation}
    \Y_{\Th-1}=\X_{\Th-1}+\B_{\Th}=\Y_{\Th}+A\bigl[g(\X_{\Th-1},\Y_{\Th})-f(\X_{\Th-1},\Y_{\Th})\bigr]=\Y_{\Th}+Ah(\X_{\Th-1},\Y_{\Th})
\end{equation}
All in all the explicit expression of $\X_t, \Y_t$, together with the expression of the observables of interest are the following 
    \begin{equation}\label{eq:system_app}
\begin{aligned}
\X_{t+1} &= \X_t + A\Bigl[f(\X_t,\Y_{t+1}) - f(\X_{t-1},\Y_{t+1})\Bigr], \qquad 1\leq t\leq \Th-1,\\
\X_0 &= Ae^\mu\bigl[(q-1)\Y_0\bigr]^{d-1}, \qquad \X_1 = \X_0 + Af(\X_0,\Y_1),\\[4pt]
\Y_{t-1} &= \Y_{t} + A\Bigl[h(\X_{t-1},\Y_{t}) - h(\X_{t-1},\Y_{t+1})\Bigr], \qquad 1\leq t\leq \Th-1,\\
\Y_{\Th} &= \X_{\Th}, \qquad \Y_{\Th-1} = \Y_{\Th} + Ah(\X_{\Th-1},\Y_{\Th}).
\end{aligned}
\end{equation}

\begin{align}
Z_{\rm var} &= q(q-1)\Biggl\{2\sum_{\ell=0}^{\Th}\Y_\ell(\X_\ell-\X_{\ell-1})-\bigl(\X_{\Th}\bigr)^2\Biggr\},\\
Z_{\rm fac} &= q(q-1)^d e^\mu(\Y_0)^d+q\sum_{t=1}^{\Th}\Bigl[W(\X_{t-1},\Y_t)-W(\X_{t-2},\Y_t)\Bigr].
\end{align}

\begin{align}\label{eq:app_eq_cumulative_B32}
\mP^{(\Th)}(t)=\frac{q(q-1)}{Z_{\rm var}}\Biggl\{
&A\sum_{\ell=2}^{t}\X_{\ell-2}\Bigl[g(\X_{\ell-1},\Y_\ell)-g(\X_{\ell-2},\Y_\ell)\Bigr] \nonumber\\
&+\sum_{\ell=1}^{t}(\X_\ell-\X_{\ell-1})(\Y_\ell-\X_{\ell-1})+\X_0\Y_0 \nonumber\\
&+A\sum_{\ell=1}^{t}(\X_{\ell-1}-\X_{\ell-2})\Bigl[g(\X_{\ell-1},\Y_\ell)-f(\X_{\ell-2},\Y_\ell)\Bigr]
\Biggr\}.
\end{align}

\begin{equation}\label{eq:app_system_end}
\Phi(\mu)=\ln Z_{\rm fac}-\frac{d}{2}\ln Z_{\rm var},\qquad \rho(\mu)=\partial_\mu\Phi(\mu),\qquad s(\mu)=\Phi(\mu)-\mu\rho(\mu).
\end{equation}

Note that in all the expression above we kept the value of $A$ explicit. This is the $\psi^{\to}(t,\tau)$ message normalization, given by $A=1/Z^{\to}$ (see Eq.~\eqref{eq:th_uniform_messages}). We do not need to know the numerical value of this quantity to determine the entropy, hint density and cumulative. This can be seen in the following way. Suppose that we consider two distinct  values of the constant, say $A=\frac{1}{Z^{\to}}$ and a second coefficient $A'$. Let $(\X_t,\Y_t)$ and $(\X_t',\Y_t')$ denote the trajectories
satisfying \Eq{eq:system_app} with coefficients $A$ and $A'$,
respectively. In particular, the primed trajectory obeys
\begin{equation}
    \X_{t+1}' = \X_t' + A'\Bigl[
    f(\X_t',\Y_{t+1}') - f(\X_{t-1}',\Y_{t+1}')
    \Bigr].
\end{equation}
and analogously for $\Y_t'$ and the boundary conditions. We can then notice that the original $\X_t,\Y_t$ and the $\X_t',\Y_t'$ will satisfy the following proportionality relationship
\begin{equation}
    \X_t'=\left(\frac {A}{A'}\right)^{\frac1{d-2}}\X_t, \quad     \Y_t'=\left(\frac {A}{A'}\right)^{\frac1{d-2}}\Y_t,\quad  \forall t\geq 0,
\end{equation}
which can be immediately verified by noting that (and using  $f(\lambda x,\lambda y)=\lambda^{d-1}f(x,y)$)
\begin{equation}
\begin{aligned}
    \X_{t+1} &= \X_t + A\Bigl[f(\X_t,\Y_{t+1}) - f(\X_{t-1},\Y_{t+1})\Bigr],\\
\left(\frac {A'}{A}\right)^{\frac1{d-2}}\X_{t+1}' &= \left(\frac {A'}{A}\right)^{\frac1{d-2}} \X_{t}'+A\left(\frac {A'}{A}\right)^{\frac {d-1}{d-2}}\Bigl[f(\X_t',\Y_{t+1}') - f(\X_{t-1}',\Y_{t+1}')\Bigr],\\
    \left(\frac {A'}{A}\right)^{\frac1{d-2}}\X_{t+1}' &= \left(\frac {A'}{A}\right)^{\frac1{d-2}} \X_{t}'+A'\left(\frac {A'}{A}\right)^{\frac 1{d-2}}\Bigl[f(\X_t',\Y_{t+1}') - f(\X_{t-1}',\Y_{t+1}')\Bigr],\\
    \X_{t+1}' &= \X_t' + A'\Bigl[f(\X_t',\Y_{t+1}') - f(\X_{t-1}',\Y_{t+1}')\Bigr], 
    \end{aligned}
\end{equation}
and similarly for $\Y_t$. In other words plugging different values of  $A$ and $A'$ in \Eq{eq:system_app} corresponds to trajectories that differ only due to a multiplicative constant. We now notice that $\X_t'$ and $\Y_t'$ give the same free entropy (and thus $\rho$) and the same cumulative distribution as for $\X_t$ and $\Y_t$. To show this we consider $Z_{\rm fac}'$ and $Z_{\rm var}'$ associated to $(\X',\Y')$. In particular
\begin{equation}
\begin{aligned}
    Z_{\rm var}' &= q(q-1)\Biggl\{2\sum_{\ell=0}^{\Th}\Y_\ell'(\X_\ell'-\X_{\ell-1}')-\bigl(\X_{\Th}'\bigr)^2\Biggr\}\\
    &= q(q-1)\left(\frac{A}{A'}\right)^{\frac{2}{d-2}}\Biggl\{2\sum_{\ell=0}^{\Th}\Y_\ell(\X_\ell-\X_{\ell-1})-\bigl(\X_{\Th}\bigr)^2\Biggr\}\\
    &= \left(\frac{A}{A'}\right)^{\frac{2}{d-2}}Z_{\rm var},\\
    Z_{\rm fac}' &= q(q-1)^d e^\mu(\Y_0')^d+q\sum_{t=1}^{\Th}\Bigl[W(\X_{t-1}',\Y_t')-W(\X_{t-2}',\Y_t')\Bigr]\\
    &= \left(\frac{A}{A'}\right)^{\frac{d}{d-2}}\Biggl\{q(q-1)^d e^\mu(\Y_0)^d+q\sum_{t=1}^{\Th}\Bigl[W(\X_{t-1},\Y_t)-W(\X_{t-2},\Y_t)\Bigr]\Biggr\}\\
    &= \left(\frac{A}{A'}\right)^{\frac{d}{d-2}}Z_{\rm fac}.
\end{aligned}
\end{equation}
where $Z_{\rm fac}$ and $Z_{\rm var}$ correspond to $X_t, Y_t$. 
Thus we have that the free entropy $\Phi(\mu)$ is the same for both $\X_t',\Y_t'$ and $\X_t,\Y_t$. Indeed,
\begin{equation}\label{eqb38}
    \Phi'(\mu)=\ln Z_{\rm fac}'-\frac{d}{2}\ln Z_{\rm var}'= \bcancel{\frac{d}{d-2}\ln\left(\frac{A}{A'}\right)} +\ln Z_{\rm fac}-\bcancel{\frac{d}{2}\frac{2}{d-2}\ln{\left(\frac{A}{A'}\right)}}-\frac d2\ln Z_{\rm var} = \Phi(\mu)
\end{equation}

One can analogously show (the algebra is identical) that the cumulative associated to  $A',\X',\Y'$ does not change. 
All in all, this means different $A$ will correspond to different $\X_t$ and $\Y_t$ (and if $A\neq 1/Z^{\to }$ these trajectories will not correspond to the normalized message $\psi$), but the value of the entropy, hint density, observables and cumulative will remain unchanged. So knowing the precise value of $1/Z^{\to }$ is not needed (unless one wants to actually determine the normalized messages).

\textbf{Some interesting properties of the $f$ and $h$ functions.}
We now briefly outline some interesting and useful properties of the functions $f$ and $h$.
We start by giving a second expression for $h$. Using $h=g-f$ and Pascal rule, we obtain
\begin{equation}
\begin{aligned}
h(x,y) &= \sum_{c=0}^{q-2}(-1)^c\binom{q-2}{c}[(q-1)y-cx]^{d-1} -\sum_{c=0}^{q-1}(-1)^c\binom{q-1}{c}[(q-1)y-cx]^{d-1}\\
       &=  \sum_{c=1}^{q-1}(-1)^c\left[\binom{q-2}{c}-\binom{q-1}{c}\right][(q-1)y-cx]^{d-1}\\
       &= \sum_{c=1}^{q-1}(-1)^{c-1}\binom{q-2}{c-1}[(q-1)y-cx]^{d-1}.
\end{aligned}
\end{equation}
We can also show the important identity $\partial_x f=\partial_y h$.
 Using $(q-1)\binom{q-2}{c-1}=c\binom{q-1}{c}$ after taking the derivative, we get
\begin{equation}
\begin{aligned}
\partial_y h(x,y) &= (d-1)(q-1)\sum_{c=1}^{q-1}(-1)^{c-1}\binom{q-2}{c-1}[(q-1)y-cx]^{d-2}\\
  &= (d-1)\sum_{c=1}^{q-1}(-1)^{c-1}c\binom{q-1}{c}[(q-1)y-cx]^{d-2}= \partial_x f(x,y).
\end{aligned}
\end{equation}
We now show that for $0\leq x\leq y$, the function $h$ is non-decreasing in $y$ and the function $f$ is non-decreasing in $x$.
We need to show only the first statement, given the identity above.
We consider this domain because $\X_t/\Y_t\leq1$.
Indeed, $\X_t=\sum_{\tau=0}^{t}\psi^{\to}(\tau,t)$ and $\Y_t=\sum_{\tau=0}^{\Th}\psi^{\to}(\tau,t)$, so $\X_t$ sums a subset of what is summed $\Y_t$ (and is thus smaller).

To show that $\partial_y h\geq0$, we write each power in the derivative as a  derivative evaluated at zero,
\begin{equation}\label{eq:B_41_taylor}
\begin{aligned}
\frac{\partial_y h(x,y)}{(q-1)(d-1)} &= \sum_{c=1}^{q-1}(-1)^{c-1}\binom{q-2}{c-1}[(q-1)y-cx]^{d-2}\\
&=\left.\partial_t^{d-2}\left[\sum_{c=1}^{q-1}(-1)^{c-1}\binom{q-2}{c-1}e^{[(q-1)y-cx]t}\right]\right|_{t=0}\\
&= \left.\partial_t^{d-2}\left[e^{[(q-1)y-x]t}(1-e^{-xt})^{q-2}\right]\right|_{t=0}\\
  &=\left.\partial_t^{d-2}\left[e^{(q-1)(y-x)t}(e^{xt}-1)^{q-2}\right]\right|_{t=0}\geq0.
\end{aligned}
\end{equation}
The inequality comes from that fact that, on $0\leq x\leq y$, both $e^{(q-1)(y-x)t}$ and $e^{xt}-1$ have nonnegative Taylor coefficients in $t$.
Their product in the last line therefore has a nonnegative coefficient of $t^{d-2}$.
The same calculation with $d-1$ derivatives gives $h\geq0$.
From $\partial_x f=\partial_y h\geq0$, it follows that $f$ is non-decreasing in $x$ at fixed $y$.

These properties give the monotonicity of $\X_t$ and $\Y_t$. Indeed, we have
\begin{equation}
\begin{aligned}
\X_t-\X_{t-1} &= \L_t\geq0, \qquad 1\leq t\leq\Th,\\
\Y_{\Th-1}-\Y_{\Th} &= A h(\X_{\Th-1},\Y_{\Th})\geq0,\\
\Y_t\geq\Y_{t+1} &\quad\Longrightarrow\quad
\Y_{t-1}-\Y_t = A\bigl[h(\X_{t-1},\Y_t)-h(\X_{t-1},\Y_{t+1})\bigr]\geq0,
\qquad 1\leq t\leq\Th-1.
\end{aligned}
\end{equation}
At each backward step, $\X_{t-1}\leq\X_{t+1}\leq\Y_{t+1}\leq\Y_t$.
So all in all, $\Y_{t-1}\geq\Y_t$ by backward induction, and $\X_t\geq\X_{t-1}$.

We also want to show that the following ratio is non-increasing for $0<x<1$,
\begin{equation}
    \frac{(1-x)\partial_x f(x,1)}{h(x,1)}.
\end{equation}
This ratio will be used in Appendix~\ref{app:exlusivity} to prove mutual exclusivity of physicality conditions of the various branches (which were already introduced in the Section~\ref{sec:Analytical results} and will be derived carefully in the next section).
Applying the binomial theorem to the single-sum expression for $h$ gives
\begin{equation}
\begin{aligned}
h(x,y) &= \sum_{c=1}^{q-1}(-1)^{c-1}\binom{q-2}{c-1}\bigl[(q-1)(y-x)+(q-1-c)x\bigr]^{d-1}\\
  &= \sum_{\ell=0}^{d-1}\binom{d-1}{\ell}(q-1)^{d-1-\ell}x^\ell(y-x)^{d-1-\ell}\left[\sum_{c=1}^{q-1}(-1)^{c-1}\binom{q-2}{c-1}(q-1-c)^\ell\right]\\
  &= \sum_{\ell=q-2}^{d-1}a_\ell x^\ell(y-x)^{d-1-\ell},\\
a_\ell &= \binom{d-1}{\ell}(q-1)^{d-1-\ell}\left.\partial_t^\ell(e^t-1)^{q-2}\right|_{t=0}>0, \qquad q-2\leq\ell\leq d-1.
\end{aligned}
\end{equation}
The inner sum is $\left.\partial_t^\ell(e^t-1)^{q-2}\right|_{t=0}$ by the binomial expansion of $(e^t-1)^{q-2}$.
For $q\geq3$, its Taylor series starts at degree $q-2$ and has positive coefficients from that degree onward.

Using $\partial_x f=\partial_y h$ and canceling the common factor $(1-x)^{d-1}$, we obtain
\begin{equation}
\frac{(1-x)\partial_x f(x,1)}{h(x,1)}
= \frac{\sum_\ell (d-1-\ell)a_\ell x^\ell(1-x)^{d-1-\ell}}{\sum_\ell a_\ell x^\ell(1-x)^{d-1-\ell}}
= d-1-\frac{\sum_\ell \ell a_\ell\bigl(\frac{x}{1-x}\bigr)^\ell}{\sum_\ell a_\ell\bigl(\frac{x}{1-x}\bigr)^\ell}.
\end{equation}
Since $x(1-x)\frac{d}{dx}\bigl(\frac{x}{1-x}\bigr)^\ell=\ell\bigl(\frac{x}{1-x}\bigr)^\ell$, the quotient rule gives
\begin{equation}\label{eq:fh_ratio_derivative}
x(1-x)\frac{d}{dx}\left[\frac{(1-x)\partial_x f(x,1)}{h(x,1)}\right]= \frac{\left[\sum_\ell \ell a_\ell\bigl(\frac{x}{1-x}\bigr)^\ell\right]^2 -\left[\sum_\ell a_\ell\bigl(\frac{x}{1-x}\bigr)^\ell\right]\left[\sum_\ell \ell^2 a_\ell\bigl(\frac{x}{1-x}\bigr)^\ell\right]}{\left[\sum_\ell a_\ell\bigl(\frac{x}{1-x}\bigr)^\ell\right]^2}.
\end{equation}

Now we want to show that the object in \Eq{eq:fh_ratio_derivative} is negative. We use Cauchy-Schwarz. For real sequences $A_\ell$ and $B_\ell$, Cauchy-Schwarz gives $(\sum_\ell A_\ell B_\ell)^2\leq(\sum_\ell A_\ell^2)(\sum_\ell B_\ell^2)$, with equality exactly when the two sequences are proportional.
In our case, the first term in the numerator can be written as
\begin{equation}
\left[\sum_\ell \ell a_\ell\bigl(\tfrac{x}{1-x}\bigr)^\ell\right]^2= \left[\sum_\ell \underbrace{\sqrt{a_\ell}\bigl(\tfrac{x}{1-x}\bigr)^{\ell/2}}_{\text{first factor}}\underbrace{\ell\sqrt{a_\ell}\bigl(\tfrac{x}{1-x}\bigr)^{\ell/2}}_{\text{second factor}}\right]^2.
\end{equation}
Cauchy-Schwarz then gives
\begin{equation}
\left[\sum_\ell \ell a_\ell\bigl(\tfrac{x}{1-x}\bigr)^\ell\right]^2\leq \left[\sum_\ell a_\ell\bigl(\tfrac{x}{1-x}\bigr)^\ell\right]\left[\sum_\ell \ell^2a_\ell\bigl(\tfrac{x}{1-x}\bigr)^\ell\right].
\end{equation}
The product on the right is precisely the second term in the numerator of \Eq{eq:fh_ratio_derivative}, which is subtracted from the first.
For $d\geq q$, the two sequences $A_\ell=\sqrt{a_\ell}\bigl(\frac{x}{1-x}\bigr)^{\ell/2}$ and $B_\ell=\ell\sqrt{a_\ell}\bigl(\frac{x}{1-x}\bigr)^{\ell/2}$ are clearly non-proportional, so the Cauchy-Schwarz inequality is strict.
Thus the ratio is strictly decreasing on $0<x<1$.

\section{The \texorpdfstring{$\Th\to\infty$}{H → ∞} limit of the finite-time-horizon equations}\label{T_infty}

We will now describe in detail how to take the limit $\Th$ for the quantities in \Eq{eq:system_app}-\eqref{eq:app_system_end}. This methodology is grounded in the work presented in \cite{braunstein2016large,guggiola2015contagious} (and we try to be close to the notation used in those works), our novel technical contribution consists in determining analytically the cumulative distributions. As already outlined in the main text, we start by defining the 4-dimensional state $S_t=(\X_{t-1},\X_t, \Y_t,\Y_{t+1})$. For typographical convenience, we use row and column notation for $S_t$ interchangeably. We can write the update $S_{t+1}$ in terms of $S_t$ only:
\begin{equation}
    S_{t+1}=\begin{pmatrix}
    \X_{t}\\
    \X_{t+1}\\
    \Y_{t+1}\\
    \Y_{t+2}
    \end{pmatrix}=\mathcal{C}\left[\begin{pmatrix}
    \X_{t-1}\\
    \X_{t}\\
    \Y_{t}\\
    \Y_{t+1}
    \end{pmatrix}\right],
    \end{equation}
where $\mathcal{C}$ defines the update  in \Eq{eq:system_app}. The sequence $S_t$ is defined for $t=0,\ldots,\Th-1$. In particular, its values at the left ($t=0$) and right ($t=\Th-1$) boundaries must belong to the left $\mL$ and right $\mR$ manifolds of initial conditions
\begin{equation}
\begin{aligned}
    \mL&=\left\{(0,Ae^\mu\bigl[(q-1)\Y_0\bigr]^{d-1},\Y_0,\Y_1) \middle| 0\leq \Y_1\leq \Y_0 \right\},\\ \mR=&\left\{(\X_{\Th-2},\X_{\Th-1},\Y_{\Th-1},\X_{\Th})\middle| \X_{\Th}-\X_{\Th-1}=A[f(\X_{\Th-1},{\X_{\Th}})-f(\X_{\Th-2},{\X_{\Th}})];\Y_{\Th-1}-\Y_{\Th}=Ah(\X_{\Th-1},\X_{\Th})\right\},
    \end{aligned}
\end{equation}
thus the problem consists in  finding the value of $\Y_0$ and $\Y_1$ such that in $\Th-1$ steps (with $\Th\to\infty$ )  $S_t$ moves between $\mL$ and $\mR$, in a way that is physical. By physical we mean that the $\Y_t$ must be decreasing and $\X_t$ must be  increasing. Below we will illustrate in detail how this can be achieved. Before beginning we introduce the manifold $\mM$ of fixed point for $\mathcal{C}$. In particular, it is immediate to verify that for every $x,y$
\begin{equation}
    \begin{pmatrix}
    x\\
    x\\
    y\\
    y
    \end{pmatrix}=\mathcal{C}\left[\begin{pmatrix}
    x\\
    x\\
    y\\
    y
    \end{pmatrix}\right].
    \end{equation}
Thus, every point in $\mM= (x,x,y,y)$ is a fixed point of $\mathcal{C}$. We thus  consider the Jacobian of $\mathcal C$ evaluated at these fixed points, in order to probe their linear stability.
Under a linear perturbation $S_t=(\delta \X_{t-1},\delta \X_t,\delta \Y_t,\delta \Y_{t+1})^T+(x,x,y,y)^T$,  the fixed point is shifted by  $S_{t+1}=(\delta \X_{t},\delta \X_{t+1},\delta \Y_{t+1},\delta \Y_{t+2})^T+(x,x,y,y)^T$,
where one can verify that
\begin{equation}
\begin{aligned}
    \delta\X_{t+1}&=\delta\X_t+A\partial_x f(x,y)[\delta\X_t-\delta\X_{t-1}],\\
    \delta\Y_{t+2}&=\delta\Y_{t+1}+\frac{1}{A\partial _yh}(\delta \Y_{t+1}-\delta \Y_t).
    \end{aligned}
\end{equation}
The Jacobian  $J_{(x,x,y,y)}$ thus satisfies
\begin{equation}
    \begin{pmatrix}
    \delta\X_t\\
    \delta \X_{t+1}\\
    \delta \Y_{t+1}\\
    \delta\Y_{t+2}
    \end{pmatrix}=J_{(x,x,y,y)}\begin{pmatrix}
    \delta\X_{t-1}\\
    \delta \X_{t}\\
    \delta \Y_{t}\\
    \delta\Y_{t+1}
    \end{pmatrix}=\begin{pmatrix}
        0 & 1& 0& 0\\-A\partial xf&1+A\partial_xf&0&0\\0&0&0&1\\0&0&-\frac{1}{A\partial_yh} &1+\frac{1}{A\partial_yh}
    \end{pmatrix}\begin{pmatrix}
    \delta\X_{t-1}\\
    \delta \X_{t}\\
    \delta \Y_{t}\\
    \delta\Y_{t+1}
    \end{pmatrix}.
\end{equation}
The eigenvalues of $J_{x,x,y,y}$ are 
\begin{equation}
    \lambda=1,\quad \chi=A\partial_x f(x,y),\quad \chi^{-1}=\frac{1}{A\partial_yh(x,y)}=\frac{1}{A\partial_x f(x,y)},
\end{equation}
where one can verify that $\partial_x f=\partial_y h$. The eigenvectors associated to the $\chi$ and $\chi^{-1}$ eigenvalue are $(\chi^{-1},1,0,0)^{T}$ and $(0,0,\chi,1)^{T}$. The eigenvectors associated to the $1$ eigenvalues are $(1,1,0,0)^T$ and $(0,0,1,1)^T$. If we perturb $(x,x,y,y)^T$ in the direction $(\chi^{-1},1,0,0)^{T}$ by $\epsilon$, meaning that we consider  $S_t=(x,x,y,y)^{T}+\epsilon (\chi^{-1},1,0,0)^{T}$,  then $S_{t+1}$ gets updated as follows
\begin{equation}
     \begin{pmatrix}
    \delta\X_t\\
    \delta \X_{t+1}\\
    \delta \Y_{t+1}\\
    \delta\Y_{t+2}
    \end{pmatrix} = \epsilon \chi \begin{pmatrix}
    \chi^{-1}\\
    1\\
    0\\
    0
    \end{pmatrix}=\epsilon\begin{pmatrix}
    1\\
    \chi\\
    0\\
    0
    \end{pmatrix},
\end{equation}
meaning that $\delta\X_{t}=\epsilon$, $\delta \X_{t+1}=\epsilon \chi=\delta\X_{t}\chi$ (while $\delta\Y_t$ is unchanged). Thus for $\chi<1$ a perturbation along this direction  contracts $\delta\X_t$. On the other hand (by an identical reasoning) if we perturb along $(0,0,\chi,1)^{T}$, $\delta\Y_{t}=\epsilon$, $\delta \Y_{t+1}=\epsilon \chi^{-1}=\delta\Y_{t}\chi^{-1}$ ($\X_t$ is left unchanged). Thus, the points in $\mM$ with $\chi<1$ are saddles that have a stable direction $(\chi^{-1},1,0,0)^{T}$ and a unstable direction $(0,0,\chi,1)^{T}$. The directions $(1,1,0,0)$ and $(0,0,1,1)$ are marginal, indeed if we perturb by $\epsilon$ along those directions 
\begin{equation}
     \begin{pmatrix}
    \delta\X_t\\
    \delta \X_{t+1}\\
    \delta \Y_{t+1}\\
    \delta\Y_{t+2}
    \end{pmatrix} = \epsilon \begin{pmatrix}
    1\\
    1\\
    0\\
    0
 
    \end{pmatrix},
\end{equation}
Meaning that $\delta\X_{t+1}=\delta\X_{t}$ (i.e. perturbation neither contract nor expand).
Of course all of this is at the level of linear perturbation and linear stability. Below, we show how these fixed points and their stability properties guide the construction of trajectories connecting a point in $\mL$ to a point in $\mR$. We will make three possible Ansatz (each corresponding to a branch), which we assume to exhaust all possibilities for this system, for how $S_t\in \mathbb R^4$ can move.
\subsection{The fast branch.}\label{app:fast}
\textbf{The fast branch, connecting the Left and Right Manifold.}
A first possibility for connecting $\mL$ to $\mR$ is through a saddle fixed point $(x,x,y,y)\in\mM$ with $0<\chi<1$. For large $\Th$, the trajectory $S_t$ approaches the saddle along its stable direction, $(\chi^{-1},1,0,0)$, remains near it for most of the time, and then leaves along its unstable direction, $(0,0,\chi,1)$ in order to reach $\mR$. We must determine which saddle fixed point and boundary conditions in $\mL$ and $\mR$ are compatible with this connection.

We divide the trajectory into three stages. For $0\leq t\leq\Ts$, $S_t$ moves from $\mL$ to the vicinity of the saddle. For $\Ts\leq t\leq\Tss$, it remains near the saddle. Finally, for $\Tss\leq t\leq \Th-1$, it moves towards $\mR$. We assume that the first and last stages occupy a vanishing fraction of the total time:
\begin{equation}
    \frac{\Ts}{\Th}\to0,
    \qquad
    \frac{ \Th-\Tss}{\Th}\to0,
    \qquad \Th\to\infty.
\end{equation}
The trajectory therefore spends $O(\Th)$ steps near the saddle.
We now compute the $x$ and $y$ of the saddle compatible with both boundaries. We assume that for $\Th\gg 1$ for $t\in [0,\Ts]$, $\X_t$ increases towards $x$, while $\Y_t$ remains stuck to $y$. For $t\in [\Ts,\Tss]$ we assume that $\X_t\simeq x$ and $\Y_t\simeq y$. For $t\in [\Tss, \Th]$ we assume that $\Y_t$ decreases from $y$ to $\Y_{\Th}$, while $\X_t$ remains stuck at $x$. This is motivated by the fact that perturbations along the saddle stable direction contract $\delta\X_t\propto \chi^{t}$ (and $\delta \Y$ is unchanged), while perturbations along the saddle unstable direction expand $\delta \Y$ as $\chi^{-t}$ (with $\delta \X$ is unchanged).
 In particular at the $\mR$, $\mL$ boundaries we must have 
\begin{equation}
    \lim_{\Th\to\infty}\Y_0
    =\lim_{\Th\to\infty}\Y_1=y,
    \qquad
    \lim_{\Th\to\infty}\X_{\Th-1}
    =\lim_{\Th\to\infty}\X_{\Th}=x.
\end{equation}
The update equation away from the boundaries  for $\X_t$ is 

\begin{equation}
    \X_{t+1} = \X_t + A\Bigl[f(\X_t,\Y_{t+1}) - f(\X_{t-1},\Y_{t+1})\Bigr].
\end{equation}
For $t\in[0, \Ts]$, $\Y_t\to y$ as $\Th\to\infty$ so
\begin{equation}\label{eq:app_D_45}
     \X_{t+1} = \X_t + A\Bigl[f(\X_t,y) - f(\X_{t-1},y)\Bigr] \Longrightarrow \X_{t+1}-Af(\X_t,y)=\X_t-Af(\X_{t-1},y),\quad  \quad \Th\to\infty
\end{equation}
By induction this implies that
\begin{equation}\label{eq:app_D_46}
    \X_{t+1}-Af(\X_t,y)=\X_0, \quad\quad \Th\to\infty.
\end{equation}
Thus, for $t\to \Tss$ we have that 
\begin{equation}
    x-Af(x,y)=\X_0=Ae^\mu\bigl[(q-1)y\bigr]^{d-1}.
\end{equation}
    A similar reasoning for $\Y_t$ with $t\in [\Tss, \Th]$ implies that, for $\Th\to\infty$
\begin{equation}\label{eq:app_D_48}
    \Y_{t-1}= \Y_{t} + A\Bigl[h(x,\Y_{t}) - h(x,\Y_{t+1})\Bigr] \underset{{t\in [\Tss, \Th] }}{\implies}\Y_{t-1}-Ah(x,\Y_t)=\Y_{\Th}=x.
\end{equation}
Thus, the key equations that determine the coordinates of the saddle $(x,x,y,y)\in \mM$ compatible with the left and right boundary are
\begin{equation}\label{eq:app_D_49}
    y=x+Ah(x,y), \quad x=Ae^\mu\bigl[(q-1)y\bigr]^{d-1}+Af(x,y).
\end{equation}
After defining $r=x/y$, \Eq{eq:app_D_49} implies that this quantity must satisfy the following
\begin{equation}\label{eq:app_D50}
    \frac{r}{1-r}=\frac{f(r,1)+e^{\mu}(q-1)^{d-1}}{h(r,1)}.
\end{equation}
This follows immediately after observing $h(x,y)=h(x/y,1)y^{d-1}$, $f(x,y)=f(x/y,1)y^{d-1}$. \newline\newline
\textbf{Physicality conditions for the fast branch.}
If the fast branch is physical, the motion of $S_t$ as $\Th\to\infty$ proceeds informally as follows. The trajectory starts at $(0,Ae^\mu[(q-1)y]^{d-1},y,y)^T\in\mL$ and approaches (during the time window $t\in[0,\Ts]$) the saddle fixed point $(x,x,y,y)^T$, with $x,y$ satisfying \Eq{eq:app_D_49}. It remains near the saddle for $t\in[\Ts,\Tss]$, then moves to the right boundary at $(x,x,x+Ah(x,x),x)^T\in\mR$. 

A necessary condition for this type of trajectory to be possible is that $\chi$, evaluated at the $x,y$ satisfying \Eq{eq:app_D_49}, is smaller than one, i.e.
\begin{equation}\label{eq:fast_stability_xy}
    \chi^*\equiv\chi(x,y)<1, \quad \text{$x,y$ satisfy \Eq{eq:app_D_49}}.
\end{equation}
Equivalently in terms of $r$ that satisfies \Eq{eq:app_D50}
\begin{equation}\label{eq:C18}
    \chi^*=\frac{1-r}{h(r,1)}\partial_x f(r,1)<1, \quad \text{$r$ satisfies \Eq{eq:app_D50}}.
\end{equation}
If $\chi^*>1$, the direction $(\chi^{-1},1,0,0)^T$ becomes unstable, invalidating the argument above. A more intuitive way to see why this condition is necessary is to observe that, for $\chi^*>1$, \Eq{eq:app_D_46} would make $\X_t$ decrease near the fixed point $(x,x,y,y)$, which is nonphysical.

We identify a second condition that must be met for the fast branch to be admissible. This condition concerns the dynamical accessibility of the saddle fixed point $(x,x,y,y)^T$, which will be a second physicality condition.  Indeed, although $\chi^*<1$ makes $(\chi^{-1},1,0,0)^T$ a linearly stable direction of the saddle $(x,x,y,y)^T$, the associated stable \textit{manifold} may not pass through $(0,Ae^\mu[(q-1)y]^{d-1},y,y)^T$. The stable manifold of the saddle $(x,x,y,y)^T$ is defined informally as the set of points that converge to it (see \cite{meiss2007differential}). In other words, $S_t$ starts at $(0,Ae^\mu[(q-1)y]^{d-1},y,y)^T$, but does  not reach $(x,x,y,y)^T$ if this starting point does not belong to the $(x,x,y,y)^T$ stable manifold.
One clear way this can happen is if the recursion
\begin{equation}
    \X_{t+1}-Af(\X_t,y)=Ae^\mu[(q-1)y]^{d-1}
\end{equation}
admits another fixed point $\tilde x$ with 
\begin{equation}
    Ae^\mu[(q-1)y]^{d-1}\leq\tilde x<x.
\end{equation}
If such fixed points exist, $\X_t$ converges to $\tilde x$ instead of $x$. After determining $x,y$ from \Eq{eq:app_D_49}, we therefore check that the equation
\begin{equation}
    \tilde x-Af(\tilde x,y)=Ae^\mu[(q-1)y]^{d-1}
\end{equation}
has no solution in $\bigl[Ae^\mu[(q-1)y]^{d-1},x\bigr)$.

Note that both of these conditions still involve $A$. We write them down in an $A$ independent manner. Indeed $\chi^* = A\partial_x f(x,y)=Ay^{d-2}\partial_x f(r,1)$. But \Eq{eq:app_D_49} implies $\frac{1-r}{h(r,1)}=Ay^{d-2}$. Thus $\chi^*=\partial_x f(r,1)\frac{1-r}{h(r,1)}$. Regarding the second condition, after defining $\tilde r =\tilde x/y$  we obtain $\tilde r-Ay^{d-2}f(\tilde r,1)=Ay^{d-2}e^\mu(q-1)^{d-1}$. So the condition is 
\begin{equation}\label{eq:D_55_app}
    \text{No solution $\tilde r$ of }\quad \tilde r-f(\tilde r,1)\frac{1-r}{h(r,1)}=e^\mu(q-1)^{d-1}\frac{1-r}{h(r,1)} \quad \text{in the interval}\quad \left[e^\mu(q-1)^{d-1}\frac{1-r}{h(r,1)},r\right).
\end{equation}

\begin{figure*}[t]
    \centering
    \begin{minipage}[t]{0.33\textwidth}
        \vspace{0pt}
        \centering
        \includegraphics[width=\linewidth]{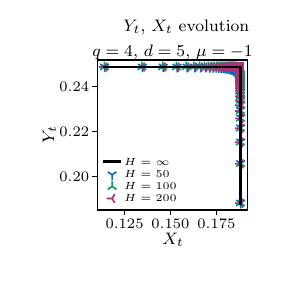}
    \end{minipage}
    \begin{minipage}[t]{0.33\textwidth}
        \vspace{40pt}
        \centering
        \FastDoodle
    \end{minipage}
    \caption{\textbf{Fast branch: evolution of $\X_t,\Y_t$.} \textit{(Left.)}
    Comparison of the theoretical predictions for the evolution of $\X_t$ and $\Y_t$ in the $\Th\to\infty$ limit with numerical solutions of \Eq{eq:system_app} at finite $\Th$, for $q=4$, $d=5$, and $\mu=-1$. As $\Th$ is increased the finite $\Th$ $\X_t, \Y_t$ evolution approaches the theory predicted one from the fast branch, meaning that the fast branch is describing the system for this parameter setting.
    \textit{(Right.)} A sketch of the $S_t\in R^4$ dynamic connecting the left to the right manifold.}
    \label{fig:app_comparison_fast}
\end{figure*}

In principle, additional accessibility conditions may be required, but we find that the conditions above suffice to capture the relevant phenomenology of the system for all values of $q$, $d$, and $\mu$ that we have examined. In Figure~\ref{fig:app_comparison_fast}, we compare the theoretical predictions for the evolution of $\X_t$ and $\Y_t$ along the fast branch as $\Th\to\infty$ with numerical solutions of \Eq{eq:system_app} for various large  $\Th$. The finite $\Th$ trajectory approach the theoretical prediction as $\Th$ is increased. We also show a schematic illustration of the expected trajectory of $S_t\in\mathbb R^4$.

\indent \textbf{The observables on the fast branch.}
We now compute the observables of interest in the fast branch. We will write them in terms of the system parameter and of $r$, where $r$ is implicitly defined from \Eq{eq:app_D50}. We start from the entropy. $Z_{\rm var}$ is given by  

\begin{equation}
Z_{\rm var} = q(q-1)\Biggl\{2\sum_{\ell=0}^{\Ts}\Y_\ell(\X_\ell-\X_{\ell-1})+2\sum_{\ell=\Ts+1}^{\Tss}\Y_\ell(\X_\ell-\X_{\ell-1})+2\sum_{\ell=\Tss+1}^{ \Th}\Y_\ell(\X_\ell-\X_{\ell-1})-x^2\Biggr\},
\end{equation}
The second and third summation are zero in the limit $\Th\to\infty$. To show this, one needs to upper bound the summation, for instance $\sum_{\ell=\Ts+1}^{\Tss}\Y_\ell(\X_\ell-\X_{\ell-1})\leq \Y_0 (\X_{\Tss}-\X_{\Ts})$ and $\X_{\Ts/\Tss}\to x$ for $\Th\to\infty$. For the first one we remind that with  $t\in[0,\Ts]$ we have $\Y_t\to y$ as $\Th\to \infty$. Thus,  the first sum telescopes to $\sum_{\ell=0}^{\Ts}\Y_\ell(\X_\ell-\X_{\ell-1})=y\X_{\Ts}-y\X_{-1}\to yx$ and one obtains
\begin{equation}
    Z_{\rm var} = q(q-1)\left\{2xy-x^2\right\}=q(q-1)y^2\left\{2r-r^2\right\},
\end{equation}
given that $\X_{\Ts}\to x$ for $\Th\to\infty$.
The same reasoning allows to derive
\begin{equation}
    Z_{\rm fac}=q\left[e^\mu(q-1)^dy^d+W(x,y)\right]=qy^d\left[e^{\mu}(q-1)^d+W(r,1)\right],
\end{equation}
where again we decomposed the summation for the 3 time intervals and only the contribution corresponding to $\ell\in[0,\Ts]$ is non zero. Thus, the free entropy reads
\begin{equation}
    \Phi(\mu)=\ln\left[ q\left (e^{\mu}(q-1)^d+W(r,1)\right)\right]-\frac d2\ln \left[q(q-1)\left(2r-r^2\right) \right],
\end{equation}
the entropy  (and consequently all the quantity of interest) depend only on $r$ given in \Eq{eq:app_D50}.

We then look at the decay rate of the cumulative distribution. We want to show \begin{equation}\lim_{t\to\infty}\lim_{H\to\infty}\frac{\log[1-\mP^{(\Th)}(t)]}t=\log \chi^*. \end{equation}
 If this is the case then for $\Th\gg1$ and $1\ll t\ll \Th$ the tail $1-\mP^{(\Th)}(t)$ would decay as $e^{t\log \chi^*}$.

 We start from the expression for $\mP^{(\Th)}(t)$. We take a $t\in [0,\Ts]$. Thus, $\Y_\ell\to y$ as $\Th\to\infty$. 
This implies that 
\begin{equation}\label{eq:D_61_app}
\begin{aligned}
    \mP^{(\Th)}(t)\frac{Z_{\rm var}}{q(q-1)}&=
A\sum_{\ell=1}^{t}\X_{\ell-2}\Bigl[g(\X_{\ell-1},y)-g(\X_{\ell-2},y)\Bigr] \\
&+\sum_{\ell=1}^{t}(\X_\ell-\X_{\ell-1})(y-\X_{\ell-1})+\X_0y \\
&+A\sum_{\ell=1}^{t}(\X_{\ell-1}-\X_{\ell-2})\Bigl[g(\X_{\ell-1},y)-f(\X_{\ell-2},y)\Bigr]\\
&=\X_0y \\&+ A\sum_{\ell =0}^t\left[ \left(g(\X_{\ell-1},y)\X_{\ell-1}-g(\X_{\ell-2},y)\X_{\ell-2}\right)+\left(f(\X_{\ell-1},y)(y-\X_{\ell-1})-f(\X_{\ell-2},y)(y-\X_{\ell-2})\right)\right]\\
&=A\X_{t-1}h(\X_{t-1},y)+y\X_t,
\end{aligned}
\end{equation}
where the penultimate equality follows from \Eq{eq:app_D_45} and \Eq{eq:app_D_46}, and the last follows by telescoping the sum.
Now using the fact that for $t\to\Ts$ $\X_t\to x$, we have that 
\begin{equation}
    \lim_{\Th\to\infty}\lim_{t\to \Ts}\mP^{(\Th)}(t)\frac{Z_{\rm var}}{q(q-1)}=Axh(x,y)+yx=(y-x)x+yx=2yx-x^2=\frac{Z_{\rm var}}{q(q-1)}.
\end{equation}
Thus, already at $\Ts=o(\Th)$ the cumulative goes to one (this would be already sufficient to conclude that the seriality is zero). The question is how quickly. We consider $t\gg1 $ but $t\leq \Ts$, meaning that $\X_{t-1}=x+\delta\X_{t-1}$ 

\begin{equation}
\begin{aligned}
(\mP^{(\Th)}(t)-1)&=\frac{1}{2xy-x^2}\bigl[A\X_{t-1}h(\X_{t-1},y)+y\X_{t}-2xy+x^2\bigr]\\
&=\frac{1}{2xy-x^2}\bigl[Axh(x,y)+yx+y\delta\X_t-2xy+x^2+A\delta\X_{t-1}h(x,y)+Ax\partial_x h(x,y)\delta\X_{t-1}\bigr]\\
&=\frac{1}{2xy-x^2}\left[y\chi+Ah(x,y)+Ax\partial_x h(x,y)\right]\delta\X_{t-1}\propto \delta \X_{t-1},
\end{aligned}
\end{equation}
where we used the fact that  $\delta\X_{t+1}=\delta \X_t\chi$. In this case, the value of $x,y$ we are considering are those that satisfy \Eq{eq:app_D_49}. For those values we named the associated $\chi(x,y)|_{\text{\Eq{eq:app_D_49}}}=\chi^*$. We also have then $\delta \X_t\propto (\chi^*)^t$. Thus we have that for $1\ll t\leq \Ts$ and $\Th \gg 1$
\begin{equation}
    \frac{\log[1-\mP^{(\infty)}(t)]}{t}=\log(\chi^*)+O(1/t)
\end{equation}
By time $t\simeq\Ts=o(\Th)$, the cumulative tends to one (provided $\chi^*<1$).  The seriality is thus zero. Indeed,
 \begin{equation}
     0\leq \left\langle\frac{t}{\Th}\right\rangle \leq \frac{\Ts}{\Th}+1-\mP^{(\Th)}(\Ts)\xrightarrow[\Th\to\infty]{}0.
 \end{equation}
Thus,
\begin{equation}
     \langle m \rangle = \lim_{\Th\to\infty}\langle\frac  t {\Th}\rangle    = 0 .
 \end{equation}
We also discuss the number of nodes deduced per DD round on the fast branch. Under the conjecture stated in the main text, $\mP_N(t)\sim\mP^{(\infty)}(t)$, where $\mP_N$ is the cumulative distribution associated with \Eq{eq:microcan}, the mean number of nodes deduced between times $t$ and $t+1$ is $N[\mP_N(t+1)-\mP_N(t)]$. Using the exponential decay of $1-\mP^{(\infty)}(t)$, we obtain, for large but fixed $t$ as $N\to\infty$,
\begin{equation}
N\bigl[\mP_N(t+1)-\mP_N(t)\bigr]\simeq N\bigl[\mP^{(\infty)}(t+1)-\mP^{(\infty)}(t)\bigr]\simeq N(1-\chi^*)\bigl[1-\mP^{(\infty)}(t)\bigr]
\propto N e^{t\log\chi^*}.
\end{equation}
Thus, at any fixed DD round $t$, the number of newly deduced nodes is extensive (the fraction deduced per round decays exponentially at large $t$). If this exponential decay persists until only $O(1)$ nodes remain undeduced, it takes approximately $-\log N/\log\chi^*$ for there to remain $O(1)$ nodes. This gives the heuristic estimate $T(N)\sim-\log N/\log\chi^*$.

Solutions of Eq~\eqref{eq:app_D_49}  which meet the linear stability condition \Eq{eq:C18} and the dynamical accessibility condition in \Eq{eq:D_55_app} do not exist for every value of $q,d,\mu$. We thus detail in the two sections below the two additional ways of connecting $\mL$ and $\mR$. 

\textbf{Example: for $q=d$ the fast branch exists and respects the physicality conditions.}
We now show that for $q=d$ the fast-branch solution satisfies the conditions discussed above for all finite $\mu$. In the same way as in Eq.~\eqref{eq:B_41_taylor}, one can show that for $d=q$ the functions $f$ and $h$ are given by the polynomials
\begin{equation}
\begin{aligned}
f(x,y)&=(q-1)!\,x^{q-1},\\
h(x,y)&=(q-1)!\,x^{q-2}\left[(q-1)(y-x)+\frac{q-2}{2}x\right].
\end{aligned}
\end{equation}
Indeed, $h$ and $\partial_y h$ can be obtained from the coefficients of $t^{d-1}$ and $t^{d-2}$, respectively, in the Taylor expansion of $e^{(q-1)(y-x)t}(e^{xt}-1)^{q-2}$. The expression for $f$ then follows from $\partial_x f=\partial_y h$ and $f(0,y)=0$.

Substituting $f(r,1)$ and $h(r,1)$ into the fast-branch equation~\eqref{eq:app_D50} that defines $r$, we obtain
\begin{equation}
e^\mu(q-1)^{q-1}=(q-1)!(q-2)r^{q-1}\frac{1-r/2}{1-r}.
\end{equation}
The right-hand side of this equation is strictly increasing from zero to infinity for $r\in(0,1)$. Thus, for every finite $\mu$, there is a unique solution $r$ in this interval. The $\chi$ in Eq.~\eqref{eq:C18} evaluated at this solution is (afer some algebra)
\begin{equation}
\chi^*=\frac{(q-1)(1-r)}{(q-1)(1-r)+\frac{q-2}{2}r}<1,
\end{equation}
so the linear stability condition is always satisfied.

We now consider the dynamical accessibility condition~\eqref{eq:D_55_app}. We consider
\begin{equation}
\tilde r-\frac{1-r}{h(r,1)}f(\tilde r,1)=e^\mu(q-1)^{d-1}\frac{1-r}{h(r,1)} .
\end{equation}
The accessibility condition is satisfied if there is no solution $\tilde r\in[0,r)$. The equation above is satisfied for $\tilde r=r$. Furthermore, its left-hand side is zero at $\tilde r=0$ and is increasing. Indeed, its derivative with respect to $\tilde r$ is
\begin{equation}
1-\frac{(q-1)(1-r)}{(q-1)(1-r)+\frac{q-2}{2}r}\left(\frac{\tilde r}{r}\right)^{q-2}\geq 1-\chi^*>0.
\end{equation}
Therefore, the left-hand side is strictly increasing on $[0,r]$, so the equation has no solution in $[0,r)$. The accessibility condition is also satisfied. Thus, the fast branch is valid at any finite $\mu$ for $q=d$.

\subsection{The marginal branch}\label{app:marginal}
The second  way of connecting $\mL$ to $\mR$ is through the \textit{marginal branch}. Recall that, for $0<\chi<1$, each fixed point in $\mM$ has one stable and one unstable direction, together with two marginal directions, while for $\chi=1$ all the directions are marginal.
This suggests considering a trajectory that moves slowly, away from the boundaries, along the fixed points in $\mM$ for which  $\chi=1$. Thus, we assume that $\X_t$ and $\Y_t$ change by $O(1/\Th)$ at each time step. Introducing the rescaled time $m=t/\Th$, we  make the following scaling Ansatz:
\begin{equation}\label{eq_app_D_65}
    \X_t=x(m)+O(1/\Th),\qquad
    \Y_{t}=y(m)+O(1/\Th).
\end{equation}
Of course, we assume that this is the Ansatz away from the boundaries. We thus introduce again the 3 time windows $[0,\Ts]$, $[\Ts,\Tss]$, $[\Tss, \Th]$, with this Ansatz applying only for $t\in [\Ts,\Tss]$. The first time window  $[0,\Ts]$ is needed to move from the boundary $\mL$ to the set of fixed point with $\chi=1$, and the third time window $[\Tss, \Th]$ is needed to move from the set of point with  $\chi=1$ to $\mR$.
A clean way to see why this Ansatz implies that 
$\chi(x(m),y(m))=1$ is by noting that, by the mean value theorem  there exists a $\zeta^{(\Th)}(t)\in [\X_t,\X_{t-1}]$ for which 

\begin{equation}
    \frac{\X_{t+1}-\X_{t}}{\X_{t}-\X_{t-1}}\underset{\text{\Eq{eq:system_app}}}{=}A\frac{f(\X_t,\Y_{t+1}) - f(\X_{t-1},\Y_{t+1})}{\X_t-\X_{t-1}} = A\partial_xf(\zeta_t^{(\Th)},\Y_{t+1})=\chi(\zeta_t^{(\Th)},\Y_{t+1}),
\end{equation}
and thus given that for $\Th\to \infty$, $\frac{\X_{t+1}-\X_{t}}{\X_{t}-\X_{t-1}}\to 1$ and $\zeta^{(\Th)}(t)\to x(m)$ we have $\chi(x(m),y(m))=1$ (the same reasoning applied to $\Y_t$ allows to reach the same conclusion given that $\partial_y h(x,y)=\partial_x f(x,y)$). 
We now introduce the function $r(m)=x(m)/y(m)$. We also write the evolution $x(m)$  and $y(m)$ in terms of $r(m)$ using the following functions to later simplify the notation
\begin{equation}
    y(m)=A^{\frac1{2-d}}\eta(r(m)), \quad x(m)=A^{\frac1{2-d}}\xi(r(m)) \implies \eta(r)=\frac{\xi(r)}r.
\end{equation}
Then, we have that 
\begin{equation}\label{eq:app_eta_xi_def}
    \begin{aligned}
    1&=\chi(x(r),y(r))=A\partial_xf\left(x(r),y(r)\right)=A\left[y(r)\right]^{d-2}\partial_xf(r,1) =\left[\eta(r)\right]^{d-2}\partial_xf(r,1),\\
    \quad & \eta(r)=[\partial_xf(r,1)]^{\frac{1}{2-d}}, \quad \xi(r)={[\partial_xf(r,1)]^{\frac{1}{2-d}}}r.
    \end{aligned}
\end{equation}
We now look at the boundary conditions. In particular, we care about the values of $x(m),y(m)$ for $m\to0,1$, i.e. we want to compute the values of  $\X_{\Ts}$, $\Y_{\Ts}$ and $\X_{\Tss}$,$\Y_{\Tss}$. We start by noting that $\Y_t$ is "continuous" at small  $t$, given that  for $\Y_t$ we do not have any boundary conditions to impose at $t=0$. This means that we can assume that $\Y_t$ stays constant  for $t\in[0,\Ts]$ in the limit $\Th\to \infty$. We call $y_-=\lim_{m\to 0} y(m)=\Y_0$. On the other hand, $\X_{\Ts}$ is different from $\X_0$, given that for $t\in [0,\Ts]$ $\X_t$ needs to satisfy the left boundary conditions. Thus, taking $t\in[0,\Ts]$ allows to write
\begin{equation}
    \X_{t+1}-Af(\X_t,y_{-})=Ae^\mu\bigl[(q-1)y_-\bigr]^{d-1} \implies \X_{\Ts}-Af(\X_{\Ts},y_{-})=Ae^\mu\bigl[(q-1)y_-\bigr]^{d-1}.
\end{equation}
Calling similarly $x_-=\lim_{m\to 0}x(m)=\X_{\Ts}\neq \X_0$  we obtain
\begin{equation}\label{eq:app_D70}
    x_{-}=Ae^\mu\bigl[(q-1)y_-\bigr]^{d-1} + Af(x_-,y_-)\quad \text{with}\quad A\partial_xf(x_-,y_-)=1.
\end{equation}
Note also that at $x_-,y_-$ the condition $A\partial _x f(x_-,y_-)=1$ must also be enforced. This is because $\Ts$ is the value of $t$ from which we assume that the scaling Ansatz $\X_t=x(m)$, $\Y_t=y(m)$ starts to apply ($m=t/\Th$).  
The same exact reasoning but applied to the right boundary yields
\begin{equation}\label{eq:app_D71}
y_{+}=x_{+}+Ah(x_{+},y_+)\quad \text{with}\quad A\partial_xf(x_+,y_+)=1.
\end{equation}
In  this case we defined $x_+=\lim_{m\to 1}x(m)$. Note that $x_+=\X_{\Tss}=\X_{\Th}$, given that on  the right $\X_t$ does not need to satisfy any condition. On the other hand,
$\Y_t$ needs to satisfy the right boundary condition $\Y_{\Th}=\X_{\Th}$ and thus after defining $y_+=\lim _{m\to 1}  y(m)=\Y_{\Tss}$ we have $y_{+}\neq \Y_{\Th}$. We then define $r_{\pm}=\frac{x_{\pm}}{y_{\pm}}$ and, remembering that $Ay^{d-2}(m)=\frac{1}{\partial_xf(r(m),1)}$, we obtain
\begin{equation}\label{eq:app_D_72}
    1=r_++\frac{h(r_+,1)}{\partial_xf(r_+,1)}, \quad r_-=\frac{e^{\mu}(q-1)^{d-1}+f(r_-,1)}{\partial _xf(r_-,1)}.
\end{equation}
We will show below that, under this Ansatz, the entropy can be computed in terms of $r_+,r_-$, the system parameters, and the functions $\eta(r),\xi(r)$ defined in \Eq{eq:app_eta_xi_def}. For the cumulative distribution, however, we need the full function $r(m)$. The works in \cite{guggiola2015contagious, braunstein2016large} mainly focused on the entropy and quantities analogous to the hint density, and thus did not compute the specific evolution of $r(m)$. We detail below how this function is obtained.
Determining $r(m)$ is closely linked to the physicality conditions for the marginal branch, so we discuss its derivation in the next section.

\textbf{Physicality conditions for the marginal branch and derivation of $r(m)$.}
Recall that $\X_t$ must increase with time, while $\Y_t$ must decrease. We therefore require $\dot x(m)\geq 0$ and $\dot y(m)\leq0$ throughout $m\in(0,1)$. For completeness, the boundary connections must also satisfy $x_->\X_0$ and $y_+>\Y_{\Th}$, but  these  follow immediately from \Eq{eq:app_D70} and \Eq{eq:app_D71}.

To determine $x(m)$ and $y(m)$ and check their monotonicity, we expand the recursions in \Eq{eq:system_app} to second order in $1/\Th$. Since the Ansatz in Eq.~\eqref{eq_app_D_65} does not explicitly include corrections of order $1/\Th$, we refine it as follows:
\begin{equation}
    \X_t=x(m)+\frac{a(m)}{\Th}+\frac{c(m)}{\Th^2}+O(\Th^{-3}),
    \qquad
    \Y_t=y(m)+\frac{b(m)}{\Th}+\frac{d(m)}{\Th^2}+O(\Th^{-3}).
\end{equation}
These corrections will not matter in the final expressions, but we introduce them to make the expansion consistent.
In particular, 
\begin{equation}
    \X_{t+1}-\X_t= \frac{\dot x(m)}{\Th}+\frac{1}{\Th^2}\left(\frac{\ddot x(m)}{2}+\dot a(m)\right)+O(\Th^{-3}),\quad
    \Y_{t+1}-\Y_t= \frac{\dot y(m)}{\Th}+\frac{1}{\Th^2}\left(\frac{\ddot y(m)}{2}+\dot b(m)\right)+O(\Th^{-3}).
\end{equation}

In the same manner,
\begin{equation}
    \X_{t}-\X_{t-1}= \frac{\dot x(m)}{\Th}+\frac{1}{\Th^2}\left(-\frac{\ddot x(m)}{2}+\dot a(m)\right)+O(\Th^{-3}),\quad
    \Y_{t}-\Y_{t-1}= \frac{\dot y(m)}{\Th}+\frac{1}{\Th^2}\left(-\frac{\ddot y(m)}{2}+\dot b(m)\right)+O(\Th^{-3}).
\end{equation}
Thus, we have that 
\begin{equation}
    \begin{aligned}
      \frac{\dot x(m)}{\Th}+\frac{1}{\Th^2}\left(\frac{\ddot x(m)}{2}+\dot a(m)\right)&=  A[f(\X_{t},\Y_{t+1})-f(\X_{t-1},\Y_{t+1})]+O(\Th^{-3}),\\&=A\partial_xf(\X_t,\Y_{t+1})\left[\frac{\dot x(m)}{\Th}+\frac{1}{\Th^2}\left(-\frac{\ddot x(m)}{2}+\dot a(m)\right)\right]-\frac{A}{2}\partial_x^2f(\X_t,\Y_{t+1})\left[\frac{\dot x(m)}{\Th}\right]^2+O(\Th^{-3})\\
     & =A\partial_xf(x(m),y(m))\left[\frac{\dot x(m)}{\Th}+\frac{1}{\Th^2}\left(-\frac{\ddot x(m)}{2}+\dot a(m)\right)\right]-\frac{A}{2}\partial_x^2f(x(m),y(m))\left[\frac{\dot x(m)}{\Th}\right]^2+\\
     &\quad A\partial_x^2f(x(m),y(m))\left[\frac{a(m)\dot x(m)}{\Th^2}\right]+A\partial_x\partial_yf(x(m),y(m))\left[\frac{b(m)\dot x(m)}{\Th^2}+\frac{\dot y(m)\dot x(m)}{\Th^2}\right]+O(\Th^{-3}),\\
     \end{aligned}
\end{equation}
where in the third line it is sufficient to expand $\X_t, \Y_{t+1}$ in a neighborhood of $x(m)$, $y(m)$ at first order in $1/\Th$. Now, using the condition $A\partial_xf(x(m),y(m))=1$, we obtain
\begin{equation}
  {\ddot x(m)}=A\partial_x^2 f(x(m),y(m))\left[-\frac{1}{2}\dot x^2(m)+a(m)\dot x(m)\right]+A\partial_x\partial_y f(x(m),y(m))\left[\dot x(m)\dot y(m)+ \dot x(m)b(m)\right]+O(\Th^{-1}).
\end{equation}
Now we can do exactly the same algebra over  $\Y_{t-1}-\Y_{t}= A\Bigl[h(\X_{t-1},\Y_{t}) - h(\X_{t-1},\Y_{t+1})\Bigr]$ to obtain  

\begin{equation}
    \ddot y(m)=A\partial_y^2h(x(m),y(m))\left[-\frac{1}{2}\dot y^2(m)-b(m)\dot y(m)\right]+A\partial_x\partial_yh(x(m),y(m))\left[\dot x(m)\dot y(m)-a(m)\dot y(m)\right]+O(\Th^{-1}).
\end{equation}
Firstly, we note that 
\begin{equation}\label{eq:diff_under_the_marginal}
    1=A\partial_x f(x(m),y(m)) \implies 0=\dot x(m)\partial_x^2f(x(m),y(m))+\dot y(m)\partial _{x}\partial_y f(x(m),y(m)).
\end{equation}
Then, we compute the following quantity 
\begin{equation}
\begin{aligned}\label{eq:app_D_80}
    \frac{d}{dm}[\dot x(m)\dot y(m)] &= \dot x(m) \ddot y(m)+\ddot x(m)\dot y(m)\\
    &=A\partial _y^2 h(x,y)\left[-\frac{1}{2}\dot y^2\dot x-b\dot x\dot y+\dot y^2\dot x+\dot x b\dot y\right]+A\partial_x^2f\left[-\frac{1}{2}\dot x^2\dot y+a\dot x\dot y+\dot x^2\dot y-\dot x a\dot y\right]\\
    &=\frac{A}{2}\left[\partial_y^2 h(x,y)\dot x(m)\dot y^2(m)+\partial_x^2 f(x,y)\dot x^2(m)\dot y(m)\right],\\
    &=\frac{A}{2}\dot x\dot y\left[\partial_x\partial_y f(x,y)\dot y(m)+\partial_x^2 f(x,y)\dot x\right].
    \end{aligned}
\end{equation}
where we used again the condition $\partial_x f(x,y)=\partial_y h(x,y)$ which implies $\partial_y^2h=\partial_y \partial _x f$ and $\partial_x^2f=\partial_y \partial _x h$. Note also that the correction $a(m)$, $b(m)$ does not enter explicitly. Then we can note that the last line in  \Eq{eq:app_D_80} matches the expression in \Eq{eq:diff_under_the_marginal} and is thus zero.

Thus, the final condition for the derivative of $\dot x$ and $\dot y$ is, for some constant $K$
\begin{equation}\label{very_important}
    \dot x(m)\dot y(m)=K< 0
\end{equation}
where $K<0$ follows from the physicality conditions that $x(m)$ be nondecreasing and $y(m)$ be nonincreasing.

This object allows us to derive the expression of $r(m)$. From the condition \Eq{very_important} we obtain
\begin{equation}
    \begin{aligned}
    \frac{K}{A^{\frac{2}{2-d}}}=\eta'(r)\xi'(r)\left(\frac{dr}{dm}\right)^2 \implies \frac{dr}{dm}= \sqrt{\frac{K}{A^{\frac{2}{2-d}}}\frac{1}{\eta'(r)\xi'(r)} },
    \end{aligned}
\end{equation}
where $\eta'$ and $\xi'$ denote derivatives w.r.t $r$. This gives another way to express the requirement that $x(m)$ increases and $y(m)$ decreases. Since $r(m)$ is increasing, $\xi(r)$ must increase and $\eta(r)$ must decrease throughout $r\in[r_-,r_+]$ (this is in practice what we check to know if this Ansatz is valid).
From the monotonicity of $r(m)$, this function is invertible and we can thus define without ambiguity $m(r)$. At $r_-$, $m(r_-)=0$ and at $r_+$, $m(r_+)=1$. We obtain in particular 
\begin{equation}\label{eq:app_D83}
    m(r)=\frac{\int_{r_-}^{r}\,dr\left(-\eta'(r)\xi'(r)\right)^{\frac{1}{2}}}{\int_{r_-}^{r_+}\, dr\left(-\eta'(r)\xi'(r)\right)^{\frac{1}{2}}},
\end{equation}
where the denominator comes from the normalization $m(r_+)=1$. After inverting this object we have $r(m)$. Of course this expression is valid under the assumption that $\dot x\geq 0$ and $\dot y\leq 0$.

\begin{figure*}[t]
    \centering
    \begin{minipage}[t]{0.3\textwidth}
        \vspace{0pt}
        \centering
        \includegraphics[width=\linewidth]{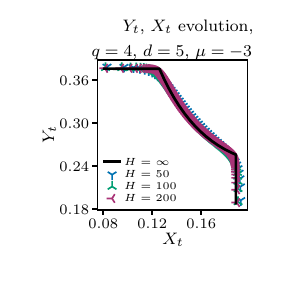}
    \end{minipage}
     \begin{minipage}[t]{0.3\textwidth}
        \vspace{20pt}
        \centering
        \includegraphics[width=\linewidth]{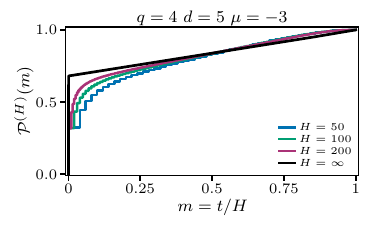}
    \end{minipage}
    \begin{minipage}[t]{0.3\textwidth}
    \vspace{20pt}
        \centering
        \MarginalDoodle
    \end{minipage}
    \caption{\textbf{Marginal Branch: evolution of $\X_t,\Y_t$ branch and $\mP^{\infty}(m)$.} \textit{(Left.)}
    Comparison of the theoretical predictions for the evolution of $\X_t$ and $\Y_t$ in the $\Th\to\infty$ limit with numerical solutions of \Eq{eq:system_app} at finite $\Th$, for $q=4$, $d=5$, and $\mu=-3$. \textit{(Center.)} The cumulative distribution of the rescaled time $m$. As $\Th$ increases the $\Th\to\infty$ prediction is progressively approached, providing evidence  that for these parameters the system is described by the marginal branch. 
    \textit{(Right.)} A sketch of the $S_t\in R^4$ dynamic connecting the left to the right manifold in this case.}
    \label{fig:app_comparison_marginal}
\end{figure*}

The trajectory $S_t$ thus consists of three stages. $\X_t$ increases towards $x_-$, while $\Y_t$ remains fixed at $y_-$ for $t\in[0,\Ts]$. For  $t\in[\Ts,\Tss]$, both quantities evolve slowly along the set of points in $\mM$ with $\chi=1$, from $(x_-,y_-)$ to $(x_+,y_+)$. Finally, in the window $t\in[\Tss,\Th]$, $\X_t$ remains fixed at $x_+$, while $\Y_t$ decreases towards the right boundary. Here $\Ts=o(\Th)$ and $\Th-\Tss=o(\Th)$, whereas the marginal motion takes $O(\Th)$ steps. Numerical solutions of the finite-$\Th$ shooting problem \Eq{eq:system_app} confirm this behavior. In particular as $\Th$ is increased, the trajectory $\X_t,\Y_t$  approach the theoretically predicted behavior for $\Th\to\infty$.  This is shown in Figure~\ref{fig:app_comparison_marginal},  together with a sketch summarizing the motion of $S_t\in \mathbb R^4$ over the marginal branch.

\textbf{The observables on the marginal branch.}
We begin again with the entropy and in particular with $Z_{\rm var}$.  We divide the quantity into three sums corresponding to the three time windows
\begin{equation}
Z_{\rm var} = q(q-1)\Biggl\{2\sum_{\ell=0}^{\Ts}\Y_\ell(\X_\ell-\X_{\ell-1})+2\sum_{\ell=\Ts+1}^{\Tss}\Y_\ell(\X_\ell-\X_{\ell-1})+2\sum_{\ell=\Tss+1}^{\Th}\Y_\ell(\X_\ell-\X_{\ell-1})-{\left(\X_{\Th}\right)}^2\Biggr\}.
\end{equation}
Provided that the marginal branch Ansatz is correctly describing the system, the first sum telescopes and gives $2y_-x_-=2\eta(r_-)\xi(r_-)A^{\frac{2}{2-d}}$. The last sum does not contribute, given that $\X_t$ is continuous for $t\to \Th$. In the central sum the scaling $x(m)$, $y(m)$ applies and thus for $\Th\to \infty$ we have (for the central sum we expand everything as a function of $1/\Th$ and recognize the definition of a Riemann integral)
    \begin{equation}
    \begin{aligned}
Z_{\rm var} &= q(q-1)\left\{2\eta(r_-)\xi(r_-)A^{\frac{2}{2-d}}-x_+^2+2\int_{0}^1dm\, y(m)\dot x(m)\right\}\\
&=q(q-1)A^{\frac{2}{2-d}}\left\{2\eta(r_-)\xi(r_-)-\xi^2(r_+)+2\int_{r_-}^{r_+}dr\, \xi'(r)\eta(r)\right\}.
\end{aligned}
\end{equation}
Applying the same reasoning to $Z_{\rm fac}$, after similar algebraic manipulations and exploiting the homogeneity of the polynomial $W$ of degree $d$, we obtain
\begin{equation}
    Z_{\rm fac} 
=qA^{\frac{d}{2-d}}\left\{e^\mu(q-1)^d\eta^d(r_-)+ W(r_-,1)\eta^d(r_-)+\int_{r_-}^{r_+}dr\, \xi'(r)\partial_r W(r,1)\eta^{d-1}(r)\right\}.
\end{equation}
Thus, the free entropy is  $A$ independent and is given for $\Th\to \infty$ by the following expression
\begin{multline}
    \Phi(\mu)=\ln \left(q\left\{e^\mu(q-1)^d\eta^d(r_-)+ W(r_-,1)\eta^d(r_-)+\int_{r_-}^{r_+}dr\, \xi'(r)\partial_r W(r,1)\eta^{d-1}(r)\right\}\right)-\\\frac{d}{2}\ln \left(q(q-1)\left\{2\eta(r_-)\xi(r_-)-\xi^2(r_+)+2\int_{r_-}^{r_+}dr\, \xi'(r)\eta(r)\right\}\right).
\end{multline}
Note in particular that the precise expression of $r(m)$ is not needed.

We now give the expression for the cumulative distribution of $m=t/\Th$ in the $\Th\to\infty$ limit.  We are interested in the cumulative w.r.t. the rescaled time $m$, so for $t\geq \Ts$. Firstly, we can note that the cumulative is continuous at $m\to 1$, given that in $Z_{\rm var}$ the time window $[\Tss,\Th]$ does not contribute. This implies that $\lim_{m\to 1}\mP^{(\infty)}(m)=1$. Then, we can write the cumulative as a sum of two contributions, one relative to the time window $[0,\Ts]$ and one over the time window $[\Ts,t]$. In particular, in the second time window we use the scaling Ansatz $x(m)$,  $y(m)$:
\begin{equation}
\begin{aligned}
    \mP^{(\infty)}(m)\frac{Z_{\rm var}}{q(q-1)}&=\X_0y_-\\
    &+A\sum_{\ell=1}^{\Ts}\left[\left(g(\X_{\ell-1},y_-)\X_{\ell-1}-g(\X_{\ell-2},y_-)\X_{\ell-2}\right)+\left(f(\X_{\ell-1},y_-)(y_--\X_{\ell-1})-f(\X_{\ell-2},y_-)(y_--\X_{\ell-2})\right)\right]\\
    &+A^{\frac{2}{2-d}}\int_0^m dm'\,\xi(r(m'))\eta^{d-2}(r(m'))\partial_x g(r(m'),1)\xi'(r(m'))\frac{dr}{dm'}\\
    &+A^{\frac{2}{2-d}}\int_0^m dm'\,\xi'(r(m'))\frac{dr}{dm'}\left[\eta(r(m'))-\xi(r(m'))\right]\\
    &+A^{\frac{2}{2-d}}\int_0^m dm'\,\xi'(r(m'))\frac{dr}{dm'}\eta^{d-1}(r(m'))\left[g(r(m'),1)-f(r(m'),1)\right]\\
    &=A^{\frac{2}{2-d}}\Biggl\{\xi(r_-)\eta^{d-1}(r_-)h(r_-,1)+\eta(r_-)\xi(r_-)\\
    &+\int_{r_-}^{r(m)}dr\,\xi'(r)\left[\partial_x g(r,1)\eta^{d-2}(r)\xi(r)+\eta(r)-\xi(r)+\eta^{d-1}(r)g(r,1)-\eta^{d-1}(r)f(r,1)\right]\Biggr\},
\end{aligned}
\end{equation}
where to compute the term corresponding to the time window $[0,\Ts]$   we repeated the same algebra as in \Eq{eq:D_61_app}. Thus, the full cumulative distribution  reads
\begin{equation}\label{eq:app_D_89}
\mP^{(\infty)}(m)\!=\!\frac{\xi(r_-)\!\left[\eta(r_-)+\eta^{d-1}(r_-)h(r_-,1)\right]+\displaystyle\int_{r_-}^{r(m)}\!dr\,\xi'(r)\!\left[\eta(r)-\xi(r)+\eta^{d-1}(r)\left(h(r,1)+r\partial_xg(r,1)\right)\right]}{2\eta(r_-)\xi(r_-)-\xi^2(r_+)+2\displaystyle\int_{r_-}^{r_+}\!dr\,\xi'(r)\eta(r)}, \text{ with } m\in(0,1].
\end{equation}
The average value of the order parameter is given by \begin{equation}\label{eq:avarage}
\langle m \rangle =\int_0^1 dm\,\frac{d\mP^{(\infty)}}{dm}m=\int_0^1dm[1-\mP^{(\infty)}(m)].\end{equation}

For some values of $q,d,\mu$, neither the fast nor the marginal branch satisfies its physicality conditions. This motivates the introduction of a third branch, which we called the mixed branch, described below.

\subsection{The mixed branch}\label{app:mixed}

For some values of $d,q,\mu$, both the fast branch and marginal branch  solutions are nonphysical. It can happen that \Eq{eq:app_D50} has no solution or the corresponding saddle is dynamically inaccessible, and that at the same time the $x(m)$ associated to the marginal branch is decreasing. 

Thus, we Ansatz the following motion for $S_t$, which is a combination of the methods that we outlined before. $S_t$ starts from a point in $\mL$, then for $t\in[0,\Ts]$ it moves from the left boundary to a manifold of marginal fixed points in $\mM$ with $\chi=1$ and moves along this manifold for the time window $t\in[\Ts,\Tss]$. As in the analysis of whitening in~\cite{braunstein2016large}, we assume that $(\Tss-\Ts)/\Th\to 1$ as $\Th\to\infty$. Then, at $t=\Tss$, $S_t$ departs from the curve of marginal fixed points and reaches at time $\Tsss$ a saddle fixed point (so for $t\in[\Tss,\Tsss]$ it moves from $\chi=1$ to the saddle along the saddle stable manifold). It then stays   near the saddle for $t\in[\Tsss,\Tssss]$, and then departs the saddle along its unstable manifold to reach $\mR$ for $t\in[\Tssss,\Th-1]$.
Intuitively, this Ansatz resolves the difficulties of both previous constructions. The trajectory initially follows the marginal branch, leaving it before $x(m)$ starts to decrease (and thus becoming nonphysical). This initial motion makes the saddle dynamically accessible. It cannot be reached directly from $\mL$, but it can be reached from a point along the set of marginal fixed points ($\chi=1$) explored by the marginal trajectory.

It is interesting to point out that in the bootstrap percolation problem which can be studied with  a very similar  method, this mixed  construction of the trajectory does not appear~\cite{guggiola2015contagious}. In particular, the trajectory connects the marginal line directly to the final boundary. A similar mixed branch appears instead in the whitening dynamics, as previously mentioned.

 The derivation of this branch involves algebra very similar to that of the previous branches. In particular, since $S_t$ moves along the points in $\mM$ with $\chi=1$ for $t\in[\Ts,\Tss]$, the scaling ansatz $x(m),y(m)$ applies in this window. Furthermore, $\lim_{m\to0^+}y(m)=\Y_0=y_-$ and $\lim_{m\to0^+}x(m)=x_-\neq\X_0$, where $x_-,y_-$  are satisfying \Eq{eq:app_D70}. We need to determine the endpoint of the marginal regime. Since the marginal window occupies $\Th-o(\Th)$ time steps, these correspond to the boundary values of $x(m),y(m)$ as $m\to1^-$. We thus define $\lim_{m\to1^-}x(m)=x_m$ and $\lim_{m\to1^-}y(m)=y_m$. The subsequent motion must connect the vicinity of $(x_m,x_m,y_m,y_m)^T$ to a saddle fixed point. We call the saddle $(x_s,x_s,y_s,y_s)^T$ (note that  $y_m=y_s$). The same arguments used for the fast branch then apply, with the difference that the fast motion now starts near $(x_m,x_m,y_m,y_m)^T$. In particular, for $t\in[\Tss,\Tsss]$, $\Y_t$ stays fixed to $y_m$ (for the reason discussed in the fast branch), while $\X_t$ changes from $x_m$ to $x_s$. Then for $t\in[\Tsss,\Tssss]$ (which in this case is a time window $o(\Th)$ steps long, as we will argue after) $S_t$ stays close to the saddle $(x_s,x_s,y_m,y_m)$. Then during  $t\in[\Tssss,\Th-1]$, $S_t$ moves along the saddle  unstable direction and reaches the right boundary. In particular, $\X_t$ stays fixed and $\Y_t$ varies from $y_m$ to $x_s$ (given that $\X_{\Th}=\Y_{\Th}=x_{s}$). Thus $x_s,x_m,y_m$ are given by similar expressions as the ones in \Eq{eq:app_D_49}. 
 Of course, we need to check that the saddle $(x_s,x_s,y_m,y_m)$ has $\chi(x_s,y_m)\equiv\chi^{**}< 1$ (as in the fast branch) and the dynamical accessibility.  We find that, for all the $q,d$ values we considered, these accessibility conditions are verified. All in all, $x_m,y_m,x_s$ are given by
\begin{equation}\label{eq:app_D91}
    x_s=x_m+Af(x_s,y_m)-Af(x_m,y_m),\quad y_m=x_s+Ah(x_s,y_m), \quad A\partial_xf(x_m,y_m)=1.
\end{equation} 
 The condition $A\partial_xf(x_m,y_m)=1$ allows to write (with the same $\xi$ and $\eta$ defined in \Eq{eq:app_eta_xi_def})

\begin{equation}
    r_s=r_m+\frac{f(r_s,1)-f(r_m,1)}{\partial_x f({r_m,1})},\quad 1=r_s+\frac{h(r_s,1)}{\partial_x f(r_m,1)}
\end{equation} 
where $r_s=\frac{x_s}{y_m}$, $r_m=\frac{x_m}{y_m}$. In particular, this allows to obtain the value of $r_m$. On the other hand, $x(m)$ and $y(m)$ have the same properties as in the marginal case, with the difference that $x(m)\to x_m$, $y(m)\to y_m$ as $m\to 1$. Of course, the saddle $x_s,y_s$ must be dynamically accessible and linearly stable, while over the marginal motion it must hold that $x(m)$ increases and $y(m)$ decreases. So all in all this means that the physicality conditions of the mixed branch are (the derivation is analogous to the one of the previous cases)
\begin{equation}\label{megacondtion}
\begin{aligned}
     &\xi'(r) \geq 0, \quad  \eta'(r)\leq 0 \quad \forall\, r\in (r_-,r_m), \text{with}\quad  r_-<r_m\\
    &\chi^{**}=\frac{1-r_s}{h(r_s,1)}\partial_x f(r_s,1)<1,\\
   & \text{No solution $\tilde r$ of }\quad \tilde r-r_m=\frac{f(\tilde r,1)-f(r_m,1)}{\partial_r f(r_m,1)} \quad \text{in the interval}\quad (r_m,r_s).
    \end{aligned}
\end{equation}

We have assumed that the final window $[\Tss,\Th]$ lasts only $o(\Th)$ steps, as in the closely related whitening process in~\cite{braunstein2016large}. We now present a more refined estimate for the duration of the time window $[\Tsss,\Tssss]$. Near the end of the marginal regime, $S_t$ is close to $(x_m,x_m,y_m,y_m)$, and we can assume that the finite-$\Th$ corrections are of order $1/\Th$, given that it was moving on the marginal branch (see \Eq{eq_app_D_65}). Once the trajectory leaves the vicinity of this point at $\Tss$, we assumed that it reaches the vicinity of the saddle at $\Tsss$ in $o(H)$ steps. During this motion, $\Y_t$ stays constant to leading order, and thus we expect $\Y_{\Tsss}-y_s\sim 1/\Th$, with $y_m=y_s$. As in the fast branch, perturbations along the unstable direction of the saddle grow according to $\delta\Y_{t+1}=\delta\Y_t(\chi^{**})^{-1}$. After $\Tssss-\Tsss$ steps, the perturbation is therefore of order $\frac{1}{\Th}(\chi^{**})^{\Tsss-\Tssss}$. Since $S_t$ is still near the saddle at $\Tssss$, this interval lasts at most $O(\ln\Th)$ steps. 

We also test this logarithmic scaling numerically by solving the finite-$\Th$ equations for $q=4$ and $d=8$ at $\mu=-3$ and $\mu=-4$. We compute $x_m$ from~\Eq{eq:app_D91} and measure the time remaining after $\X_t$ first crosses $x_m$. This gives an estimate of the number of time steps in the window $[\Tsss,\Tssss]$. 
\begin{figure*}[h]
     \begin{minipage}[t]{0.33\textwidth}
        \centering
        \includegraphics[width=\linewidth]{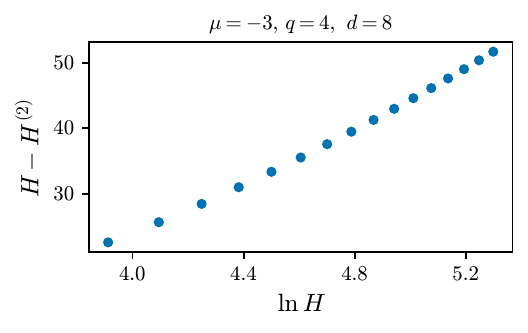}
    \end{minipage}
    \begin{minipage}[t]{0.33\textwidth}
        \centering
        \includegraphics[width=\linewidth]{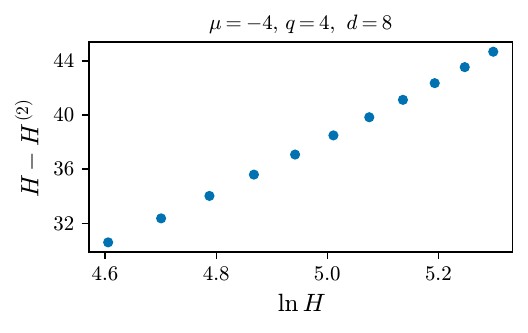}
    \end{minipage}
    \caption{
\textbf{Final window in the mixed branch.} We solve \Eq{eq:system_app} for $q=4$ and $d=8$ at $\mu=-3$ and $\mu=-4$. The time remaining after $\X_t$ first crosses $x_m$ is approximately linear in $\ln\Th$ over the range shown, consistent with an $o(\Th)$ final window.}
\label{app:fig_verifty}
\end{figure*}

\textbf{The observables on the mixed branch.}
The derivation of the observables is analogous to that for the marginal branch. The difference is that the upper integration limit in $Z_{\rm fac}$ and $m(r)$ is now $r_m$ (since $r(m)\to r_m$ as $m\to1^-$), and we must also compute the contributions from sums over the final time window, i.e. the contribution  $\sum_{\ell=\Tss}^{\Th}$. The $Z_{\rm var}$ and $Z_{\rm fac}$ are given by ($r_-$ is defined in \Eq{eq:app_D_72})
 \begin{equation}
    \begin{aligned}
Z_{\rm var} &= q(q-1)\left\{2\eta(r_-)\xi(r_-)A^{\frac{2}{2-d}}+2\int_{0}^1dm\, y(m)\dot x(m)+2\sum_{\ell=\Tss}^{\Th}\Y_\ell(\X_\ell-\X_{\ell-1})-\left(\X_{\Th}\right)^2\right\}\\
&=q(q-1)A^{\frac{2}{2-d}}\left\{2\eta(r_-)\xi(r_-)+2\int_{r_-}^{r_m}dr\, \xi'(r)\eta(r)\right\}+2q(q-1)y_{m}(x_{s}-x_m)-q(q-1)x_s^2\\
&=q(q-1)A^{\frac{2}{2-d}}\left\{2\eta(r_-)\xi(r_-)+2\int_{r_-}^{r_m}dr\, \xi'(r)\eta(r)+2\eta^2(r_m)\left(r_s-r_m\right)-\left(r_s\eta(r_m)\right)^2\right\}\\
    Z_{\rm fac} 
&=qA^{\frac{d}{2-d}}\left\{e^\mu(q-1)^d\eta^d(r_-)+ W(r_-,1)\eta^d(r_-)+\int_{r_-}^{r_m}dr\, \xi'(r)\partial_r W(r,1)\eta^{d-1}(r)\right\}\\&+q\sum_{t=\Tss}^{\Th}\Bigl[W(\X_{t-1},\Y_t)-W(\X_{t-2},\Y_t)\Bigr]\\
&=qA^{\frac{d}{2-d}}\left\{e^\mu(q-1)^d\eta^d(r_-)+ W(r_-,1)\eta^d(r_-)+\int_{r_-}^{r_m}dr\, \xi'(r)\partial_r W(r,1)\eta^{d-1}(r)+\eta^d(r_m)W(r_s,1)-\eta^d(r_m)W(r_m,1)\right\}.\\
\end{aligned}
\end{equation}
The entropy is computed simply by $\Phi(\mu)=\ln Z_{\rm fac}-\frac{d}{2}\ln Z_{\rm var}$. Then, we obtain $m(r)$ with the same expression as in Eq.~\eqref{eq:app_D83} (with $r\leq r_m$). The cumulative is given by

\begin{equation}\label{eq:app_D_95}
\mP^{(\infty)}(m)=\frac{\xi(r_-)\left[\eta(r_-)+\eta^{d-1}(r_-)h(r_-,1)\right]+\displaystyle\int_{r_-}^{r(m)}dr\,\xi'(r)\left[\eta(r)-\xi(r)+\eta^{d-1}(r)\left(h(r,1)+r\partial_xg(r,1)\right)\right]}{2\eta(r_-)\xi(r_-)+2\int_{r_-}^{r_m}dr\, \xi'(r)\eta(r)+2\eta^2(r_m)\left(r_s-r_m\right)-\left(r_s\eta(r_m)\right)^2}, \quad m\in(0,1).
\end{equation}

In this case for $m\to1^-$ the cumulative does not give one: there is a missing probability mass corresponding to the time window   $[\Tss,\Th]$, which can be obtained as $1-\mP^{(\infty)}(1^-)$. The order parameter is then given by $\langle m \rangle=\int_0^1dm[1-\mP^{(\infty)}(m)]$. Indeed $\langle m \rangle=\int_0^1\,dm\frac{d\mP^{(\infty)}}{dm}m+1-\mP^{(\infty)}(1^-)=\mP^{(\infty)}(1^-)+1-\mP^{(\infty)}(1^-)-\int_0^1dm\,\mP^{(\infty)}(m)$.

\begin{figure*}[t]
    \centering
    \begin{minipage}[t]{0.3\textwidth}
        \vspace{0pt}
        \centering
        \includegraphics[width=\linewidth]{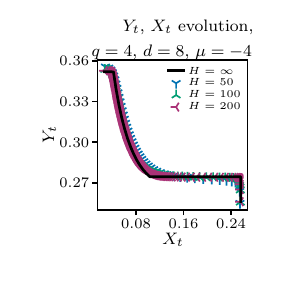}
    \end{minipage}
     \begin{minipage}[t]{0.3\textwidth}
        \vspace{20pt}
        \centering
        \includegraphics[width=\linewidth]{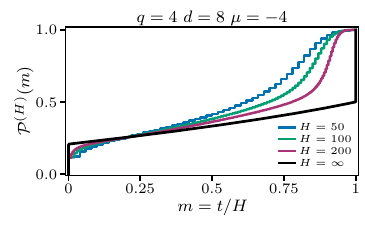}
    \end{minipage}
    \begin{minipage}[t]{0.3\textwidth}
    \vspace{20pt}
        \centering
        \MixedDoodle
    \end{minipage}
    \caption{\textbf{Mixed Branch: evolution of $\X_t,\Y_t$ and $\mP^{\infty}(m)$.} \textit{(Left.)}
    Comparison of the theoretical predictions for the evolution of $\X_t$ and $\Y_t$ in the $\Th\to\infty$ limit (in the mixed branch)  with numerical solutions of \Eq{eq:system_app} at finite $\Th$, for $q=4$, $d=8$, and $\mu=-4$. \textit{(Center.)} The cumulative distribution of the rescaled time $m$. As $\Th$ increases the $\Th\to\infty$ prediction is progressively approached, providing evidence  that for these parameters the system is described by the mixed branch. 
    \textit{(Right.)} A sketch of the $S_t\in R^4$ dynamic connecting the left to the right manifold in this case.}
    \label{fig:app_comparison_mixed}
\end{figure*}

Also for the  mixed branch we compare the evolution of $\X_t,\Y_t$ at large but finite $\Th$ with the theoretical predictions from the $\Th\to \infty$ computation (see Figure~\ref{fig:app_comparison_mixed}). 

This terminates the discussion of the analytical methodology used to describe the Sudokus that dominate the measure in  Eq.~\eqref{eq:eqmesure} in the $\Th\to\infty$ limit. Depending on $q,d,\mu$, the system will be described by one of these branches, with the fast branch corresponding to shallow reasoning while the marginal or mixed ones to deep reasoning (as they both have positive seriality).  For high values of $\mu$, the system will always be described by the fast branch. For $q=d$ the system presents no transition and the branch that describes the system is always the fast branch (for all $\mu$). For $d>q$, below a certain critical $\mu$, the physicality conditions select either the marginal or mixed branch, and we report the branch types in Tables~\ref{tab:table_main} and~\ref{tab:additional_rs_thresholds}. Provided that $s(\rho_{\rm c})>0$, this branch change marks the onset of deep reasoning. We checked in particular that for every $d>q$ with $q$ up to 10 and $d\leq d^{\rm uncol}$ ($d^{\rm uncol}$ being the coloring threshold) that the system presents a marginal or mixed branch at sufficiently small $\mu$.

This completes the derivation of the three branches. We have identified the conditions that each branch must satisfy to be physical, such as the dynamical accessibility condition in \Eq{eq:D_55_app} for the fast branch. One may then ask whether two branches can satisfy their respective conditions for the same values of $q,d,\mu$. In Appendix~\ref{app:exlusivity}, we show by contradiction that whenever one branch exists and is physical, any solution on either of the other two branches violates at least one of its physicality conditions. Thus, for each choice of $q,d,\mu$, whenever a physical solution exists, the system is described by a single branch.

\section{Summary of all the equations, both for finite \texorpdfstring{$H$}{H} and \texorpdfstring{$H\to\infty$}{H → ∞}}

We collect, for the convenience of the reader, all the equations needed to compute the observables of interest, both at finite $\Th$ and in the limit $\Th\to\infty$. Furthermore, for finite $\Th$, we detail two methods for solving these equations numerically.

\subsection{Summary of the equations for finite \texorpdfstring{$\Th$}{H}.}
The single-edge messages $\psi(t,\tau)$ can be decomposed in $3$ sectors, as argued in Appendix~\ref{app:finiteT} 
\begin{equation}
    \psi^{\to}(t,\tau)=\begin{cases}
       \E_t \quad {\rm if } \quad \tau\leq t-2,\\
        \B_t \quad {\rm if } \quad \tau= t-1,\\
        \L_t \quad {\rm if } \quad \tau\geq t. \\
    \end{cases}
\end{equation}
The $\E_t$, $\B_t$, $\L_t$ equations satisfy the recursion 
\begin{align}
     \L_0&=\X_0=Ae^\mu[\Y_0(q-1)]^{d-1},\quad  \L_t=A[f(\X_{t-1},\Y_{t})-f(\X_{t-2},\Y_{t})],\quad  1\leq t\leq \Th,\label{eq:first}\\
     \B_t&=A[g(\X_{t-1},\Y_t)-f(\X_{t-2},\Y_t)], \quad 1\leq t\leq \Th\label{eq:second},\\
    \E_t&=A[g(\X_{t-1},\Y_t)-g(\X_{t-2},\Y_t)] \quad 2\leq t\leq \Th,\label{eq:third}
\end{align}
with 
\begin{equation}\label{D6appeq}
    \Y_t=\X_t+\B_{t+1}+\sum_{\ell=t+2}^{\Th}\E_\ell, \quad X_t=\sum_{\ell=0}^t \L_\ell,
\end{equation}
where $\X_t=0$ for $t<0$, and
\begin{equation}
\begin{aligned}
     g(x,y)&=\sum_{c=0}^{q-2}\binom{q-2}{c}(-1)^c[(q-1)y-cx]^{d-1},    \\  f(x,y)&=\sum_{c=0}^{q-1}\binom{q-1}{c}(-1)^c[(q-1)y-cx]^{d-1},\\
     h(x,y)&=g(x,y)-f(x,y).
     \end{aligned}
\end{equation}
The recursions of $\X_t$ and $\Y_t$ are given by (this is the same as \Eq{eq:system_app})
   \begin{equation}\label{eq:system_app2}
\begin{aligned}
\X_{t+1} &= \X_t + A\Bigl[f(\X_t,\Y_{t+1}) - f(\X_{t-1},\Y_{t+1})\Bigr], \qquad 1\leq t\leq \Th-1,\\
\X_0 &= Ae^\mu\bigl[(q-1)\Y_0\bigr]^{d-1}, \qquad \X_1 = \X_0 + Af(\X_0,\Y_1),\\[4pt]
\Y_{t-1} &= \Y_{t} + A\Bigl[h(\X_{t-1},\Y_{t}) - h(\X_{t-1},\Y_{t+1})\Bigr], \qquad 1\leq t\leq \Th-1,\\
\Y_{\Th} &= \X_{\Th}, \qquad \Y_{\Th-1} = \Y_{\Th} + Ah(\X_{\Th-1},\Y_{\Th}).
\end{aligned}
\end{equation}
The free entropy is 
\begin{equation}
\begin{aligned}
    \Phi(\mu)& = \ln Z_{\rm fac}-\frac d 2\ln Z_{\rm var}\\
    Z_{\rm var} &= q(q-1)\Biggl\{2\sum_{\ell=0}^{\Th}\Y_\ell(\X_\ell-\X_{\ell-1})-\bigl(\X_{\Th}\bigr)^2\Biggr\},\\
Z_{\rm fac} &= q(q-1)^d e^\mu(\Y_0)^d+q\sum_{t=1}^{\Th}\Bigl[W(\X_{t-1},\Y_t)-W(\X_{t-2},\Y_t)\Bigr],
\end{aligned}
\end{equation}
where (see Eq.\eqref{eq:def_W})
\begin{equation}
W(x,y)
=\sum_{c=0}^{q-1}\binom{q-1}{c}(-1)^c
  \bigl[(q-1)y-cx\bigr]^d.
\end{equation}
The hint density at a certain $\mu$ and the entropy at a given $\rho$ are
\begin{equation}
    \rho(\mu)=\partial_\mu\Phi(\mu),\qquad s(\mu)=\Phi(\mu)-\mu\rho(\mu).
\end{equation}
The cumulative distribution $\mP^{(H)}(t)$ is given by (same as \Eq{eq:app_eq_cumulative_B32})
\begin{align}
    \mP^{(\Th)}(t)=\frac{q(q-1)}{Z_{\rm var}}\Biggl\{
&A\sum_{\ell=2}^{t}\X_{\ell-2}\Bigl[g(\X_{\ell-1},\Y_\ell)-g(\X_{\ell-2},\Y_\ell)\Bigr] \nonumber\\
&+\sum_{\ell=1}^{t}(\X_\ell-\X_{\ell-1})(\Y_\ell-\X_{\ell-1})+\X_0\Y_0 \nonumber\\
&+A\sum_{\ell=1}^{t}(\X_{\ell-1}-\X_{\ell-2})\Bigl[g(\X_{\ell-1},\Y_\ell)-f(\X_{\ell-2},\Y_\ell)\Bigr]
\Biggr\}.
\end{align}

\subsection{Solving numerically the equations at finite \texorpdfstring{$\Th$}{H}.} 
Given a set of $q,d,\mu$ values, we want to  determine the observables. To do so we need to compute $\X_t$ and $\Y_t$. Two different numerical schemes are employed to do this, which we detail below. For these numerical schemes, we set $A=1$. We argue why this is possible at the end of Appendix~\ref{app:finiteT}, see the discussion following Eq.~\eqref{eq:app_system_end}.
\begin{enumerate}
\item[\textit{a)}] \textit{Direct solution of the shooting problem.}
As discussed in Section~\ref{sec:Analytical results}, \Eq{eq:system_app2} defines a shooting problem: for $\Th\geq1$ we seek initial values $\Y_0,\Y_1$ such that the trajectory satisfies the terminal boundary conditions $\Y_{\Th}=\X_{\Th}$ and $\Y_{\Th-1}=\Y_{\Th}+h(\X_{\Th-1},\Y_{\Th})$. For each trial pair $(\bar \Y_0,\bar \Y_1)$, we propagate the recursion to time $\Th$ and denote the resulting trajectory by $(\bar\X_t,\bar\Y_t)$. We want to know if the boundary conditions are satisfied. To do so we define the following object (other choices are possible, we found this to work quite well)
\begin{equation}
    R(\bar \Y_0,\bar \Y_1) = \frac{1}{2}\left[\left(\frac{\bar \Y_\Th-\bar \X_\Th}{\text{max}(\bar \Y_\Th, \bar \X_\Th)}\right)^2+\left(\log\left(\frac{\bar \Y_{\Th-1}-\bar \Y_\Th}{h(\bar \X_{\Th-1}, \bar \Y_\Th)}\right)\right)^2\right],
\end{equation}
which is zero if $\bar \Y_{\Th}=\bar \X_{\Th}$ and $\bar \Y_{\Th-1}=\bar \Y_{\Th}+h(\bar \X_{\Th-1},\bar \Y_{\Th})$. Thus our goal is to find $\bar \Y_0$ and $\bar \Y_1$ that minimize both square residual entering in $R$. This in practice we achieve by least-squares minimization (see \cite{branch1999subspace}, which is the standard method implemented by SciPy optimize),  which is a gradient-based method. Still, for very low $\mu$ and large $\Th$ this method is unable to find good $\bar\Y_0$ and  $\bar\Y_1$. This is the method used to produce the Figure~\ref{fig:app_comparison_fast},\ref{fig:app_comparison_marginal},\ref{app:fig_verifty},\ref{fig:app_comparison_mixed}. Its main advantage is that it is relatively simple and  quick and can be run on a standard laptop with $\Th$ up to (around) $200$.

\item[\textit{b)}] \textit{Fixed-point solution of the $\E_t,\L_t,\B_t$ recursion.}
The second method consists of solving the self-consistency equations \eqref{eq:first}--\eqref{eq:third}. A standard approach would be damped fixed-point iteration
\begin{equation}\label{eq:damped_E/B/L}
\begin{aligned}
    \E_t &\leftarrow (1-\delta)\E_t + \delta [g(\X_{t-1},\Y_t)-g(\X_{t-2},\Y_t)] ,\quad\forall\, 2\leq t\leq \Th,\\
    \B_t &\leftarrow (1-\delta)\B_t + \delta [g(\X_{t-1},\Y_t)-f(\X_{t-2},\Y_t)] ,\quad\forall\, 1\leq t\leq \Th,\\
    \L_t &\leftarrow (1-\delta)\L_t + \delta [f(\X_{t-1},\Y_t)-f(\X_{t-2},\Y_t)] ,\quad\forall\, 1\leq t\leq \Th,\\
    \L_0 &\leftarrow (1-\delta)\L_0 +\delta e^\mu[\Y_0(q-1)]^{d-1},
\end{aligned}
\end{equation}
where $\X_t$ and $\Y_t$ are given by \Eq{D6appeq}, and $\delta$ is a damping parameter. At each iteration, all quantities are updated simultaneously using their values from the previous iteration. 

However, this iterative method did not converge numerically for large negative values of $\mu$ at large $\Th$. Thus, we solved the self-consistent \Eq{eq:first}--\eqref{eq:third} using a damped Newton method \cite{kelley1995iterative} combined with continuation in $\mu$. Let $\boldsymbol{\alpha}$ denote the vector of $E$/$B$/$L$ message components, and let $\mathcal{F}_{\mu}$ denote their update given in Eq.~\eqref{eq:damped_E/B/L} with $\delta=1$, followed by normalization.
Denoting by $c_i$ the multiplicity of each sector (i.e. how many neighboring activation times $t_j$ share the same sector for fixed $t_i$), we introduce the sector masses $p_i=c_i\alpha_i$. Excluding components that are 0 (either if $c_i$ is $0$ or if the recursion makes them exactly equal to $0$), the components are parametrized by the logarithm
\begin{equation}
 x_i=\log p_i.
\end{equation}
This parametrization enforces positivity of the $\alpha$. In practice, we equivalently use the log ratios $x_i=\log(p_i/p_r)$, with $r$ fixed during each Newton solve. The fixed-point condition can then be written as
\begin{equation}
 R_i(\boldsymbol{x};\mu)
 =
 \log\left(c_i[\mathcal{F}_{\mu}(\bm{\alpha}(\bm{x}))]_i\right) -x_i\overset{!}{=}0.
\end{equation}
We find the zeros of $\mathbf{R}$ with the Newton method.
At each Newton iteration, we solve
\begin{equation}
 J(\boldsymbol{x})\,\Delta\bm{x}=-\boldsymbol{R}(\bm{x}),
 \qquad \bm{x}\leftarrow \bm{x}+\lambda\Delta\bm{x}.
\end{equation}
$J$ is the Jacobian of the $\bm R$ with respect to $\bm x$, i.e. $J_{ij}(\bm x)=\partial R_i/\partial x_j$. The Jacobian is evaluated analytically. The first equation is a linear system that gives the proposed correction $\Delta \bm x$. Then $\bm x$ is updated with this correction in the second equation. $\lambda$ is the step length. We chose it in a way to prevent excessively large changes in the logarithmic coordinates: the initial trial step length is
 $\lambda=\min\left(1,L/\|\Delta\bm{x}\|_\infty \right),$
with $L$ a hyperparameter. We repeatedly halve $\lambda$ until
$ \|\bm{R}(\boldsymbol{x}+\lambda\Delta\bm{x})\|_2^2\leq(1-10^{-4}\lambda)\,\|\bm{R}(\bm{x})\|_2^2$.
The recursion is evaluated in the logarithmic domain using log-sum-exp operations, allowing very small message components to be retained without imposing a numerical cutoff. In particular,
the differences involving $f$ and $g$ are evaluated without directly subtracting nearly equal terms, thereby avoiding numerical cancellation. Convergence is checked using both the original normalized-message residual and the logarithmic residual.

Starting from a converged solution, we progressively decrease $\mu$, using the preceding solution to initialize each Newton solve. The continuation step is reduced after an unsuccessful correction and increased when convergence is rapid. This procedure allows us to follow the RS solution into regimes where direct fixed-point iteration fails to converge. It was used to compute the finite-$\Th$ RS entropy curves shown in Figure~\ref{fig:entropy_vs_rho}.

\end{enumerate}

\subsection{Summary of the equations for \texorpdfstring{$\Th\to\infty$}{H → ∞}}\label{general_summary_T_infty}
We collect here all the equations needed to determine the observables of interest for $\Th\to\infty$.  There are three possible branches that describe the state of the system, the fast, the mixed and the marginal branch. For each value of $q,d,\mu$ we considered, only one of the branches can be present. This will be formally shown in Appendix~\ref{app:exlusivity}. In other words, for fixed $q,d,\mu$ the branches will be shown to be mutually exclusive. All the derivations are given in Appendix~\ref{T_infty}.

\textbf{Equations for the fast branch.}
To see if the system is in the fast branch we find the value of  $r$ that solves
\begin{equation}\label{eq:D14repeted}
    \frac{r}{1-r}=\frac{f(r,1)+e^{\mu}(q-1)^{d-1}}{h(r,1)}.
\end{equation}
If the solution $r$ satisfies the linear stability condition 
\begin{equation}\label{eq:D15repeted}
    \chi^*\equiv \frac{1-r}{h(r,1)}\partial_x f(r,1)<1
\end{equation}
and the dynamical accessibility condition
\begin{equation}\label{eq:D16repeted}
        \text{No solution $\tilde r$ of }\quad \tilde r-f(\tilde r,1)\frac{1-r}{h(r,1)}=e^\mu(q-1)^{d-1}\frac{1-r}{h(r,1)} \quad \text{in the interval}\quad \left[e^\mu(q-1)^{d-1}\frac{1-r}{h(r,1)},r\right),
\end{equation}
then the system is in the fast branch. In particular \Eq{eq:D16repeted} and \Eq{eq:D15repeted} are the physicality conditions for the fast branch.
The free entropy, hint density and entropy are 
 given by
\begin{equation}
    \Phi(\mu)=\ln\left[ q\left (e^{\mu}(q-1)^d+W(r,1)\right)\right]-\frac d2\ln \left[q(q-1)\left(2r-r^2\right) \right], \quad \rho(\mu)=\partial_\mu\Phi(\mu),\quad s(\rho)=\Phi(\mu)-\mu\rho(\mu).
\end{equation}
The cumulative distribution $\mP^{(\infty)}(t)$ of deduction times approaches one exponentially fast
\begin{equation}
    1-\mP^{(\infty)}(t) \sim  e^{t\log\chi^*},
\end{equation}
meaning that all the colors are deduced in few steps. The seriality is thus zero (averages taken with respect to $\mP^{(\infty)}(t)$)
\begin{equation}
    \langle m \rangle = \lim _{H\to\infty}\frac{\langle t \rangle}{\Th} = 0.
\end{equation}

The fast branch does not exist if \Eq{eq:D14repeted} has no solutions, while it is nonphysical if either the condition in \Eq{eq:D15repeted} or that in \Eq{eq:D16repeted} is violated. If this happens, the system is described by either the marginal or the mixed branch.

\textbf{Equations for the marginal branch.}
On the marginal branch $\X_t$ and $\Y_t$ are described by the scaling Ansatz $x(m)$ and $y(m)$. We define 
\begin{equation}
    r(m) = \frac{x(m)}{y(m)}, \quad y(m)=A^{\frac1{2-d}}\eta(r(m)), \quad x(m)=A^{\frac1{2-d}}\xi(r(m)),
\end{equation}
with  $\eta$ and $\xi$  given by
\begin{equation}\label{eq:app_D21_repeted}
\eta(r)=[\partial_xf(r,1)]^{\frac{1}{2-d}}, \quad \xi(r)={[\partial_xf(r,1)]^{\frac{1}{2-d}}}r.
\end{equation}
To see if the system is in the marginal branch we solve the following equations
\begin{equation}\label{eq:app_D_22_repeted}
        1=r_++\frac{h(r_+,1)}{\partial_xf(r_+,1)}, \quad r_-=\frac{e^{\mu}(q-1)^{d-1}+f(r_-,1)}{\partial _xf(r_-,1)},
\end{equation}
and check the condition
\begin{equation}\label{eq:app_D_23_repeted}
     \xi'(r) \geq 0, \quad  \eta'(r)\leq 0 \quad \forall\, r\in (r_-,r_+),\quad \text{with}\quad  r_-<r_+
\end{equation}
where $ \xi'(r)= \partial_r \xi(r)$. In particular \Eq{eq:app_D_23_repeted} is the physicality condition for the marginal branch. If there exist solutions of \Eq{eq:app_D_22_repeted} which satisfy the condition  \Eq{eq:app_D_23_repeted} then the system is in the marginal branch. The observables are the following.
The free entropy is given by
\begin{multline}
    \Phi(\mu)=\ln \left(q\left\{e^\mu(q-1)^d\eta^d(r_-)+ W(r_-,1)\eta^d(r_-)+\int_{r_-}^{r_+}dr\, \xi'(r)\partial_r W(r,1)\eta^{d-1}(r)\right\}\right)-\\\frac{d}{2}\ln \left(q(q-1)\left\{2\eta(r_-)\xi(r_-)-\xi^2(r_+)+2\int_{r_-}^{r_+}dr\, \xi'(r)\eta(r)\right\}\right).
\end{multline}
Hint density and entropy are again computed as $\rho(\mu)=\partial_\mu \Phi(\mu)$ and $s(\rho)=\Phi(\mu)-\rho(\mu)\mu$. From the monotonicity of $r(m)$, we define the inverse function $m(r)$, which satisfies
\begin{equation}
        m(r)=\frac{\int_{r_-}^{r}\,dr\left(-\eta'(r)\xi'(r)\right)^{\frac{1}{2}}}{\int_{r_-}^{r_+}\, dr\left(-\eta'(r)\xi'(r)\right)^{\frac{1}{2}}},\quad r\in(r_-,r_+).
\end{equation}
Inverting $m(r)$, we determine $r(m)$ and we have that the cumulative is given by
\begin{equation}
    \mP^{(\infty)}(m)\!=\!\frac{\xi(r_-)\!\left[\eta(r_-)+\eta^{d-1}(r_-)h(r_-,1)\right]+\displaystyle\int_{r_-}^{r(m)}\!dr\,\xi'(r)\!\left[\eta(r)-\xi(r)+\eta^{d-1}(r)\left(h(r,1)+r\partial_xg(r,1)\right)\right]}{2\eta(r_-)\xi(r_-)-\xi^2(r_+)+2\displaystyle\int_{r_-}^{r_+}\!dr\,\xi'(r)\eta(r)}, \text{ with } m\in(0,1].
\end{equation}
The seriality is then obtained as 
\begin{equation}\label{eq:app_D27_rep}
    \langle m \rangle = \int_0^1dm \,(1-\mP^{(\infty)}(m)).
\end{equation}
The cumulative has a jump at $m=0$ of size
\begin{equation}\label{eq:D28_repeted}
    \lim_{m\to 0^+} \mP^{(\infty)}(m)= \!\frac{\xi(r_-)\!\left[\eta(r_-)+\eta^{d-1}(r_-)h(r_-,1)\right]}{2\eta(r_-)\xi(r_-)-\xi^2(r_+)+2\displaystyle\int_{r_-}^{r_+}\!dr\,\xi'(r)\eta(r)}.
\end{equation}

If the system is described by neither the marginal nor the fast branch, we find that it is described by the mixed branch for all values of $q,d$ we considered. The summary of the mixed branch equations is reported below

\textbf{Equations for the mixed branch.}
To determine if the system is in the mixed branch we solve the following equations:
\begin{equation}\label{eq:D29repeted}
    r_-=\frac{e^{\mu}(q-1)^{d-1}+f(r_-,1)}{\partial _xf(r_-,1)},\quad     r_s=r_m+\frac{f(r_s,1)-f(r_m,1)}{\partial_x f({r_m,1})},\quad 1=r_s+\frac{h(r_s,1)}{\partial_x f(r_m,1)}
\end{equation}
and we check that ($\xi$ and $\eta$ defined in \Eq{eq:app_D21_repeted})
\begin{equation}\label{eq:mixed_monotonicity_summary}
     \xi'(r) \geq 0, \quad  \eta'(r)\leq 0 \quad \forall\, r\in (r_-,r_m), \text{with}\quad  r_-<r_m
\end{equation}
and that 
\begin{equation}\label{chi**}
    \chi^{**}=\frac{1-r_s}{h(r_s,1)}\partial_x f(r_s,1)<1,
\end{equation}
and that 
\begin{equation}\label{D34}
\text{No solution $\tilde r$ of }\quad \tilde r-r_m=\frac{f(\tilde r,1)-f(r_m,1)}{\partial_r f(r_m,1)} \quad \text{in the interval}\quad (r_m,r_s).
\end{equation}
These are the three physicality conditions for the mixed branch.
In practice, whenever neither the marginal nor the fast branch describes the system, we find solutions to \Eq{eq:D29repeted} that satisfy these conditions. If the system is in the mixed branch the entropy is 

\begin{multline}
    \Phi(\mu)=\\\ln \left(q\left\{e^\mu(q-1)^d\eta^d(r_-)+ W(r_-,1)\eta^d(r_-)+\int_{r_-}^{r_m}dr\, \xi'(r)\partial_r W(r,1)\eta^{d-1}(r)+\eta^d(r_m)W(r_s,1)-\eta^d(r_m)W(r_m,1)\right\}\right)-\\
    \frac{d}{2}\ln \left(q(q-1)\left\{2\eta(r_-)\xi(r_-)+2\int_{r_-}^{r_m}dr\, \xi'(r)\eta(r)+2\eta^2(r_m)\left(r_s-r_m\right)-\left(r_s\eta(r_m)\right)^2\right\}\right).
\end{multline}
Hint density and entropy are again computed as $\rho(\mu)=\partial_\mu \Phi(\mu)$ and $s(\rho)=\Phi(\mu)-\rho(\mu)\mu$. The cumulative is given by 
\begin{equation}
    \mP^{(\infty)}(m)=\begin{cases}\frac{\xi(r_-)\left[\eta(r_-)+\eta^{d-1}(r_-)h(r_-,1)\right]+\displaystyle\int_{r_-}^{r(m)}dr\,\xi'(r)\left[\eta(r)-\xi(r)+\eta^{d-1}(r)\left(h(r,1)+r\partial_xg(r,1)\right)\right]}{2\eta(r_-)\xi(r_-)+2\int_{r_-}^{r_m}dr\, \xi'(r)\eta(r)+2\eta^2(r_m)\left(r_s-r_m\right)-\left(r_s\eta(r_m)\right)^2}, \quad \text{for}\quad  m\in(0,1),\\
    1,\quad  \text{for}\quad  m=1
    \end{cases}
\end{equation}
where $r(m)$ is obtained after inverting the function
\begin{equation}
        m(r)=\frac{\int_{r_-}^{r}\,dr\left(-\eta'(r)\xi'(r)\right)^{\frac{1}{2}}}{\int_{r_-}^{r_m}\, dr\left(-\eta'(r)\xi'(r)\right)^{\frac{1}{2}}},\quad r\in(r_-,r_m).
\end{equation}
The seriality is computed again as in \Eq{eq:app_D27_rep}. The cumulative is discontinuous both at $m=1$ and $m=0$. The mass at 
$m=0$ is given by 
\begin{equation}\label{eq:mixed_initial_mass_summary}
    \lim_{m\to 0} \mP^{(\infty)}(m)= \!\frac{\xi(r_-)\!\left[\eta(r_-)+\eta^{d-1}(r_-)h(r_-,1)\right]}{2\eta(r_-)\xi(r_-)+2\int_{r_-}^{r_m}dr\, \xi'(r)\eta(r)+2\eta^2(r_m)\left(r_s-r_m\right)-\left(r_s\eta(r_m)\right)^2}.
\end{equation}

\section{Branch transitions and mutual exclusivity}
Having summarized the equations for the different branches in the limit $\Th\to\infty$, we now discuss their properties and the transitions between them. In particular, we argue that the seriality is continuous at a transition from the fast to the marginal branch and discontinuous at a transition from the fast to the mixed branch. We also show that the physicality conditions of the three branches are mutually exclusive.

\subsection{Continuous and discontinuous transitions in seriality.}\label{app:continuosvsdiscontinuos}
We justify why the two types of transition, from the fast branch to the mixed or marginal branch, give rise to different behaviour in seriality. We begin with the marginal-to-fast transition.
Notice that if the fast fixed point remains dynamically accessible up to $\rho_{\rm c}$ and the physicality condition that is lost is $\chi^*<1$, then $\chi^*$ reaches one at $\rho_{\rm c}$. In \Eq{eq:D15repeted}, this gives
\begin{equation}
\frac{1-r}{h(r,1)}=\frac{1}{\partial_x f(r,1)}.
\end{equation}
This is precisely the equation defining $r_+$ on the marginal branch in \Eq{eq:app_D_22_repeted}. Notice that using this identity in \Eq{eq:D14repeted}, which defines $r$ on the fast branch, we obtain
\begin{equation}
r=\frac{e^{\mu_{\rm c}}(q-1)^{d-1}+f(r,1)}{\partial_x f(r,1)}.
\end{equation}
This is precisely the equation defining $r_-$ on the marginal branch at $\mu_{\rm c}$. Hence, if the system presents a marginal-to fast transition, $r_-$ tends to $r_+$ as $\rho\to\rho_{\rm c}^{-}$ along the marginal branch. Using $\xi(r)=r\eta(r)$ and the equation defining $r_+$, we find from \Eq{eq:D28_repeted} that
\begin{equation}
\lim_{\rho\to\rho_{\rm c}^{-}}\mP^{(\infty)}(0^+)=1.
\end{equation}
Thus, in this case the seriality tends to zero as $\rho\to\rho_c^-$ (it is bounded above by $1-\mP^{(\infty)}(0^+)$). Since it is zero on the fast branch, the transition is continuous.

We now consider the mixed to fast transition. If at $\rho_{\rm c}$ the condition that is lost is dynamical accessibility, there is a new solution $\tilde r<r$ of the equation in \Eq{eq:D16repeted},
\begin{equation}
\tilde r-f(\tilde r,1)\frac{1-r}{h(r,1)}=e^{\mu_{\rm c}}(q-1)^{d-1}\frac{1-r}{h(r,1)}.
\end{equation}
Notice that when this solution first appears, the derivative of the left-hand side with respect to $\tilde r$ must vanish. Otherwise, the solution would persist for small changes of $\mu$ toward the side where the fast fixed point is accessible. We therefore have
\begin{equation}
\frac{1-r}{h(r,1)}=\frac{1}{\partial_x f(\tilde r,1)}.
\end{equation}
Using this identity in \Eq{eq:D16repeted} and in \Eq{eq:D14repeted}, which defines $r$ on the fast branch, we obtain
\begin{align}
\tilde r&=\frac{e^{\mu_{\rm c}}(q-1)^{d-1}+f(\tilde r,1)}{\partial_x f(\tilde r,1)},\\
r&=\tilde r+\frac{f(r,1)-f(\tilde r,1)}{\partial_x f(\tilde r,1)},\\
1&=r+\frac{h(r,1)}{\partial_x f(\tilde r,1)}.
\end{align}
These are precisely the equations defining $r_-$, $r_m$, and $r_s$ on the mixed branch in \Eq{eq:D29repeted}. At $\mu_{\rm c}$, $r$ corresponds to $r_s$, and $\tilde r$ is the common value of $r_-$ and $r_m$. Thus, $r_-\to r_m$  as $\rho\to\rho_{\rm c}^{-}$ along the mixed branch, and
\begin{equation}
\mP^{(\infty)}(1^-)-\mP^{(\infty)}(0^+)=\frac{\displaystyle\int_{r_-}^{r_m}\!\mathrm dr\,\xi'(r)\Bigl[\eta(r)-\xi(r)+\eta(r)^{d-1}\bigl(h(r,1)+r\,\partial_x g(r,1)\bigr)\Bigr]}{2\eta(r_-)\xi(r_-)+2\displaystyle\int_{r_-}^{r_m}\!\mathrm dr\,\xi'(r)\eta(r)+2\eta(r_m)^2(r_s-r_m)-\bigl[r_s\eta(r_m)\bigr]^2}\longrightarrow0.
\end{equation}
Thus $\mP^{(\infty)}(1^-)$ and $\mP^{(\infty)}(0^+)$ approach the same value. The term $1-\mP^{(\infty)}(1^-)$ in \Eq{eq:avgserialitymixed} then gives a positive contribution to the seriality as $\rho\to\rho_{\rm c}^{-}$. Since the seriality is zero on the fast branch, the transition is discontinuous at $\rho_{\rm c}$ in this case.

\subsection{Mutual exclusivity of the physical branches}\label{app:exlusivity}

\textbf{Fast and marginal branches.}
Suppose (by contradiction) that the fast and marginal branches are both physical for the same $q,d,\mu$. Then \Eq{eq:D14repeted} admits a solution $r$ that satisfies \Eq{eq:D15repeted}. Similarly, \Eq{eq:app_D_22_repeted} admits solutions $r_-,r_+$ that satisfy \Eq{eq:app_D_23_repeted}, which in particular requires $r_-<r_+$. We first show that $r>r_+$.
\begin{equation}
    \frac{(1-r)\partial_x f(r,1)}{h(r,1)}<1
\end{equation}
while the first equation in \Eq{eq:app_D_22_repeted} gives
\begin{equation}
    \frac{(1-r_+)\partial_x f(r_+,1)}{h(r_+,1)}=1
\end{equation}
so we have the same ratio, that in one case is smaller than one, and in the other exactly one. But this ratio we showed  to be a decreasing function of the argument in the last paragraph in Appendix~\ref{app:finiteT}, so $r>r_+>r_-$. At the same time the function 
$    \frac{x h(x,1)}{1-x}-f(x,1) $ is an increasing function of $x\in(r_+,r)$ (here we use the symbol $x$ to avoid confusion with $r$, which is reserved to denote the solution of \Eq{eq:D14repeted}). This can be easily shown (we consider $x$ in the interval $0\leq x<1$, given that all the $r,r_+,r_-$ variables are always smaller than one, given that they represent $\X_t/Y_t\leq 1$) by  taking the opportune derivative
\begin{equation}\label{D41}
\begin{aligned}
\frac{d}{dx}\left[\frac{xh(x,1)}{1-x}-f(x,1)\right]&=\frac{h(x,1)}{(1-x)^2}+\frac{x\partial_x h(x,1)}{1-x}-\partial_x f(x,1)\\
&=\frac{h(x,1)}{(1-x)^2}+\frac{(d-1)h(x,1)-\partial_x f(x,1)}{1-x}-\partial_x f(x,1)\\
&=(d-2)\frac{h(x,1)}{1-x}+\frac{(2-x)h(x,1)}{(1-x)^2}-\frac{2-x}{1-x}\partial_x f(x,1)\\
&=(d-2)\frac{h(x,1)}{1-x}+\frac{2-x}{1-x}\left[\frac{h(x,1)}{1-x}-\partial_x f(x,1)\right],
\end{aligned}
\end{equation}
where we used $x\partial_x h(x,1)=(d-1)h(x,1)-\partial_x f(x,1)$, which follows from the homogeneity of $h$ and the identity $\partial_y h=\partial_x f$. Then, given that $x\in (r_+,r)$, the bracket term is  bigger than zero (for $x\in (r_+,r)$ the $\frac{(1-x)\partial_x f(x,1)}{h(x,1)}$ is smaller then one, which we used also before). So the derivative is positive and $    \frac{x h(x,1)}{1-x}-f(x,1) $ is a nondecreasing function of $x\in(r_+,r)$.   

Then, we have that
\begin{equation}\label{contradiction_fast_marginal_1}
    e^{\mu}(q-1)^{d-1} = \frac{rh(r,1)}{1-r}-f(r,1) >  \frac{r_+h(r_+,1)}{1-r_+}-f(r_+,1) \underset{\text{\Eq{eq:app_D_22_repeted}}}{=} r_+\partial_x f(r_+,1)-f(r_+,1)
\end{equation}
given that $r>r_+$. Then from \Eq{eq:app_D_22_repeted} for $r_-$
\begin{equation}\label{contradiction_fast_marginal_2}
    e^{\mu}(q-1)^{d-1} = \partial_x f(r_-,1)r_--f(r_-,1) \leq r_+\partial_x f(r_+,1)-f(r_+,1)
\end{equation}
The inequality follows because the function 
\begin{equation}
    \partial_x f(x,1)x-f(x,1)
\end{equation}
is nondecreasing on $(r_-,r_+)$. Indeed, $\eta'(x)\leq0$ in \Eq{eq:app_D_23_repeted} implies $\partial_x^2 f(x,1)\geq0$, and hence
\begin{equation}\label{D45}
    \frac{d}{dx} [    \partial_x f(x,1)x-f(x,1)] = \partial_x^2 f(x,1)x \geq 0 \quad \text{for} \quad x\in (r_-,r_+).
\end{equation}

Thus, we have a contradiction between \Eq{contradiction_fast_marginal_1} and \Eq{contradiction_fast_marginal_2}. Thus, the fast and marginal branches cannot coexist. 

\textbf{Fast and mixed branches.}
We argue similarly for the mixed and fast branches. Let's assume once more by contradiction that the mixed and fast branches coexist. Then we find  $r_-, r_s, r_m$ that satisfy \Eq{eq:D29repeted} and which meet the conditions in \Eq{eq:mixed_monotonicity_summary} and \Eq{chi**} (solution of the mixed branch). Similarly we would have an  $r$ which satisfies \Eq{eq:D14repeted} which meets the condition in \Eq{eq:D15repeted} (solution of the fast branch). We will firstly show that $r_s\geq r$. Firstly, we have that 
\begin{equation}\label{D46}
    e^{\mu}(q-1)^{d-1} = r_-\partial _x f(r_-,1)-f(r_-,1), \quad \partial_x f(r_m,1) = \frac{h(r_s,1)}{1-r_s} = \frac{f(r_s,1)-f(r_m,1)}{r_s-r_m}
\end{equation}
Now for $x\in (r_-,r_m) $ the function $    \partial_x f(x,1)x-f(x,1)
 $ is nondecreasing by the same argument as in \Eq{D45}, so we have
 \begin{equation}
     e^{\mu}(q-1)^{d-1} = {r_-\partial _x f(r_-,1)-f(r_-,1)} \leq \partial_x f(r_m,1)r_s- f(r_s,1)
 \end{equation}
so all in all 
 \begin{equation}
     e^{\mu}(q-1)^{d-1}  \leq \frac{h(r_s,1)}{1-r_s}r_s- f(r_s,1)
 \end{equation}
 at the same time the condition  \Eq{eq:D14repeted}  for $r$ implies
 \begin{equation}
    e^{\mu}(q-1)^{d-1} = \frac{r}{1-r}h(r,1)-f(r,1) ,
 \end{equation}
 and thus 
 \begin{equation}\label{D50}
     \frac{r}{1-r}h(r,1)-f(r,1) \leq  \frac{h(r_s,1)}{1-r_s}r_s- f(r_s,1)
 \end{equation}
Suppose that $r_s<r$. Since $(1-x)\partial_x f(x,1)/h(x,1)$ is decreasing, \Eq{chi**} gives, for $x\in(r_s,r)$,
 \begin{equation} 
 \frac{(1-x)\partial_x f(x,1)}{h(x,1)}\leq \frac{(1-r_s)\partial_x f(r_s,1)}{h(r_s,1)}=\chi^{**}<1. \end{equation}
 Thus, $h(x,1)/(1-x)>\partial_x f(x,1)$ throughout this interval. Then using the derivative calculated for \Eq{D41}, we obtain
\begin{equation}
\frac{d}{dx}\left[\frac{xh(x,1)}{1-x}-f(x,1)\right]=(d-2)\frac{h(x,1)}{1-x}+\frac{2-x}{1-x}\left[\frac{h(x,1)}{1-x}-\partial_x f(x,1)\right]>0.
\end{equation}
It follows that
\begin{equation} 
\frac{r_s h(r_s,1)}{1-r_s}-f(r_s,1)<\frac{rh(r,1)}{1-r}-f(r,1). 
\end{equation}
This contradicts \Eq{D50}, so $r\leq r_s$. To show that $r_m<r$, suppose that $r\leq r_m$. Since $(1-x)\partial_x f(x,1)/h(x,1)$ decreases for $0<x<1$, for every $x\in[r_m,r_s]$ we have
\begin{equation} \frac{(1-x)\partial_x f(x,1)}{h(x,1)}\leq\frac{(1-r)\partial_x f(r,1)}{h(r,1)}<1, \end{equation}
where the last inequality is \Eq{eq:D15repeted}. Using $x\partial_x h(x,1)=(d-1)h(x,1)-\partial_x f(x,1)$, we obtain
\begin{equation} \label{D55}
\frac{d}{dx}\left[\frac{h(x,1)}{1-x}\right]=\frac{(d-2)h(x,1)}{x(1-x)}+\frac{1}{x(1-x)}\left[\frac{h(x,1)}{1-x}-\partial_x f(x,1)\right]>0. 
\end{equation}
Since $r_m<r_s$, this gives
\begin{equation}
\frac{h(r_s,1)}{1-r_s}>\frac{h(r_m,1)}{1-r_m}>\partial_x f(r_m,1),
\end{equation}
which contradicts $h(r_s,1)/(1-r_s)=\partial_x f(r_m,1)$ in \Eq{eq:D29repeted}. Thus $r_m<r$.
Thus, we have all in all the ordering $r_m<r\leq r_s$. We now see why this brings a contradiction.

Firstly, the accessibility condition for the fast branch in \Eq{eq:D16repeted} implies that
\begin{equation} 
e^\mu(q-1)^{d-1}+f(\tilde r,1)-\frac{\tilde r h(r,1)}{1-r}=0 
\end{equation}
has no solution for $0\leq\tilde r<r$. Indeed, since $f(\tilde r,1)\geq0$, any such solution would satisfy $\tilde r\geq e^\mu(q-1)^{d-1}(1-r)/h(r,1)$ and would therefore lie in the interval excluded by \Eq{eq:D16repeted}. The left-hand side is positive at $\tilde r=0$ and is continuous, so it is also positive at $\tilde r=r_m$. Using then \Eq{eq:D14repeted} to express the factor $e^\mu(q-1)^{d-1}$ in terms of $r$, we obtain
\begin{equation} 
0<e^\mu(q-1)^{d-1}+f(r_m,1)-\frac{r_m h(r,1)}{1-r}=(r-r_m)\frac{h(r,1)}{1-r}-\bigl[f(r,1)-f(r_m,1)\bigr]. 
\end{equation}

For the mixed branch, \Eq{eq:D29repeted} gives (together with \Eq{D46})
\begin{equation}
f(r_s,1)-f(r_m,1)=(r_s-r_m)\partial_x f(r_m,1).
\end{equation}
The stability condition $\chi^{**}<1$ gives $\partial_x f(r_s,1)<\partial_x f(r_m,1)$. Then since $[f(r_s,1)-f(x,1)]/(r_s-x)$ tends to $\partial_x f(r_s,1)$ as $x\to r_s^-$, for $x\in(r_m,r_s)$ sufficiently close to $r_s$ we have
\begin{equation} 
f(r_s,1)-f(x,1)<(r_s-x)\partial_x f(r_m,1). 
\end{equation}
Then, the following holds for $x$ close to $r_s$
\begin{equation} \label{D61}
\begin{aligned} f(x,1)-f(r_m,1)&=\bigl[f(r_s,1)-f(r_m,1)\bigr]-\bigl[f(r_s,1)-f(x,1)\bigr]\\ &>(r_s-r_m)\partial_x f(r_m,1)-(r_s-x)\partial_x f(r_m,1)=(x-r_m)\partial_x f(r_m,1). \end{aligned} \end{equation}
But then the accessibility condition \Eq{D34} for the mixed branch excludes equality in \Eq{D61} for any  $x\in(r_m,r_s)$, so by continuity the inequality holds throughout this interval. At $x=r_s$, equality follows from \Eq{eq:D29repeted}. Thus, since $r_m<r\leq r_s$, we have $(r-r_m)\partial_x f(r_m,1)\leq f(r,1)-f(r_m,1)$.

Finally, since $h(x,1)/(1-x)$ is increasing on the stable interval $[r,r_s]$, combining these inequalities with \Eq{eq:D29repeted} gives
\begin{equation} 
\begin{aligned} f(r,1)-f(r_m,1)&<(r-r_m)\frac{h(r,1)}{1-r}\leq(r-r_m)\frac{h(r_s,1)}{1-r_s}\\ &=(r-r_m)\partial_x f(r_m,1)\leq f(r,1)-f(r_m,1). 
\end{aligned} 
\end{equation}
This is a contradiction, so the fast and mixed branches cannot coexist.

\textbf{Marginal and mixed branches.}
Suppose that both branches are physical for the same $q,d,\mu$. We now denote by $r_-'$ the solution for $r_-$ in \Eq{eq:app_D_22_repeted} and by $r_-''$ the solution for $r_-$ in \Eq{eq:D29repeted} (we will only care about $r_-'$ in what follows).

We first show that $r_m<r_+<r_s$ (similarly to what is done before). From \Eq{eq:app_D_22_repeted} and the mixed stability condition \Eq{chi**}, we have
\begin{equation} 
\frac{(1-r_+)\partial_x f(r_+,1)}{h(r_+,1)}=1,\qquad \frac{(1-r_s)\partial_x f(r_s,1)}{h(r_s,1)}=\chi^{**}<1. 
\end{equation}
Since this ratio decreases with its argument, we conclude $r_+<r_s$ (this is the same argument as in the case of marginal and fast branch). We now look at $r_m$ and $r_s$. We first show that $r_m<r_+$. Suppose (by contradiction) that $r_m\geq r_+$. Since $(1-x)\partial_x f(x,1)/h(x,1)$ decreases with $x$, for every $x\in[r_m,r_s]$ we have
\begin{equation}
\frac{(1-x)\partial_x f(x,1)}{h(x,1)}\leq\frac{(1-r_+)\partial_x f(r_+,1)}{h(r_+,1)}=1, 
\end{equation}
where the equality to one follows from \Eq{eq:app_D_22_repeted}. Thus $\partial_x f(r_m,1)\leq h(r_m,1)/(1-r_m)$. Moreover, $h(x,1)/(1-x)$ is strictly increasing on $[r_m,r_s]$ (same argument around \Eq{D55} as for the mixed and fast branch). Therefore
\begin{equation} 
\partial_x f(r_m,1)\leq\frac{h(r_m,1)}{1-r_m}<\frac{h(r_s,1)}{1-r_s}=\partial_x f(r_m,1), 
\end{equation}
where the last equality follows from \Eq{eq:D29repeted}. This is a contradiction, so $r_m<r_+$. Thus, all in all $r_m<r_+<r_s$.

We now want to  show that $r_-'\leq r_m$. Suppose (again by contradiction) that $r_-'>r_m$. Since $r_-'<r_+$ by \Eq{eq:app_D_23_repeted} and $r_+<r_s$, we have $r_m<r_-'<r_+<r_s$. The condition $\eta'(x)\leq0$ in \Eq{eq:app_D_23_repeted} implies that $\partial_x f(x,1)$ is nondecreasing on $(r_-',r_+)$ (look at the argument around \Eq{D45}). Using \Eq{eq:app_D_22_repeted} and \Eq{eq:D29repeted}, we obtain
\begin{equation}
\partial_x f(r_-',1)\leq\partial_x f(r_+,1)=\frac{h(r_+,1)}{1-r_+}<\frac{h(r_s,1)}{1-r_s}=\partial_x f(r_m,1), 
\end{equation}
where the strict inequality follows from the increase of $h(x,1)/(1-x)$ on $[r_+,r_s]$.

In the proof for the fast and mixed branches, we showed that $f(x,1)-f(r_m,1)>(x-r_m)\partial_x f(r_m,1)$ for $x\in(r_m,r_s)$. Applying this at $x=r_-'$ and using the preceding inequality gives
\begin{equation} f(r_-',1)-f(r_m,1)>(r_-'-r_m)\partial_x f(r_m,1)>(r_-'-r_m)\partial_x f(r_-',1). \end{equation}
Then, using the equation for $r_-'$ in \Eq{eq:app_D_22_repeted}, we have
\begin{equation} \label{D68}
e^\mu(q-1)^{d-1}+f(r_m,1)=r_-'\partial_x f(r_-',1)-\bigl[f(r_-',1)-f(r_m,1)\bigr]<r_m\partial_x f(r_-',1).
\end{equation}

This relation will be useful in the following part. We now consider the quantities  $\X_t'$ and $y_-'$ over the marginal branch for small values of $t$. In the initial  time window $t\in [0,\Ts]$ the recursion preceding \Eq{eq:app_D70} gives $\X_{t+1}'=Ae^\mu[(q-1)y_-']^{d-1}+Af(\X_t',y_-')$. Dividing by $y_-'$ and using $A(y_-')^{d-2}=1/\partial_x f(r_-',1)$ from \Eq{eq:app_D70}, we obtain
\begin{equation} \frac{\X_{t+1}'}{y_-'}=\frac{e^\mu(q-1)^{d-1}+f(\X_t'/y_-',1)}{\partial_x f(r_-',1)}. \end{equation}
 $f(x,1)$ is nondecreasing. Suppose that at a time $t$  $\X_t'/y_-'\leq r_m$, then  we have at time $t+1$
\begin{equation}
\frac{\X_{t+1}'}{y_-'}\leq\frac{e^\mu(q-1)^{d-1}+f(r_m,1)}{\partial_x f(r_-',1)}<r_m. 
\end{equation}
The initial value $\X_0'/y_-'=e^\mu(q-1)^{d-1}/\partial_x f(r_-',1)$ is also below $r_m$, since $f(r_m,1)\geq0$. This follows precisely from \Eq{D68}. Thus $\X_t'/y_-'$ stays below $r_m$ throughout the initial time window (this was an induction argument). But given that we assumed  that $r_-'>r_m$ we have a contradiction, because  $\X_t'/y_-' \leq r_m < r_-'$, but as $t$ grows we have  $\X_t'/y_-'\to r_-'$. So this is a contradiction and thus the hypothesis  $r_-'>r_m$ must be rejected. Thus $r_-'\leq r_m$.

All in all we have that $r_-'\leq r_m<r_+$. The condition $\eta'(x)\leq0$ in \Eq{eq:app_D_23_repeted}  gives again $\partial_x f(r_m,1)\leq\partial_x f(r_+,1)$ (the gradient is nondecreasing for $(r_-',r_+)$). But $r_+<r_s$ and the increase of $h(x,1)/(1-x)$ on $[r_+,r_s]$ give
\begin{equation} \partial_x f(r_m,1)=\frac{h(r_s,1)}{1-r_s}>\frac{h(r_+,1)}{1-r_+}=\partial_x f(r_+,1), \end{equation}
where the two equalities follow from \Eq{eq:D29repeted} and \Eq{eq:app_D_22_repeted}, respectively. This is a contradiction, so the marginal and mixed branches cannot coexist.

To summarize, we showed that if a certain branch exists and is physical the other two either do not exist (no solution to the equation for $r,r_+\dots$) or the physicality conditions are violated. In any case, the branches are mutually exclusive.

\section{Equivalence of entropy densities, order of \texorpdfstring{$N,H \to \infty$}{N, H → ∞} limits}
\label{app:limits}
We show that the entropy density associated with \Eq{eq:eqmesure}, when $N\to\infty$ is taken first and $\Th\to\infty$ afterward, coincides with that associated with \Eq{eq:microcan} in the thermodynamic limit. We work within the canonical ensemble, for a fixed large graph $G$. The two Gibbs measures of interest are
\begin{equation}\label{eq:mesureDD}
    \mathbb{P}_G({V_{\rm hint}},\{x_i\}_{i\in V_{\rm hint}})=\frac{1}{Z_{G}^{DD}} \indi_{DD}[(G,V_{\rm hint}, \{x_i\}_{i\in V_{\rm hint}})]e^{\mu |V_{\rm hint}|},\end{equation} 
    \begin{equation}\label{eq:mesureTh}
    \mathbb{P}_G({V_{\rm hint}},\{x_i\}_{i\in V_{\rm hint}})=\frac{1}{Z_{G}^{(\Th)}} \indi_{DD}[T(G,V_{\rm hint}, \{x_i\}_{i\in V_{\rm hint}}) \leq \Th]e^{\mu |V_{\rm hint}|}.
    \end{equation}
The first is the canonical version of the measure in \Eq{eq:microcan} (we assume, as commonly done in statistical physics, that these two canonical and microcanonical measures are equivalent), while the second one coincides with the measure in  Eq.~\eqref{eq:eqmesure} and counts the Sudokus that are fully deduced within a time $\Th$. For clarity, we write the completion time as $T(G,V_{\rm hint}, \{x_i\}_{i\in V_{\rm hint}})$. Our goal is to show that the free entropy of \Eq{eq:mesureDD} in the limit $N\to\infty$ is equal to that of \Eq{eq:mesureTh} when $N\to\infty$ is taken first and $\Th\to\infty$ afterward. 
~\\

\textbf{Supplying a well-designed small fraction of hints can, with high probability, allow DD to deduce the full coloring within a fixed time horizon.} We will argue that, for any fixed $\epsilon>0$, there exists a finite time horizon $T_\epsilon$ (independent of $N$) such that, with high probability on a large random $d-$regular graph $G$, any DD-solvable Sudoku $(V_{\rm hint},\vec{x})$, with hint density $\rho=|V_{\rm hint}|/N$, can be made solvable within $T_\epsilon$ by adding a fraction $\epsilon$ of hints. More precisely, we can choose a new hint set $V_{\rm hint}'\supseteq V_{\rm hint}$, with $|V_{\rm hint}'|/N\leq\rho+\epsilon$, such that DD recovers the full coloring within $T_\epsilon$ time steps. 

We are going to argue (informally) why this holds.  We denote the deduction time of node $i$ by $t_i$. Without loss of generality we can number the nodes  based on their coloring time, i.e. $t_1\leq t_2\leq t_3\leq \dots \leq t_N$. We now divide the nodes in blocks based on their coloring times. In particular, we divide the $N$ nodes in $K$ blocks, each with at most $\lceil N/K\rceil$ nodes. We call $B_k$ the set of  nodes in the block $k\in\{1,\dots K\}$, and call $\eta_k=\frac{|B_k|}{N}\sim \frac{1}{K}$ the fraction of nodes belonging to it. Below we will discuss how to select $K$. What allows us to prove the statement are the two following propositions, that hold with high probability in the limit $N\to\infty$.
\begin{enumerate}
\item The nodes in $B_k$ identify a subgraph of the original graph $G$. It follows from  \cite{gishboliner2022discrepancies} that, for any $\delta_1>0$, there exists a sufficiently small $\eta_k>0$ such that, with high probability, the subgraph induced by $B_k$ (containing  $\eta_k N$ nodes), can be made into a forest by removing at most a fraction $\delta_1$ of its nodes. In other words, if $|B_k|\leq\eta_k N$, by removing at most $\delta_1\eta_k N$ nodes from $B_k$, one can turn it into a forest (a collection of trees). Formally speaking, \cite{gishboliner2022discrepancies} shows that one can obtain the forest by removing edges (here we state the claim in terms of nodes, since we can remove one endpoint of each deleted edge).
 \item The connected components of a forest are trees. It has been shown \cite{cheng2021k} that, for any integer $L\geq 1$, one can remove at most a fraction $\delta_2(L)\leq \frac{1}{L+1}$ of the nodes of a forest, so that every connected component of the remaining forest contains at most $L$ nodes. 

\end{enumerate}
We want to show that, by revealing an additional fraction $\epsilon$ of nodes as hints, there exists a time horizon $T_\epsilon$, independent of $N$, within which the new Sudoku can be fully solved by DD.

We first choose $\delta_1$ and $\delta_2$ such that $\delta_1+\delta_2\leq\epsilon$ (to do so   $L$ must be taken sufficiently large). For $K$ sufficiently large, the first proposition holds for every block, and by revealing at most a fraction $\delta_1$ of the nodes in each block as hints, the remaining non-hinted nodes within each block form a forest. Then, by revealing an additional fraction $\delta_2$ of nodes in each block as hints, the connected components of these forests can be made to contain at most $L$ nodes (with $\delta_2\leq \frac{1}{L+1}$).

Notice that $\delta_1$ and $\delta_2$ are fractions of the nodes within each block. Since the blocks partition the entire graph, the total number of additional hints is at most $\sum_{k=1}^K(\delta_1+\delta_2)|B_k|=(\delta_1+\delta_2)N\leq\epsilon N$. We call the modified sudoku with $\epsilon N$ additional hinted nodes $(V_{\rm hint}',\{x_i\}_{i\in V_{\rm hint}'})$.

Moreover, both $K$ and $L$ can be chosen independently of $N$. We now look at the time it takes to fully deduce the Sudoku $\Sp$. We consider the  nodes in $B_1$. They are either hints, and thus their colors are already known, or they are non-hinted nodes. The non-hinted nodes form connected components, each of which is a tree containing at most $L$ nodes. Furthermore, by construction of the blocks according to the original deduction times (i.e. the deduction times relatively to the Sudoku $ (V_{\rm hint}, \{x_i\}_{i\in  V_{\rm hint}})$), the deduction of nodes in $B_1$ does not require any information from non-hinted nodes in $B_k$ with $k\neq 1$.  This is because the nodes in block one are the first to be deduced in the original Sudoku. But then each connected component can be fully deduced in at most $L$ steps, since it contains at most $L$ nodes and the original deduction order remains valid. Thus the nodes in  $B_1$ relatively to Sudoku $\Sp$ are deduced by time $L$. Then the same reasoning applies to the nodes in $B_2$, given that all the nodes in $B_1$ have been deduced (and can thus be considered as hints). So all in all the time it takes to deduce Sudoku $\Sp$ is $T_{\epsilon}\leq LK$, with both $K$ and $L$ being $N$ independent. We are going to call $\Sp$ an $\epsilon-$\textit{accelerated version} of the original Sudoku $\So$ (that will be deduced within a time $T_{\epsilon}$). Thus, the statement can be reformulated as follows. For every $\epsilon>0$, there exists a finite time $T_\epsilon$, independent of $N$, such that, with high probability over the choice of $G$, for any DD-solvable Sudoku $\So$ on $G$, one can construct an $\epsilon-$accelerated Sudoku $\Sp$ that is fully deduced by DD within $T_\epsilon$ time steps.
~\\

\textbf{The free entropies of the two measures coincide in the limit $\Th\to\infty$.}
We use the statement proved before to argue that the two partition functions of \Eq{eq:mesureDD} and \Eq{eq:mesureTh}  have the same limiting free entropy density. 

We define the function $f[\Sp,\So]$ that returns one if and only if $\Sp$ is an  $\epsilon-$accelerated version of $\So$, (ending within an $N$-independent deadline $T_{\epsilon}$) , and otherwise returns zero. We now define $M[\Sp]$ as the number of DD-solvable Sudokus $\So$ for which $\Sp$ is an $\epsilon$-accelerated version, i.e.
\begin{equation}
M[\Sp]=\sum_{\So}\indi_{DD}[\So]f[\Sp,\So].
\end{equation}
Since each $\So$ can be obtained from $\Sp$ by removing at most $\lfloor\epsilon N\rfloor$ hints, we have
\begin{equation}
    M[\Sp]\leq\binom{N+\lfloor\epsilon N\rfloor}{\lfloor\epsilon N\rfloor}.
\end{equation}

The definition of $Z_G^{DD}$ is just 
\begin{equation}
    Z_{G}^{DD}=\sum_{\So} \indi_{DD}[\So] e^{|V_{\rm hint}|\mu}.
\end{equation}
All the following statements hold with high probability in the limit $N\to \infty$ for a uniformly sampled $d-$regular graph. We fix an arbitrary $\epsilon$  and consider the associated time $T_{\epsilon}$ by which $\epsilon-$accelerated Sudokus end (which we know to exist from the previous statement). We then have
\begin{equation}
\begin{aligned}
     Z_{G}^{DD}& \leq \sum_{\So} \indi_{DD}[\So] e^{|V_{\rm hint}|\mu} \sum_{\Sp} f[\Sp,\So]\\
     &\leq \sum_{\substack{\Sp \\ \Tsp}\leq T_{\epsilon}} e^{\mu |V_{\rm hint}'|+\epsilon N\max(0,-\mu)} M[\Sp]\\ &\leq  \sum_{\substack{\Sp \\ \Tsp}\leq T_{\epsilon}} e^{\mu |V_{\rm hint}'|+\epsilon N\max(0,-\mu)} \binom{N+\lfloor \epsilon N \rfloor}{\lfloor \epsilon N \rfloor}= Z_{G}^{(T_{\epsilon})}e^{\epsilon N\max(0,-\mu)}\binom{N+\lfloor \epsilon N \rfloor}{\lfloor \epsilon N \rfloor}. 
\end{aligned}
\end{equation}
Thus, defining the two free entropies  $\phi^{DD}= \frac{1}{N}\log Z_{G}^{DD}$ and $\phi^{(T_{\epsilon})}= \frac{1}{N}\log Z_{G}^{(T_{\epsilon})}$  we have that 
\begin{equation}
  \phi^{DD} \leq \phi^{(T_{\epsilon})}+g(\epsilon)+O\left(\frac{\log N}{N}\right)
\end{equation}
where $g(\epsilon)=\epsilon\max(0,-\mu)+(1+\epsilon)\log(1+\epsilon)-\epsilon\log\epsilon$. And thus explicitly in the  limit $N\to \infty$ (note that all the previous inequalities already tacitly assumed $N\gg1$ in order to apply the high probability statement)
\begin{equation}
      \lim_{N\to\infty }\phi^{DD} \leq \lim_{N\to\infty }\phi^{(T_{\epsilon})}+g(\epsilon).
\end{equation}

Note that here $T_\epsilon$ is still fixed.

For a $\Th\geq T_{\epsilon}$ we  have $\lim_{N\to \infty}\phi^{(\Th)}\geq \lim_{N\to\infty}\phi^{(T_{\epsilon})}$. Furthermore, for any fixed $\Th$ $\lim_{N\to\infty }\phi^{DD}\geq \lim_{N\to\infty} \phi^{(\Th)}$. Thus it holds that
\begin{equation}
    \lim_{N\to\infty} \phi^{(\Th)} \leq \lim_{N\to\infty }\phi^{DD} \leq \lim_{N\to\infty }\phi^{(T_{\epsilon})}+g(\epsilon)\leq \lim_{N\to \infty}\phi^{(\Th)}+g(\epsilon), \quad \forall \Th\geq T_{\epsilon} .
\end{equation}
We can now take the limit $\Th\to\infty$ first, and then the limit $\epsilon\to 0$ (we expect $T_\epsilon\to\infty$ to diverge as $\epsilon\to0$). In this way we have 
\begin{equation}\label{E10}
   \lim_{\Th\to \infty} \lim_{N\to\infty} \phi^{(\Th)} \leq \lim_{N\to\infty }\phi^{DD} \leq  \lim_{\Th\to \infty}\lim_{N\to \infty}\phi^{(\Th)}+g(\epsilon), \quad \forall \epsilon> 0 \implies  \lim_{\Th\to \infty} \lim_{N\to\infty} \phi^{(\Th)}=\lim_{N\to\infty }\phi^{DD}.
\end{equation}
Thus the free entropy for the two measures coincides.

\textbf{Hint density and Entropy.}
What we want to show is that the average hint densities, obtained as derivatives with respect to $\mu$ of the free entropies corresponding to the two Gibbs measures in \Eq{eq:mesureDD} and \Eq{eq:mesureTh}, coincide when $N\to\infty$ is taken first, followed by $\Th\to\infty$.
In other words, we want to show that
\begin{equation}\label{eq:common_hint_density}
\rho=\lim_{N\to\infty}\frac1N\partial_{\mu}\log Z_{G}^{DD}=\lim_{\Th\to\infty}\lim_{N\to\infty}\frac1N\partial_{\mu}\log Z_{G}^{(\Th)}.
\end{equation}
Away from the transition, we assume that the limiting free entropy is differentiable in $\mu$. The equality of the hint densities then follows from \Eq{E10} and convexity. Assuming equivalence of the canonical measure in \Eq{eq:mesureDD} and the microcanonical measure in \Eq{eq:microcan}, we can write
\begin{align}
 \sum_{\So}\indi_{\rm DD}[\So]\indi[|V_{\rm hint}|=N\rho]
 &= \exp\!\big[Ns(\rho)+o(N)\big],\\
 s(\rho)
 &= \lim_{\Th\to\infty}\lim_{N\to\infty}\phi^{(\Th)}-\mu\rho.
\end{align}
Here $\mu$ is chosen to give the hint density $\rho$ in \Eq{eq:common_hint_density}.

\section{A static formulation of the fast branch. Insights from Warning Propagation}\label{app:WP_fast_branch}
The fast branch also admits an interesting alternative interpretation in terms of a static quantity. We introduce below an ensemble of forced Warning Propagation (WP) fixed points and identify a homogeneous, color-symmetric
RS ansatz whose cavity equations and free entropy coincide
with those of the fast branch derived in Appendix~\ref{T_infty}. We then discuss the limits of this analysis and how it relates to the fast-branch accessibility conditions.

\textbf{Warnings and fully forced fixed points.} Fix a graph and a proper coloring $\vec{x}$ and introduce binary hint variables $\sigma_i=\indi[i\in V_{\rm hint}]$. For each directed edge, let $u_{i\to j}\in \{0,1\}$ be the \textit{warning} that indicates whether $i$ is forced ($u^{i\to j}=1$) or not ($u^{i\to j}=0$) to its color $x_i$ by its hints or by warnings from neighbors other than $j$. The color carried by a nonzero warning is specified by $x_i$.

Define the \textit{coverage}
\begin{equation}
\label{eq:wp_coverage}
D_i(S) = \prod_{\substack{c=1\\ c\neq x_i}}^q
\left[
1-\prod_{k\in  S}
\left(1-u_{k\to i}\delta_{x_k, c}\right)
\right],
\end{equation}
where $S\subseteq \partial i$ is a subset of the neighbors of $i$. For $S=\partial i$,
$D_i(S)=1$ only when the nonzero incoming warnings from $\partial i$ display all $q-1$ colors different from $x_i$. The warnings satisfy the following equations, which are called the WP equations
\begin{equation}
\label{eq:wp_update}
u_{i\to j}
=
\sigma_i+(1-\sigma_i)D_i(\partial i \setminus j).
\end{equation}

The color of a vertex is forced if
\begin{equation}
\label{eq:wp_full_forcing}
F_i \equiv \sigma_i+(1-\sigma_i)D_i(\partial i)=1.
\end{equation}
$F_i \in \{0,1\}$ is $1$ if its color is forced, and $0$ otherwise.
Note that $F_i=1$ does not require $u_{i\to j}=1$ for every neighbor: forcing the color of $i$ might require the warning from $j$.

We consider the partition function
\begin{equation}
Z_{\rm WP}
=
\sum_{\vec x, \vec \sigma, \vec u}
\mathcal{C}(\vec x)
\prod_i e^{\mu \sigma_i}
\underbrace{
F_i
\prod_{j\in\partial i}
\indi\!\left[
u_{i\to j}
=
\sigma_i+(1-\sigma_i)D_i(\partial i\setminus j)
\right]}_{\equiv \mathcal{B}_i}.
\end{equation}
$\mathcal{C}(\vec x)$ is the indicator function checking if $\vec x$ is a proper coloring, and we denote by $\vec u$ a set of directed warnings. We name the constraint of the forced WP fixed point  $\mathcal{B}_i$ for simplicity. This partition function counts colorings, hints and forced WP fixed points, with a weight $e^{\mu}$ for each hint. In particular, it does not select a fixed point by specifying an initialization, so their existence does not ensure that DD recovers the full coloring from the hints.

\textbf{The static cavity equations.} We again use the edge-dual representation to obtain the cavity equations
\begin{equation}
\label{eq:wp_bp}
\begin{aligned}
\tilde \psi^{i\to j}(x_i,x_j;u_{i\to j},u_{j\to i})
={}
\frac{\indi[x_i\neq x_j]}{Z^{i\to j}}
\sum_{\sigma_i=0}^1 e^{\mu\sigma_i}
\sum_{\substack{
\{x_k,u_{i\to k},u_{k\to i}\}_{k\in\partial i\setminus j}\\
x_k\neq x_i}}
\mathcal B_i
\prod_{k\in\partial i\setminus j}
\tilde \psi^{k\to i}
(x_k,x_i;u_{k\to i},u_{i\to k}),
\end{aligned}
\end{equation}
where $\mathcal B_i$ is evaluated with the specified edge variables
$u_{i\to j}, u_{j\to i}$. We note that the cavity message must retain the warnings in both directions. We seek a homogeneous, color-symmetric solution. The messages are again taken uniform, so that we consider the averages over the ensemble of random-regular graphs. Thus, we only need to consider one message $\psi(u_{i\to j}, u_{j\to i})=\tilde \psi^{i\to j}(x_i, x_j; u_{i\to j}, u_{j\to i})\,\, \forall x_i\neq x_j$. We consider the following form for the messages:
\begin{equation}
\label{eq:wp_rs_message}
\psi(a,b)=
\begin{cases}
0, & \text{if } a=0,\ b=0,\\
y-x, & \text{if } a=0,\ b=1,\\
x, & \text{if } a=1
\end{cases}
\qquad 0\leq x\leq y.
\end{equation}
Indeed, the $a=b=0$ entry follows from the forcing: if $i$ is not forced without $j$, and $j$ sends no warning to $i$, then $F_i=0$. We show below that this two-parameter form is preserved by the BP update~\eqref{eq:wp_bp}.

First set $u_{i\to j}=1$. If $\sigma_i=1$, all outgoing
warnings $u_{i\to k}$ equal one by Eq.~\eqref{eq:wp_update}.
The contribution to the BP update is therefore proportional to
\begin{equation}
e^\mu
\sum_{\substack{\{x_k\neq x_i\}_{k\in\partial i\setminus j}\\
                \{u_{k\to i}\}_{k\in\partial i\setminus j}}}
\prod_{k\in\partial i\setminus j}
\tilde \psi^{k\to i}(x_k,x_i;u_{k\to i},1).
\end{equation}
Since the hint imposes no further constraint on the incoming
warnings, the sums factorize over neighbors. Using
Eq.~\eqref{eq:wp_rs_message}, this becomes
\begin{equation}
e^\mu
\prod_{k\in\partial i\setminus j}
\left[
\sum_{x_k\neq x_i}\sum_{u_{k\to i}=0}^1
\tilde\psi^{k\to i}(x_k,x_i;u_{k\to i},1)
\right]
=
e^\mu\bigl[(q-1)((y-x)+x)\bigr]^{d-1}
=
e^\mu[(q-1)y]^{d-1}.
\end{equation}
If $\sigma_i=0$, then the neighbors $k\in \partial i \setminus j$ must display all $q-1$ other colors through non-zero warnings. Indeed, $u_{i\to j}=1$ means that $i$ is forced without $j$. By the same inclusion-exclusion calculation as in Eq.~\eqref{eq:th_derivation}, this contribution is $f(x,y)$ with $f$ defined in Eq.~\eqref{eq:def_f}. Neither contribution depends on $u_{j\rightarrow i}$, and we obtain
\begin{equation}
\label{eq:wp_x_update}
x
=
A\left\{
e^\mu[(q-1)y]^{d-1}+f(x,y)
\right\}.
\end{equation}
$A=\frac{1}{Z^{i\to j}}$, and this quantity is the same for each neighboring nodes $i,j$ in the homogeneous case.

Now set $u_{i\to j}=0$. In that case, $i$ cannot be a hint so we only consider the case $\sigma_i=0$. To have a non-zero contribution according to \eqref{eq:wp_rs_message}, $u_{j\to i}=1$. In that case, the other neighbors $k$s must display $q-2$ colors (all colors except the color of $i$ and $j$). We note that no neighbor $k\in\partial i\setminus j$ can send a nonzero
warning carrying color $x_j$: otherwise the remaining neighbors
would already force $i$, contradicting $u_{i\to j}=0$.
Neighbors of color $x_j$ with $u_{k\to i}=0$ remain allowed. This contribution was also computed previously by inclusion-exclusion:
\begin{equation}
\label{eq:wp_y_update}
y-x=Ah(x,y),
\end{equation}
where we recall that $h(x,y)=g(x,y)-f(x,y)$ and $g(x,y)$ is defined in Eq.~\eqref{eq:B_t_g}. Therefore, the proposed structure of the messages \eqref{eq:wp_rs_message} is preserved under the BP update \eqref{eq:wp_bp}. 

Equations~\eqref{eq:wp_x_update} and \eqref{eq:wp_y_update} are precisely Eq.~\eqref{eq:app_D_49}. In particular, defining $r=x/y$ and using homogeneity we obtain
\begin{equation}
\label{eq:wp_r_equation}
\frac{r}{1-r}
=
\frac{e^\mu(q-1)^{d-1}+f(r,1)}{h(r,1)},
\end{equation}
where we used $h(x,y)=h(x/y,1)y^{d-1}$, $f(x,y)=f(x/y,1)y^{d-1}$. This coincides with Eq.~\eqref{eq:app_D50}. In summary, if the incoming messages satisfy $\psi(0,0)=0$ and $\psi(1,0)=\psi(1,1)$, the outgoing message satisfies the same relations. The two-parameter family \eqref{eq:wp_rs_message} is therefore closed under the BP
update~\eqref{eq:wp_bp}. Within this family, the obtained fixed-point equations coincide with the fast-branch equations. These fixed points are also the ones obtained numerically when iterating belief propagation with randomly initialized messages without imposing the structure of the messages~\eqref{eq:wp_rs_message}.

\textbf{Free entropy and observables.}
The fixed-point correspondence alone does not imply that the obtained free entropy and observables are the same. We show that these quantities also match those obtained from the fast branch.

The quenched free entropy density
$\Phi_{\rm WP}=\mathbb E_G[\ln Z_{\rm WP}]/N$
is again obtained within the RS approximation
from the node and edge contributions.
The edge contribution is
\begin{equation}
\label{eq:wp_edge_partition}
\begin{aligned}
Z_{\rm var}
=
q(q-1)\sum_{a,b=0}^1
\psi(a,b)\psi(b,a)
=
q(q-1)\left[x^2+2x(y-x)\right]
=
q(q-1)(2xy-x^2).
\end{aligned}
\end{equation}
For the node contribution, a hint gives
$e^\mu[(q-1)y]^d$. A nonhint requires all $q-1$ other colors among
its nonzero incoming warnings, giving $W(x,y)$, where $W$ is defined
in Eq.~\eqref{eq:def_W}. Consequently,
\begin{equation}
\label{eq:wp_node_partition}
Z_{\rm fac}
=
\sum_{x_i=1}^q\sum_{\sigma_i=0}^1 e^{\mu\sigma_i}
\sum_{\substack{
\{x_k,a_k,b_k\}_{k\in\partial i}\\
x_k\neq x_i,\;a_k,b_k\in\{0,1\}}}
\mathcal B_i
\prod_{k\in\partial i}
\tilde \psi^{k\to i}(x_k,x_i;b_k,a_k)
=
q\left[e^\mu(q-1)^dy^d+W(x,y)\right],
\end{equation}
where $a_k=u_{i\to k}$, $b_k=u_{k\to i}$, and
$\mathcal B_i$ is evaluated with these incident warnings.
These are the same node and edge contributions as on the fast branch. Then,
\begin{equation}
\label{eq:wp_free_entropy}
\begin{aligned}
\Phi_{\rm WP}(\mu)
=
\ln Z_{\rm fac}-\frac d2\ln Z_{\rm var}
=
\ln\!\left[
q\left(e^\mu(q-1)^d+W(r,1)\right)
\right]
-\frac d2
\ln\!\left[q(q-1)(2r-r^2)\right].
\end{aligned}
\end{equation}
Thus the static RS solution reproduces the fast-branch free entropy,
and therefore its hint density and entropy through
Eq.~\eqref{eq:app_system_end}.

\textbf{Self-consistency and reconstruction from the hints.} The fixed-point constraints do not specify how the warnings are initialized. To describe reconstruction by direct deduction, initialize $u_{i\to j}=\sigma_i$ and update with the right-hand side of Eq.~\eqref{eq:wp_update}. The update is monotone and converges to a fixed point. However, an arbitrary fixed point of Eq.~\eqref{eq:wp_update} can differ from the fixed point obtained by the hint initialization. The warnings can be supported self-consistently without all of the support being generated by the hints. The static fast-branch solution describes fast reconstruction only if it is accessible from the hint boundary condition and stable along the direction from which the trajectory approaches it (see Appendix~\ref{T_infty}, in particular Eq.~\eqref{eq:D_55_app}). The static equations can still admit a solution when either condition fails.

To detect when the WP equations can admit other fixed points besides the one reached from the hints, we introduce a second set of warnings $\widetilde u_{i\to j}$ on the same coloring $\vec x$ and hints $\vec\sigma$. We call this \textit{the probe}. The reference  satisfies the local constraint $\mathcal B_i$, including the forcing, while the probe satisfies the WP update without the forcing constraint \eqref{eq:wp_full_forcing}. Writing $\mathcal U_i=\{u_{i\to k},u_{k\to i}\}_{k\in\partial i}$ and defining $\widetilde{\mathcal U}_i$ analogously, the joint cavity update is
\begin{equation}
\label{eq:wp_probe_update}
\begin{aligned}
&\psi^{i\to j}(x_i,x_j;
  u_{i\to j},u_{j\to i},
  \widetilde u_{i\to j},\widetilde u_{j\to i})
\propto
\indi[x_i\neq x_j]
\sum_{\sigma_i=0}^{1}e^{\mu\sigma_i}
\sum_{\substack{
\{x_k,u_{i\to k},u_{k\to i},
\widetilde u_{i\to k},\widetilde u_{k\to i}\}
_{k\in\partial i\setminus j}\\
x_k\neq x_i}}
\mathcal B_i(\sigma_i,\vec x,\mathcal U_i)
\\
&\qquad \qquad \qquad \times
\prod_{k\in\partial i}
\indi\!\left[
\widetilde u_{i\to k}
=\sigma_i+(1-\sigma_i)
\widetilde D_i(\partial i\setminus k)
\right]
\prod_{k\in\partial i\setminus j}
\psi^{k\to i}(x_k,x_i;
  u_{k\to i},u_{i\to k},
  \widetilde u_{k\to i},\widetilde u_{i\to k}),
\end{aligned}
\end{equation}
where $\widetilde D_i$ is the coverage
\eqref{eq:wp_coverage} evaluated using the probe warnings. We can simplify this equation to a homogeneous color-symmetric recursion as above. We denote the values of
the outgoing warning pairs $(u,\widetilde u)=(0,0),(1,1),(1,0)$
by $Q_{00},Q_{11},Q_{10}$, respectively. We consider two initializations that we call \textit{informed} and \textit{uninformed}. For the informed initialization, we first solve for the \textit{locked solution}, in which the two copies agree ($Q_{10}=0$). We then transfer a fraction $\varepsilon$
of $Q_{11}$ to $Q_{10}$, leaving $Q_{00}$ unchanged, and run further iterations of the fixed-point equations \eqref{eq:wp_probe_update}. This tests whether a small suppression of probe warnings decays. For the uninformed initialization, we instead initialize the unnormalized weights $Q_{00}$ and $Q_{10}$ to $1/q^2$ and $Q_{11}$ to $\varepsilon$. We use $\varepsilon=10^{-6}$. We call the converged probe nontrivial if $Q_{10}>0$. We find the hint densities at which the two probes first become nontrivial as the hint density is lowered. The obtained informed threshold corresponds numerically to the local linear stability along the incoming direction ($\chi^*=1$). The uninformed threshold corresponds to the loss of accessibility from the hints (see Eq.~\eqref{eq:D_55_app}), i.e. we recover the critical hint densities $\rho_{\rm c}$. Thus, the onset of a nontrivial uninformed probe indicates the transition to the deep phase (assuming $s(\rho_c)>0$).

\textbf{Consequence: a greedy algorithm over a fixed point.}
In this part, we consider a modification of the greedy algorithm of section \ref{sec: sampling sudokus on a random graph}. Following the insights of our static analysis for the fast branch, we only impose the existence of a fully-reconstructed fixed point, instead of the reconstruction from the hints. More precisely, during the hint removal procedure, for each trial node, we run WP Eq.~\eqref{eq:wp_update} until convergence, starting from informed warnings $u_{i\to j}=1$ for all $i\to j$, and we check whether all the colors are forced i.e. whether the condition Eq.~\eqref{eq:wp_full_forcing} is verified for all $i$. If it is, then the trial node is hidden; otherwise the hint is kept.

\begin{figure*}[htbp]
\centering
\includegraphics[width=0.95\linewidth]{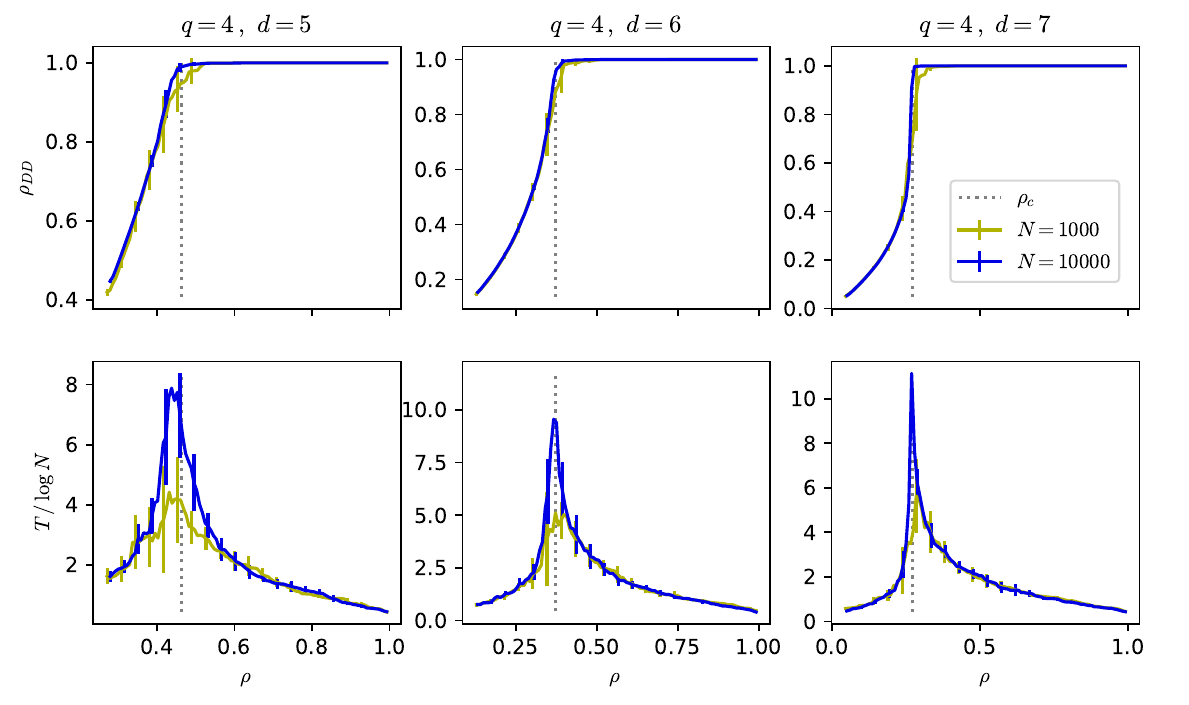}
\caption{\textbf{Greedy algorithm over a fixed-point.} Observables for instances sampled by the greedy procedure that imposes a fully forced WP fixed point. Averaged over graph instances and colorings; shaded bands are the standard error. The vertical dashed line marks the critical density $\rho_c$ predicted in Section~\ref{sec:Analytical results}. \emph{Top row:} $\rho_\mathrm{DD}$, the fraction colored when DD stops, including hints. $\rho_\mathrm{DD}=1$ above $\rho_c$ and $\rho_\mathrm{DD}<1$ below. \emph{Bottom row:} $T/\log N$.}
\label{fig:greedy_on_fixed_point}
\end{figure*}

This modified procedure allows to generate valid Sudokus on the fast branch: even if the trajectory of the DD is not specified, DD converges to the fully colored graph. Out of the fast branch, this no longer holds and DD does not color the whole graph. This is shown on Figure~\ref{fig:greedy_on_fixed_point}. We consider the fraction of nodes colored by DD $\rho_\mathrm{DD}\in[0,1]$ and the time $T$ for DD to converge (not necessarily to a full coloring). As the amount of hints $\rho$ decreases during the greedy procedure, we observe the phase transition from $\rho_\mathrm{DD}=1$ to $\rho_\mathrm{DD}<1$, as well as the divergence of $T$, located at the same position as for the unmodified greedy algorithm of section~\ref{sec: sampling sudokus on a random graph} Figure~\ref{fig:observables}. The transition is continuous for $(q,d)=(4,5)$ and discontinuous for $(q,d)=(4,7)$. This procedure allows to precisely locate the phase transition without a finite-size scaling.

\textbf{Reinforced algorithm from the static cavity equations (r-WP).} In this subsection, we introduce a reinforcement algorithm based on the static cavity equations (Eq.~\eqref{eq:wp_bp}) that searches jointly for a proper coloring and a hint set, and thus produces Sudokus. Similarly to the algorithm defined in Appendix~\ref{app:colorings} used to produce the fall $q-$colorings, it introduces two reinforcement fields such that the messages progressively polarize toward a single configuration: one field $h_i$ acts on the hint variable of each node, and one field $k_{i\to j}$ acts on the pair of warnings carried by each edge, both pointing toward the currently most probable value. We refer to this algorithm as r-WP. 

The static cavity equations above are formalized in a way that makes their equivalence with the fast branch equations straightforward: the color $x_i$, the hint $\sigma_i$ and the warnings $u_{i\to j}$ are separate variables. To describe the r-WP algorithm, it is more convenient to absorb the color into the hint and into the warnings. This is possible because in $\mathcal B_i$, the color $x_k$ and the warning $u_{k\to i}$ of a neighbor only appear through the product $u_{k\to i}\,\delta_{x_k,c}$ in the coverage~\eqref{eq:wp_coverage}. We therefore replace $(x_i,\sigma_i,u_{i\to j})$ by the \emph{colored} variables
\begin{equation}
\label{eq:rwp_change_vars}
s_i\equiv\sigma_i\,x_i,\qquad \chi_{i\to j}\equiv u_{i\to j}\,x_i,\qquad s_i,\ \chi_{i\to j}\in\{0,1,\dots,q\}.
\end{equation}
We proceed in two steps. We first rewrite the WP update in terms of the colored variables $(s_i,\chi_{i\to j})$, and we identify the configurations on which it is valid. We then rewrite the belief propagation equations~\eqref{eq:wp_bp} in these variables, which is the form on which the reinforcement fields act.

Here $s_i=0$ if $i$ is not a hint and $s_i=c>0$ if $i$ is a hint of color $c$, while $\chi_{i\to j}=0$ if $i$ sends no warning to $j$ and $\chi_{i\to j}=c>0$ if $i$ is forced to color $c$ without $j$: a warning carries the color of its sender. The hint and the warnings are recovered as $\sigma_i=\indi[s_i\neq0]$ and $u_{i\to j}=\indi[\chi_{i\to j}\neq0]$, but the color $x_i$ is no longer a variable. We show below that it is determined by $(s_i,\{\chi_{k\to i}\}_{k\in\partial i})$ on the configurations that matter. For a subset $S\subseteq\partial i$, let
\begin{equation}
\label{eq:rwp_free}
\Phi_i(S)=\{1,\dots,q\}\setminus\{\chi_{k\to i}\,:\,k\in S,\ \chi_{k\to i}\neq0\}
\end{equation}
be the set of colors of $i$ not excluded by the warnings from $S$. We call node $i$ \emph{admissible} if
\begin{equation}
\label{eq:rwp_adm}
\mathcal A_i=\indi[s_i\neq 0]\,\indi[s_i\in\Phi_i(\partial i)]+\indi[s_i=0]\,\indi[|\Phi_i(\partial i)|=1]=1,
\end{equation}
that is, the color of a hint is not excluded by any incoming warning, and a non-hint has exactly one color left. On an admissible node, $x_i=s_i$ if $i$ is a hint, and $x_i$ is the only element of $\Phi_i(\partial i)$ otherwise. In both cases $x_i\in\Phi_i(\partial i)$. All the nodes allowed by the static constraint are admissible, and we will only be interested in these.

\emph{The WP update in colored variables.} Multiplying the WP update Eq.~\eqref{eq:wp_update} by $x_i$ and using $u_{k\to i}\,\delta_{x_k,c}=\delta_{\chi_{k\to i},c}$ for $c\ge1$, a hint sends its color $s_i$, while a non-hint sends its color $x_i$ if $\Phi_i(\partial i\setminus j)\subseteq\{x_i\}$ and nothing otherwise. This expression still contains $x_i$, which is not a variable anymore, so we replace it by a function of the colored variables only. On an admissible node $x_i\in\Phi_i(\partial i)\subseteq\Phi_i(\partial i\setminus j)$, hence $\Phi_i(\partial i\setminus j)\subseteq\{x_i\}$ means $\Phi_i(\partial i\setminus j)=\{x_i\}$: $x_i$ is simply the only non-excluded color. We therefore define
\begin{equation}
\label{eq:rwp_map}
\chi_{i\to j}=\mathcal F\big(\{\chi_{k\to i}\}_{k\in\partial i\setminus j};s_i\big)=\begin{cases} s_i & \text{if } |\Phi_i(\partial i\setminus j)|>1,\\[2pt] c^\star & \text{if } \Phi_i(\partial i\setminus j)=\{c^\star\}\ \text{and}\ s_i\in\{0,c^\star\},\\[2pt] 0 & \text{otherwise.}\end{cases}
\end{equation}
The first line is a node that is not forced without $j$: it passes its hint (nothing if it is not a hint). The second line is a node forced without $j$ to the only non-excluded color $c^\star$. The third line covers inputs that cannot occur on an admissible node (all colors excluded, or a hint whose color is excluded): since $\Phi_i(\partial i)\subseteq\Phi_i(\partial i\setminus j)$, they imply $\mathcal A_i=0$. Note that Eq.~\eqref{eq:rwp_map} is \emph{not} the WP update multiplied by $x_i$ on all configurations: it coincides with it only on admissible nodes. Outside them the value returned (here $0$) is arbitrary and plays no role, because the constraint below sets the weight of non-admissible nodes to zero.

\emph{Local constraint.} In the colored variables, the local constraint of Eq.~\eqref{eq:wp_bp} becomes
\begin{equation}
\label{eq:rwp_B}
\mathcal B_i=\mathcal A_i\prod_{k\in\partial i}\indi\!\Big[\chi_{i\to k}=\mathcal F\big(\{\chi_{l\to i}\}_{l\in\partial i\setminus k};s_i\big)\Big].
\end{equation}
The factor $\mathcal A_i$ imposes that $i$ is admissible, and each factor of the product is the WP update for the arc $i\to k$, which is valid because $\mathcal A_i=1$. Eq.~\eqref{eq:rwp_B} is therefore a rewriting of the constraint in Eq.~\eqref{eq:wp_bp} in which the color $x_i$ is carried by $(s_i,\{\chi_{k\to i}\})$, and the change of variables Eq.~\eqref{eq:rwp_change_vars} is one-to-one on the configurations with $\mathcal B_i\neq0$.

The coloring constraint $x_k\neq x_i$ need not be imposed separately. Suppose that two neighbors $i,k$ had the same color $c$, which is then the only color left at $i$ and at $k$ if they are not hints. If $k$ is forced without $i$ or is a hint, it sends the warning $\chi_{k\to i}=c$ by Eq.~\eqref{eq:rwp_map}, which excludes $c$ at $i$. Otherwise $i$ is forced without $k$, and sends $\chi_{i\to k}=c$, which excludes $c$ at $k$. Both are contradictions with $\mathcal A_i=\mathcal A_k=1$. Hence the two endpoints of every edge have different colors. The partition function is
\begin{equation}
\label{eq:rwp_Z}
Z_{\rm WP}=\sum_{\vec s,\vec\chi}\ \prod_i e^{\mu\,\indi[s_i\neq0]}\,\mathcal B_i .
\end{equation}

\emph{Cavity equations in the new variables.} In the new variables, the only quantities shared by $i$ and $j$ are the two colored warnings on the edge, so the message $\tilde\psi^{i\to j}$ of Eq.~\eqref{eq:wp_bp} is a function of $\chi_{i\to j}$ and $\chi_{j\to i}$ only. We denote it $Q^{i\to j}(\chi_{i\to j},\chi_{j\to i})$, which can be seen as a $(q+1)\times(q+1)$ matrix for each directed edge. Eq.~\eqref{eq:wp_bp} with reinforcement fields then reads
\begin{equation}
\label{eq:rwp_bp}
\begin{split}
Q^{i\to j}(\chi_{i\to j},\chi_{j\to i})=\frac{1}{Z^{i\to j}}\sum_{s_i,\,\{\chi_{k\to i},\chi_{i\to k}\}_{k\in\partial i\setminus j}}&e^{\mu\,\indi[s_i\neq0]+h_i(s_i)}\,\mathcal B_i\\
&\times\prod_{k\in\partial i\setminus j}Q^{k\to i}(\chi_{k\to i},\chi_{i\to k})\,e^{k_{k\to i}(\chi_{k\to i},\chi_{i\to k})}.
\end{split}
\end{equation}
The fields $h_i$ and $k_{i\to j}$ are the reinforcement fields that we define below. Without them, we recover Eq.~\eqref{eq:wp_bp}. 

\emph{Damping.} The messages are updated as $\log Q^{i\to j}\leftarrow\alpha\log Q^{i\to j}_{\rm new}+(1-\alpha)\log Q^{i\to j}_{\rm old}$, with $0<\alpha\le1$ ($\alpha=1$: no damping).

\emph{Marginals.} The configuration is read from the node and edge marginals, computed without the fields. They are the discrete analogues of the node and edge terms $Z_{\rm fac}$ and $Z_{\rm var}$ of Eqs.~\eqref{eq:wp_node_partition} and~\eqref{eq:wp_edge_partition}:
\begin{align}
\label{eq:rwp_marg_node}
m_i(s)&\propto e^{\mu\,\indi[s\neq0]}\sum_{\{\chi_{k\to i},\chi_{i\to k}\}_{k\in\partial i}}\mathcal B_i\Big|_{s_i=s}\prod_{k\in\partial i}Q^{k\to i}(\chi_{k\to i},\chi_{i\to k}),\\
\label{eq:rwp_marg_edge}
m_{ij}(\chi_{i\to j},\chi_{j\to i})&\propto Q^{i\to j}(\chi_{i\to j},\chi_{j\to i})\,Q^{j\to i}(\chi_{j\to i},\chi_{i\to j}),\end{align}
for $s=0,\dots,q$, each normalized to one. We denote by $\hat s_i=\arg\max_s m_i(s)$ the most probable hint of node $i$, and by $(\hat\chi_{i\to j},\hat\chi_{j\to i})=\arg\max m_{ij}$ the most probable warnings on edge $(ij)$.

\emph{Reinforcement.} As in any reinforcement scheme, the fields in Eq.~\eqref{eq:rwp_bp} are what allows the marginals to peak on a single value as the iterations progress. Indeed, without them ($b_{\rm hint}=b_\chi=0$) the marginals stay soft and cannot be used to read a configuration. The fields point towards the most probable configurations:
\begin{equation}
\label{eq:rwp_fields}
h_i(s)=b_{\rm hint}\,\indi[s=\hat s_i],\qquad k_{i\to j}(\chi_{i\to j},\chi_{j\to i})=b_\chi\,\indi\big[(\chi_{i\to j},\chi_{j\to i})=(\hat\chi_{i\to j},\hat\chi_{j\to i})\big].\end{equation}
Each field is refreshed independently, node by node and edge by edge, at iteration $t$ with probability
\begin{equation}
\label{eq:rwp_refresh}
\pi_t=1-(1+t)^{-\gamma},
\end{equation}
and the new field replaces the previous one instead of adding to it. The refresh rate thus increases with $t$, and the messages progressively polarize. The hyperparameters are $(\mu,b_{\rm hint},b_\chi,\gamma,\alpha)$.

\emph{From messages to hints: stopping rule, deduction and repair.}  At each iteration, the most probable values $\hat s_i$ of the node marginals (Eq.~\eqref{eq:rwp_marg_node}) define the hints, and the most probable warnings $\hat\chi_{i\to j}$ of the edge marginals (Eq.~\eqref{eq:rwp_marg_edge}) are used only to decide when to look for a solution. We measure the fraction of arcs $i\to j$ for which $(\hat s,\hat\chi)$ violates the WP map, namely
\begin{equation}
\label{eq:rwp_stop}
\hat\chi_{i\to j}\neq\mathcal F\big(\{\hat\chi_{k\to i}\}_{k\in\partial i\setminus j};\hat s_i\big)
\end{equation}
and as soon as it falls below a threshold $\epsilon_{\rm WP}$, we test whether the current hints form a valid solution. This criterion is weaker than the static constraints (it does not require the messages to converge, nor the first factor of $\mathcal B_i$), so it does not guarantee a proper coloring by itself. We therefore check directly that the hints $\{(i,\hat s_i):\hat s_i\neq0\}$ are proper, that DD started from them reaches no contradiction, and that DD either colors the whole graph or leaves a small fraction of uncolored nodes at most $\epsilon_{\rm unc}$, which a repair step then completes. The repair is greedy: among the DD-uncolored nodes and their allowed colors, we add as a hint the pair $(i,c)$ whose DD propagation colors the largest number of nodes, and we repeat until all nodes are colored (backtracking on a contradiction). Nodes colored by DD are not hints, while the nodes chosen by the repair are. The first iteration that passes these tests stops the algorithm, and DD reconstructs the proper coloring from the final hints. If no valid solution is found within $t_{\max}$ iterations, we restart r-WP on the same graph with another random seed. The hyperparameters of this step are $\epsilon_{\rm WP}$, $\epsilon_{\rm unc}$ and $t_{\max}$.

\begin{figure*}[htbp]
\centering
\includegraphics[width=\linewidth]{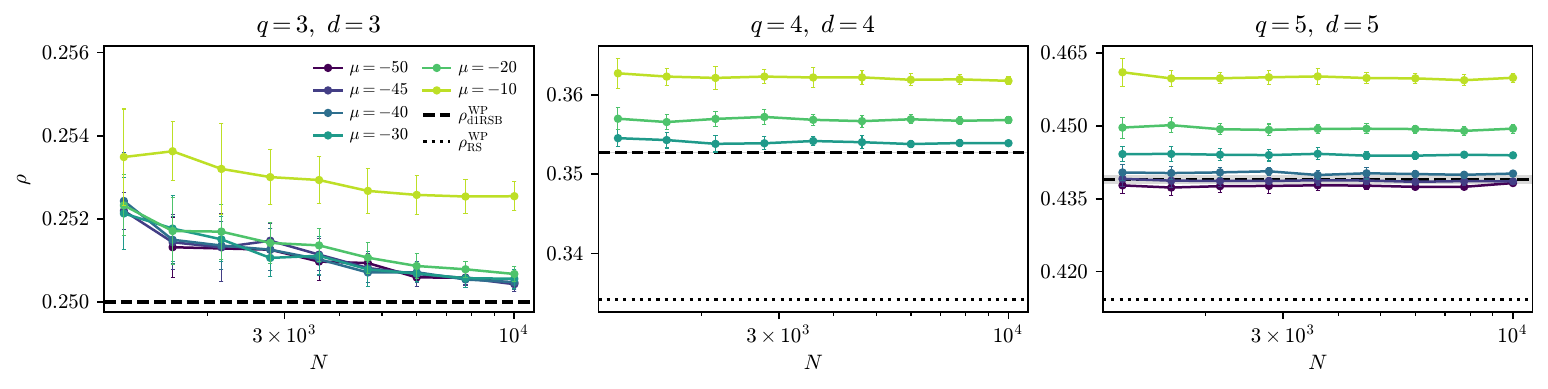}
\caption{\textbf{Minimal hint density found by r-WP} Hint densities obtained with the r-WP algorithm for increasing $N$, different $\mu$ and for $q=d=3,4,5$. Each point is an average over $n=20$ instances, and error bars represent the standard deviation over instances. The dotted line marks the RS minimum $\rho^{\mathrm{WP}}_{\mathrm{RS}}$ and the dashed line marks the WP d1RSB threshold (Table~\ref{tab:wp_d1rsb_thresholds}). For the fast-branch cases shown, the WP and $H\to\infty$ RS calculations give the same $\rho_{\mathrm{min}}$ (Table~\ref{tab:rwp_vs_greedy}). The errors on $\rho^{\mathrm{WP}}_{\mathrm{d1RSB}}$ and $\rho^{\mathrm{WP}}_{\mathrm{RS}}$ are smaller than the linewidths except for $q=d=5$ where the error is shown as a grey shaded band.
}
\label{fig:r-WP}
\end{figure*}

\textbf{Obtaining Sudokus with r-WP} We saw above that the static cavity equations \eqref{eq:wp_bp} correspond to the fast branch equations. For $q=d$, the fast branch equations stay physical for all $\rho$ with positive entropy, making the r-WP algorithm a good choice to sample Sudokus with $\rho$ close to $\rho_{\mathrm{min}}$. For $q=d=3,4,5$, we run the r-WP algorithm on random $d-$regular graphs of different sizes and for different $\mu$. We show the results in Figure~\ref{fig:r-WP}. For all the tested $(q,d)$ values, we seem to converge to $\rho= \rho^{\mathrm{WP}}_{\mathrm{d1RSB}}$ as $\mu$ decreases and $N$ increases. This hint density corresponds to the d1RSB transition threshold (see in Appendix~\ref{app:rsb_all} for more details). This is not unexpected, since the d1RSB transition may be accompanied by \textit{freezing}, which is conjectured to make solutions hard to find algorithmically \cite{zdeborova2007phase,zdeborova2008constraint,gamarnik2022disordered}. For $q=d=5$, r-WP reaches hint densities slightly below the estimated d1RSB threshold, although the two values remain close. This small difference may be due to finite-size effects, or freezing may not occur at the d1RSB threshold in this case.

Note that r-WP reaches much lower hint densities than the greedy design procedure: for $N=10^4$ and $q=d=3,4,5$, the minimal hint densities obtained with r-WP are far below those of greedily designed Sudokus (Table~\ref{tab:rwp_vs_greedy}). For smaller $\mu$ than the ones reported, reaching the stopping rule~\eqref{eq:rwp_stop} requires too many iterations, for a gain in $\rho$ that becomes negligible. 

\begin{table}[htbp]
\centering
\begin{tabular}{ccccccc}
\hline
$q$ & $d$ & $\mu$ & $\rho$ (r-WP) & $\rho$ (greedy) & $\rho_{\mathrm{min}}$ & $\rho_{\mathrm{d1RSB}}^{\mathrm{WP}}$\\
\hline
3 & 3 & $-50$ & $0.2504(2)$ & $0.311(2)$ & $1/4$ & $1/4$ \\
4 & 4 & $-40$ & $0.3536(5)$ & $0.657(3)$ & $0.3342$ & $0.35272(3)$ \\
5 & 5 & $-50$ & $0.4382(5)$ & $0.810(3)$ & $0.4142$ & $0.439(1)$ \\
\hline
\end{tabular}
\caption{\textbf{Minimal hint densities of r-WP and of the greedy design procedure} for $N=10^4$. For r-WP, we report the smallest hint density found and the corresponding $\mu$. The number in parentheses is the error on the last digit. We also report the WP d1RSB thresholds, the minimal RS hint density and the smallest hint density reached by the greedy procedure. Note that for $q=d=4,5$, the greedy procedure is done on random colorings (see Appendix~\ref{app:colorings}).}
\label{tab:rwp_vs_greedy}
\end{table}

For $q<d$ and $\rho<\rho_{\rm c}$, we find that r-WP performs poorly: the hints it returns leave a large fraction of the graph uncolored by DD, and the repair step contributes a large part of the final hint density. This is consistent with the greedy algorithm over a fixed point (Figure~\ref{fig:greedy_on_fixed_point}), where imposing a consistent fixed point no longer guarantees that DD colors the whole graph below $\rho_{\rm c}$. A similar reinforcement algorithm can be built from Eq.~\eqref{eq:BP}. Since finding the minimal $\rho$ is not the goal of this paper, we leave this question open; the results of r-WP suggest that such an algorithm could go well below the greedy procedure, and reach at least the d1RSB threshold.

\section{Replica-symmetry-breaking analysis}\label{app:rsb_all}

This appendix explores the possible failures of the replica symmetric assumption used throughout the paper. As the results presented in this section are secondary to the main message of this paper, we leave the description brief and refer the interested reader to e.g. \cite{mezard_bethe_2001, mezard_cavity_2002, mezard2009information}.

\subsection{Existence and 1-step replica symmetry breaking analysis of fall colorings}\label{app:additional_results_RSB_coloring}
We start by presenting the replica-symmetry-breaking (RSB) analysis of the fall $q-$coloring problem. We do this for two reasons. Firstly, this simpler problem allows us to introduce the RSB equations, which have essentially the same form for the finite-$\Th$ Sudoku problem and for the static WP formulation. Secondly, the analysis helps explain why our algorithm fails to find fall $q-$colorings for some values of $q$ and $d$ (see Table~\ref{tab:critical_rho}). For these values, we use ordinary random colorings.

The replica-symmetric (RS) cavity equations for the measure in \Eq{eq:measure_fall_colorings} are obtained by setting $h_i=1$ in \Eq{eq:BP_reinf_fall_coloring}. On a $d-$regular graph, color symmetry gives a fixed point with $\chi^{i\to j}(x_i,x_j)=1/[q(q-1)]$ for $x_i\neq x_j$ and zero weight for $x_i=x_j$. Evaluating the Bethe entropy density at this fixed point gives the RS prediction for the entropy density of fall $q-$colorings,
\begin{equation}
s_{\rm RS}^{\rm fall}=\log\!\big(q\,R_{d,q}\big)-\frac d2\log\!\big[q(q-1)\big],
\qquad
R_{d,q}=\sum_{c=0}^{q-1}(-1)^c\binom{q-1}{c}(q-1-c)^d .
\label{eq:s_RS_fall}
\end{equation}
Here $R_{d,q}$ counts the assignments of colors to the $d$ neighbors of a vertex in which each of the $q-1$ other colors appears at least once. A negative $s_{\rm RS}$ predicts that typical graphs have no fall $q-$colorings. A positive value leaves the question of existence open, and the solutions can be clustered. We investigate this possibility using the one-step RSB analysis below.

Before beginning, we write the right-hand side of Eq.~\eqref{eq:BP_reinf_fall_coloring} with $h_i=1$ using the following compact notation (which we will keep also when exploring RSB in the other cases).
\begin{equation}\label{eq:G2}
    \chi^{i\to j}=\mathcal F(\{\chi^{k\to i}\}_{k\in\partial i\setminus j})\equiv  \frac{1}{Z^{i\to j}}\tilde {\mathcal F}(\{\chi^{k\to i}\}_{k\in\partial i\setminus j}).
\end{equation}
In particular, in this case,  $\tilde {\mathcal F}$ is given by
\begin{equation}\label{eq:G3}
\begin{aligned}
    \tilde {\mathcal F}(\{\chi^{k\to i}\}_{k\in\partial i\setminus j})(x_i,x_j) &= {\indi[x_i\neq x_j]}
\sum_{\{x_k\}_{k\in\partial i\setminus j}}
A_i\big(x_i,\{x_k\}_{k\in\partial i\setminus j}\cup\{x_j\}\big)
\prod_{k\in\partial i\setminus j}\chi^{k\to i}(x_k,x_i), \\  {\mathcal F}(\{\chi^{k\to i}\}_{k\in\partial i\setminus j}) &= \frac 1{Z^{i\to j}}\tilde {\mathcal F}(\{\chi^{k\to i}\}_{k\in\partial i\setminus j}),
\end{aligned}
\end{equation}
where $Z^{i\to j}$ is the message normalization. We introduce this notation because the RSB treatment is virtually the same whenever the BP equations can be written in this form. In particular, we will use the same approach  for the finite-$\Th$ Sudoku problem and for the WP formulation.

\textbf{One-step RSB.} We use the one-step replica-symmetry-breaking (1RSB) variant of the cavity method to explore the failures of the RS result. The 1RSB Ansatz informally assumes that the solutions are grouped in clusters, and each cluster corresponds to its own BP fixed point. The message on a given edge can then be different from cluster to cluster. Since the edges are all equivalent on a regular graph, this is described by a single probability distribution $\mathcal P(\chi)$ over messages, where the randomness comes from the choice of the cluster. The RS case corresponds to the case where $\mathcal P$ is concentrated on a single message. We introduce $d-1$ messages $\chi_1,\dots \chi_{d-1}$ sampled from $\mathcal P(\chi)$ and we  define the following weight $Z_{\rm msg}$ as
\begin{equation}
    Z_{\rm msg} = \sum_{x,y} \tilde{\mathcal{F}}{(\chi_1,\dots \chi_{d-1})}(x,y)
\end{equation}
and the sum runs over all possible colors. We then reweight $Z_{\rm msg}^{m_{\rm P}}$, where $m_{\rm P}$ is the \textit{Parisi parameter}.

We assume homogeneity of the message, so only the number of incoming messages matters and not the identity of the neighbors, we label them $\chi_1,\dots,\chi_{d-1}$. The distribution is the solution of the fixed-point equation
\begin{equation}
\mathcal P(\chi)=\frac1{\mathcal N}\int\prod_{\ell=1}^{d-1}d\mathcal P(\chi_\ell)\;
Z_{\rm msg}(\chi_1,\dots,\chi_{d-1})^{m_{\rm P}}\;
\delta\big(\chi-\mathcal F(\chi_1,\dots,\chi_{d-1})\big),
\label{eq:fall_1rsb}
\end{equation}
where $\mathcal N$ is a normalization. Eq.~\eqref{eq:fall_1rsb} is a self-consistency condition: $\mathcal P$ is the distribution of the output of $\mathcal F$ (reweighted by $Z_{\rm msg}^{m_{\rm P}}$) when its $d-1$ inputs are themselves distributed according to $\mathcal P$. Since $\mathcal P$ is not known in advance, we solve it by iteration, as one solves a fixed-point equation, using \textit{population dynamics}. A \textit{population} is a list of $N_{\rm pop}$ messages (each one a $q\times q$ array), whose empirical distribution is our current approximation of $\mathcal P$. It is initialized on \textit{hard-fields}, i.e. one component of $\chi$ is $1$ and the others $0$. The update is conceptually done as follows:
\begin{enumerate}
\item Repeat $\lceil \epsilon N_{\rm pop} \rceil$ times: pick $d-1$ messages $\chi_1,\dots,\chi_{d-1}$ uniformly at random in the current population (they play the role of the incoming messages from the $d-1$ children of a node), and compute the new message $\chi_{\rm new}=\mathcal F(\chi_1,\dots,\chi_{d-1})$ and its weight $w=Z_{\rm msg}(\chi_1,\dots,\chi_{d-1})^{m_{\rm P}}$.
\item Build the new population by drawing $\lceil \epsilon N_{\rm pop} \rceil$ messages among these candidates, with probabilities proportional to $w$, and replacing a fraction $\epsilon$ chosen at random of the old population.
\item Repeat until the statistics of the population are stationary.
\end{enumerate}
This algorithm  is standard, see  \cite{mezard2009information, koller2024counting} for more details. From the stationary population, one computes the 1RSB potential $\Psi(m_{\rm P})=\log\mathbb E[Z_i^{m_{\rm P}}]-\frac d2\log\mathbb E[Z_{ij}^{m_{\rm P}}]$, where $\mathbb E$ is the average over messages drawn from the population and $Z_i$, $Z_{ij}$ are the node and edge partition functions (see e.g. Eq. \ref{eq:free_entropy_Z_i_Z_ij}). The internal entropy of a cluster is $s_{\rm int}(m_{\rm P})=\partial_{m_{\rm P}}\Psi$ and the complexity $\Sigma(m_{\rm P})=\Psi-m_{\rm P}\,s_{\rm int}$, which is the entropy of clusters. The problem is considered RS if the population so initialized concentrates on a single message (in which case the complexity is zero). Furthermore, at $m_{\rm P}=1$, $\Psi$ equals the RS entropy. We say that fall colorings are in the dynamical (d1RSB) phase when a population that is not concentrated on a single message exists at $m_{\rm P}=1$ with $\Sigma(1)>0$. If instead $\Sigma(1) < 0$, we search for the largest value of $0\leq m_{\rm P}<1$ such that the complexity is non-negative. If such a value exists the problem is in the static one-step replica symmetry breaking (s1RSB) phase. If no value of $0\leq m_{\rm P} \leq 1$ has a non-negative complexity (or if the RS coloring entropy is negative), we consider that for a typical random $d-$regular graph no fall coloring exists (UNSAT). We do not observe a s1RSB phase in the tested values of $q$ and $d$ (contrary to the standard coloring problem). The results are given in Table~\ref{tab:fall-phases}, together with the known phases of ordinary random colorings~\cite{zdeborova2007phase}. The table contains the pairs $(q,d)$ considered in Table~\ref{tab:table_main}.

Three features of Table~\ref{tab:fall-phases} are worth pointing out. First, the fall constraint rules out the small degrees: $q=5$, $d=5,6$ and $q=4$, $d=4$ are UNSAT even though ordinary colorings are in the RS phase there. Second, within the window where $s_{\rm RS}>0$, fall colorings enter the clustered (d1RSB) phase earlier than ordinary colorings: at $(q,d)=(4,8)$ and from $(q,d)=(5,7)$ to $(q,d)=(5,13)$ ordinary colorings are still RS. Third, the UNSAT entries are consistent with the $(q,d)$ pairs of Table~\ref{tab:critical_rho} for which we could not find a fall coloring with reinforced BP, namely $(4,4)$, $(5,5)$ and $(5,6)$. The pair $(5,13)$, also marked in that table, lies in the d1RSB region. Solvers such as reinforced BP may struggle in this case, as the d1RSB might be accompanied by freezing that is conjectured to cause algorithmic hardness \cite{zdeborova2007phase, zdeborova2008constraint, gamarnik2022disordered}. 

\begin{table}[t]
\centering
\small
\setlength{\tabcolsep}{4pt}

\begin{minipage}[t]{0.47\textwidth}
\centering
\begin{tabular}[t]{ccrcc}
\hline
$q$ & $d$ & $s_{\rm RS}^{\rm fall}$ & Fall & Ordinary \\[3pt]
\hline
3 &  3 & $0.202733$ & RS & RS \\
3 &  4 & $0.154151$ & RS & RS \\
3 &  5 & $0.020411$ & d1RSB & RS (critical) \\
3 &  6 & $-0.149532$ & UNSAT & UNSAT \\
\hline
4 &  4 & $0.000000$ & UNSAT$^\ast$ & RS \\
4 &  5 & $0.184663$ & RS & RS \\
4 &  6 & $0.223144$ & RS & RS \\
4 &  7 & $0.187991$ & RS & RS \\
4 &  8 & $0.111591$ & d1RSB & RS \\
4 &  9 & $0.010640$ & d1RSB & d1RSB \\
4 & 10 & $-0.105489$ & UNSAT & UNSAT \\
\hline
5 &  5 & $-0.399254$ & UNSAT & RS \\
5 &  6 & $-0.025318$ & UNSAT & RS \\
5 &  7 & $0.160362$ & d1RSB & RS \\
5 &  8 & $0.243534$ & d1RSB & RS \\
5 &  9 & $0.264722$ & d1RSB & RS \\
5 & 10 & $0.246030$ & d1RSB & RS \\
5 & 11 & $0.200612$ & d1RSB & RS \\
5 & 12 & $0.136770$ & d1RSB & RS \\
5 & 13 & $0.059961$ & d1RSB & RS \\
5 & 14 & $-0.026112$ & UNSAT & s1RSB \\
\hline
6 &  6 & $-0.916291$ & UNSAT & RS \\
6 &  7 & $-0.383297$ & UNSAT & RS \\
6 &  8 & $-0.068993$ & UNSAT & RS \\
6 &  9 & $0.120504$ & d1RSB & RS \\
6 & 10 & $0.231112$ & d1RSB & RS \\
6 & 11 & $0.288716$ & d1RSB & RS \\
6 & 12 & $0.309226$ & d1RSB & RS \\
\hline
\end{tabular}
\end{minipage}%
\hfill
\begin{minipage}[t]{0.47\textwidth}
\centering
\begin{tabular}[t]{ccrcc}
\hline
$q$ & $d$ & $s_{\rm RS}^{\rm fall}$ & Fall & Ordinary \\[3pt]
\hline
6 & 13 & $0.303015$ & d1RSB & RS \\
6 & 14 & $0.277134$ & d1RSB & RS \\
6 & 15 & $0.236534$ & d1RSB & RS \\
6 & 16 & $0.184779$ & d1RSB & RS \\
6 & 17 & $0.124482$ & d1RSB & RS \\
6 & 18 & $0.057590$ & d1RSB & d1RSB \\
6 & 19 & $-0.014425$ & UNSAT & s1RSB \\
6 & 20 & $-0.090443$ & UNSAT & UNSAT \\
\hline
7 &  7 & $-1.512160$ & UNSAT & RS \\
7 &  8 & $-0.842021$ & UNSAT & RS \\
7 &  9 & $-0.413548$ & UNSAT & RS \\
7 & 10 & $-0.127487$ & UNSAT & RS \\
7 & 11 & $0.065837$ & d1RSB & RS \\
7 & 12 & $0.195049$ & d1RSB & RS \\
7 & 13 & $0.278123$ & d1RSB & RS \\
7 & 14 & $0.327022$ & d1RSB & RS \\
7 & 15 & $0.350054$ & d1RSB & RS \\
7 & 16 & $0.353175$ & d1RSB & RS \\
7 & 17 & $0.340765$ & d1RSB & RS \\
7 & 18 & $0.316109$ & d1RSB & RS \\
7 & 19 & $0.281714$ & d1RSB & RS \\
7 & 20 & $0.239514$ & d1RSB & RS \\
7 & 21 & $0.191024$ & d1RSB & RS \\
7 & 22 & $0.137438$ & d1RSB & RS \\
7 & 23 & $0.079706$ & d1RSB & d1RSB \\
7 & 24 & $0.018589$ & d1RSB & d1RSB \\
7 & 25 & $-0.045301$ & UNSAT & UNSAT \\
\hline
\end{tabular}
\end{minipage}
\caption{RS entropy density $s_{\rm RS}^{\rm fall}$ of fall colorings, Eq.~\eqref{eq:s_RS_fall}, and phase of fall colorings predicted by the cavity method (RS, dynamical 1RSB (d1RSB), or UNSAT), compared with the phase of ordinary random colorings of random $d-$regular graphs~\cite{zdeborova2007phase}. UNSAT$^*$ indicates that $s_{\rm RS}=0$ and that the 1RSB complexity is negative both at $m_{\rm P}=1$ and at $m_{\rm P}=0$.}
\label{tab:fall-phases}
\end{table}

\subsection{Replica symmetry breaking and minimal hint density for Sudoku}\label{app:rsb}

We test the RS description using one-step replica symmetry breaking (1RSB) for two ensembles: the finite-time-horizon BDCM ensemble of Appendix~\ref{app:finiteT} and the static WP ensemble of Appendix~\ref{app:WP_fast_branch}. The finite-$\Th$ calculation illustrates the occurrence of RSB in DD-solvable instances. The WP calculation probes RSB on the fast branch near the fast-to-slow transition. As shown in Appendix~\ref{app:WP_fast_branch}, the static WP ensemble and the fast branch have the same RS cavity equations and free entropy.

\textbf{1RSB cavity equations.} Both BP updates have the form of Eq.~\eqref{eq:G2}. We denote the normalized update by $\mathcal F$ and its normalization by $Z_{\rm msg}$, as given by Eq.~\eqref{eq:BP} for finite $\Th$ and Eq.~\eqref{eq:wp_bp} for WP. We write $\psi$ for the cavity messages in both cases. Their arguments are $(t_i,x_i,t_j,x_j)$ for BDCM and $(x_i,x_j,u_{i\to j},u_{j\to i})$ for WP. The 1RSB order parameter is a distribution
$\mathcal P$ of cavity messages, satisfying (as in \Eq{eq:fall_1rsb})
\begin{equation}
\label{eq:rsb_population}
\mathcal P(\psi)
=
\frac{1}{\mathcal N}
\int \prod_{\ell=1}^{d-1}d\mathcal P(\psi_\ell)\,
Z_{\rm msg}(\{\psi_\ell\})^{m_{\rm P}}\,
\delta (\mathcal F(\{\psi_\ell\})-\psi),
\end{equation}
where $m_{\rm P}$ is the Parisi parameter and $\mathcal N$ normalizes the distribution. In each case the local constraint and the hint weight $e^{\mu\sigma_i}\equiv e^{\mu\indi[i\in V_{\rm hint}]}$ are those of the corresponding RS update, respectively \eqref{eq:BP} and \eqref{eq:wp_bp}. $\{\psi_\ell\}$ indicates the incoming messages needed to update the outgoing message. We estimate solutions of Eq.~\eqref{eq:rsb_population} by population dynamics \cite{mezard2009information, koller2024counting, jankola2026minority} as described in Appendix~\ref{app:additional_results_RSB_coloring}, and determine the dynamical and static transitions in the same way.

\textbf{Conditioned populations at $m_{\rm P}=1$.}
At $m_{\rm P}=1$, the mean message $\bar\psi(s)=\int\mathcal \psi(s)P(\psi)\,d\psi$ satisfies the RS
equation. Here $s$ denotes a boundary state. We can therefore work with populations conditioned on a boundary state,
\begin{equation}
\label{eq:rsb_conditioned_population}
\mathcal P_s(\psi)
=
\frac{\psi(s)}{\bar\psi(s)}\,\mathcal P(\psi),
\qquad \bar\psi(s)>0.
\end{equation}
To update $\mathcal P_s$, we first sample the incoming boundary states from their RS conditional distribution given $s$. We then
draw one message from each corresponding conditioned population and apply $\mathcal F$. In this procedure, the factor $Z_{\rm msg}$ in Eq.~\eqref{eq:rsb_population} cancels against the normalization of the outgoing message $\psi(s)$. The reweighting is thus incorporated into the sampling of each component of the message $\psi$.

\textbf{Energetic 1RSB for finite-$H$.} To estimate the minimum hint density at fixed $H$, we take $\mu\to-\infty$, so that among the configurations compatible with a given cavity boundary, those requiring the fewest hints dominate. We take this limit jointly with $m_{\rm P}\to0$ at fixed
$y=-\mu m_{\rm P}$. This is a standard energetic 1RSB procedure \cite{mezard_cavity_2002,guggiola2015contagious}. We first introduce the energetic 1RSB for the finite $H$ case, and adapt the approach to the static WP in the next subsection. Writing $z_i=(t_i,x_i)$, we introduce the energetic message through 
\begin{equation}
\psi^{i\to j}(z_i,z_j) \asymp \exp\!\left[\mu h^{i\to j}(z_i,z_j)\right], \qquad \min_{z_i,z_j}h^{i\to j}(z_i,z_j)=0, 
\end{equation} 
where $\asymp$ denotes equality to leading exponential order as $\mu\to-\infty$. The minimum is zero because $\psi^{i\to j}$ is normalized. The value $h^{i\to j}(z_i,z_j)$ is the extra number of hints required in the cavity branch when the colors and times at its boundary are fixed to $(z_i,z_j)$.

Substituting this expression into the BP update~\eqref{eq:BP} turns the product of incoming messages into a sum of costs. Since $\mu\rightarrow -\infty$, the least costly compatible assignment dominates the sum over neighbors. The update therefore reads
\begin{equation}
\begin{aligned}
E^{i\to j}(z_i,z_j) &= \indi[t_i=0] + \min_{\textrm{compatible }\, \{z_k\}_{k\in\partial i\setminus j}}
\sum_{k\in\partial i\setminus j}h^{k\to i}(z_k,z_i), \\
\Delta E_{\rm msg} &= \min_{z_i,z_j}E^{i\to j}(z_i,z_j), \qquad
h^{i\to j}(z_i,z_j)=E^{i\to j}(z_i,z_j)-\Delta E_{\rm msg}.
\end{aligned}
\label{eq:energetic_update}
\end{equation}
Here $\indi[t_i=0]$ counts the hint at $i$ if present, and the minimum is over the compatible incoming $(x_k, t_k)$, i.e. the ones that enforce the same proper-coloring and finite-$H$ deduction constraints as the BP update. The subtracted cost $\Delta E_{\rm msg}$ determines the normalization, $Z_{\rm msg}\asymp e^{\mu\Delta E_{\rm msg}}$. Thus, in the 1RSB population update~\eqref{eq:rsb_population}, the new message will be reweighted by $e^{-y\Delta E_{\rm msg}}$.

We consider again the homogeneous case, so that we remove the $i\to j$ superscript. Suppose that the set of energetic messages $\mathcal H$ with non-zero probability of the solution of \eqref{eq:rsb_population} is finite, and let $p_y(h)$ be the probability of a message $h\in\mathcal H$. Each tuple of incoming messages $\mathbf h=(h_1,\ldots,h_{d-1})$ determines both an outgoing energetic message $\mathcal F_{\rm e}(\mathbf h)$ and a cost shift $\Delta E_{\rm msg}(\mathbf h)$ through the update above. The probabilities therefore satisfy \begin{equation}
\label{eq:rsb_energetic_probabilities} p_y(h)=\frac{1}{\mathcal N_y} \sum_{\mathbf h\in\mathcal H^{d-1}} \left[\prod_{\ell=1}^{d-1}p_y(h_\ell)\right] e^{-y\Delta E_{\rm msg}(\mathbf h)} \indi\!\left[\mathcal F_{\rm e}(\mathbf h)=h\right], \qquad h\in\mathcal H, \end{equation}
where $\mathcal N_y$ is the normalization. Thus, to update $p_y(h)$, we sum the reweighted probabilities of all incoming tuples that produce the outgoing $h$. We solve these finite fixed-point equations directly.

The node and edge contributions follow by the same procedure:
\begin{align} 
\Delta E_{\rm fac} (h_1, \hdots, h_d)&=\min_{\textrm{compatible} \,z_i,\{z_k\}_{k=1}^d} \left[\indi[t_i=0]+\sum_{k=1}^d h_k(z_k,z_i)\right],
\label{eq:E_fac}
\\
\Delta E_{\rm var}(h_1, h_2) &=\min_{z_i,z_j:\,x_i\ne x_j} \left[h_1(z_i,z_j)+h_2(z_j,z_i)\right].
\label{eq:E_var}
\end{align}
Consequently, $Z_{\rm fac}\asymp e^{\mu\Delta E_{\rm fac}}$ and $Z_{\rm var}\asymp e^{\mu\Delta E_{\rm var}}$. Substituting these expressions into the 1RSB potential gives \begin{align} \Psi_{\rm e}(y) &=\ln\mathbb E_y[e^{-y\Delta E_{\rm fac}}] -\frac d2\ln\mathbb E_y[e^{-y\Delta E_{\rm var}}],\\ \rho_{\rm e}(y)&=-\partial_y\Psi_{\rm e}(y), \qquad \Sigma_{\rm e}(y)=\Psi_{\rm e}(y)+y\rho_{\rm e}(y), \end{align} where the expectations are finite sums over independent incoming messages with probability $p_y(h)$. The energetic 1RSB prediction for the minimum hint density then is $\rho_{\rm min}^{\rm 1RSB}(y_{\rm s})$, where $y_s$ is chosen such that $\Sigma_{\rm e}(y_{\rm s})=0$.

It remains to specify the family of messages $\mathcal H$ used in Eq.~\eqref{eq:rsb_energetic_probabilities}. If we impose color symmetry on each message, as in the RS calculation (Appendix~\ref{app:finiteT}), the update~\eqref{eq:energetic_update} is the same for every proper pair of boundary colors $x_i\ne x_j$. An energetic message can then be written as an $(H+1)\times(H+1)$ table $h(t,\tau)$: each entry gives the extra hint cost when $i$ is colored at time $t$ and $j$ at time $\tau$. The sum over incoming messages in \eqref{eq:rsb_energetic_probabilities} can sometimes be simplified. Indeed, only tables produced by the update  $\mathcal F_{\rm e}(\bm h)$ need to be retained. Moreover, distinct tables can play the same role in the update of the probabilities, which can simplify the sum over $\mathbf h \in \mathcal{H}^{d-1}$. For example, if hinting $i$ already attains the minimum cost, activating it later cannot lower the cost or help its neighbor be colored. The precise costs of these later activations therefore need not be retained. More generally, we group messages into \emph{types} such that replacing an incoming message by another of the same type leaves both the outgoing type and the shift $\Delta E_{\rm msg}$ unchanged. Equation \eqref{eq:rsb_energetic_probabilities} can then be written as a sum over tuples of types, using the total probability of each type. Let $\mathcal T$ denote the set of types and $p_y(U)=\sum_{h\in U}p_y(h)$ the probability of type $U$. For each $U\in\mathcal T$, choose a representative cost table $h_U$. Given incoming types $\bm U=(U_1,\ldots,U_{d-1})$, let $\mathcal F_{\mathcal T}(\bm U)$ be the type obtained by applying the energetic update to their representatives. By equivalence, neither this outgoing type nor the cost shift $\Delta E_{\rm msg}(\bm U)$ depends on the choice of representatives. Summing Eq.~\eqref{eq:rsb_energetic_probabilities} over the messages in $U$ therefore gives
\begin{equation}\label{eq:rsb_energetic_probabilities_types}
 p_y(U)=\frac{1}{\mathcal N_y}
 \sum_{\bm U\in\mathcal T^{d-1}}
 \left[\prod_{k=1}^{d-1}p_y(U_k)\right]
 e^{-y\Delta E_{\rm msg}(\bm U)}
 \indi\!\left[\mathcal F_{\mathcal T}(\bm U)=U\right].
\end{equation}

The node and edge shifts can likewise be evaluated using any representative of each incoming type:
\begin{align}
 \Delta E_{\rm fac}(U_1,\ldots,U_d)
 &=\min_{\text{compatible }z_i,\{z_k\}_{k=1}^d}
 \left[\indi[t_i=0]+\sum_{k=1}^d h_{U_k}(t_k,t_i)\right],
 \\
 \Delta E_{\rm var}(U,V)
 &=\min_{t,\tau}
 \left[h_U(t,\tau)+h_V(\tau,t)\right].
\end{align}
The averages in $\Psi_{\rm e}(y)$ can be taken directly over types, with weights $\prod_{k=1}^d p_y(U_k)$ and $p_y(U)p_y(V)$, respectively. In the color-symmetric calculation, the update closes on the temporal types $B_0,\ldots,B_H$ and $A_0,\ldots,A_{H-1}$ (defined below). Under this assumption the neighboring colors can be chosen to cover the required $q-1$ colors without changing the incoming costs. One can then show that the resulting energetic calculation gives exactly the bootstrap-percolation prediction with threshold $q-1$~\cite{guggiola2015contagious}. We now specify what the different $A$ and $B$ mean in this case. For $B_t$, the branch attains its minimum cost without help from $j$, and $t$ is the earliest time at which $i$ can then be active. For $A_t$, the parent $j$ must be active by time $t$ for the branch to attain its minimum cost; otherwise one extra hint is needed. Table~\ref{tab:energetic_update_example} illustrates this reduction for $q=d=3$ and $H=1$. The six unordered pairs of incoming types produce five distinct outgoing cost tables, three of which belong to type $B_0$. 

\begin{table}[t]
\centering
\begin{tabular}{cc|cccc|cc}
\hline
\multicolumn{2}{c|}{Incoming types}
 & \multicolumn{4}{c|}{$E^{i\to j}(t_i,t_j)$}
 & $\Delta E_{\rm msg}$ & Outgoing type \\
 & & $(0,0)$ & $(0,1)$ & $(1,0)$ & $(1,1)$ & & \\
\hline
$B_0$ & $B_0$ & 1 & 1 & 0 & 0 & 0 & $B_1$ \\
$B_0$ & $B_1$ & 1 & 1 & 0 & 1 & 0 & $A_0$ \\
$B_1$ & $B_1$ & 1 & 1 & 1 & 2 & 1 & $B_0$ \\
$A_0$ & $B_0$ & 1 & 1 & 1 & 1 & 1 & $B_0$ \\
$A_0$ & $B_1$ & 1 & 1 & 1 & 2 & 1 & $B_0$ \\
$A_0$ & $A_0$ & 1 & 1 & 2 & 2 & 1 & $B_0$ \\
\hline
\end{tabular}
\caption{Energetic update for the color-symmetric version with $d=3$,
$q=3$, and $H=1$. Hints have time $0$; all other vertices must
activate at time $1$. For each pair of incoming message types,
$E^{i\to j}(t_i,t_j)$ is the minimum additional hint cost when
$t_i$ and $t_j$ are fixed and the times and colors of the other neighbors are chosen to minimize the cost, subject to the DD constraint. The row minimum is $\Delta E_{\rm msg}$; subtracting it from each entry gives the normalized message $h^{i\to j}$.}
\label{tab:energetic_update_example}
\end{table}

Below we will explicitly show that using this color symmetric construction can give an incorrect prediction for the minimum hint density. Still, in this color-symmetric case, one temporal type suffices because the time table is the same for every pair of colors $(x_i, x_j)$. On the other hand, in the general case, fixing $(x_i,x_j)=(a,b)$ selects only one of $q(q-1)$ time tables within the same (energetic) message. We must keep track of two things: how many extra hints this choice of colors costs, and how the response depends on the time at which the parent is colored. For each proper color pair $(a,b)$, we therefore write the $h$ as follows 
\begin{equation}
h(t,a,\tau,b)=\kappa_{ab}+\widetilde h_{ab}(t,\tau), \qquad \kappa_{ab}=\min_{t,\tau}h(t,a,\tau,b).
\end{equation}
The offset $\kappa_{ab}$ compares different choices of colors: since the full message is normalized, $\min_{a\ne b}\kappa_{ab}=0$. The table $\widetilde h_{ab}$ compares different choices of times \emph{at fixed colors} and is summarized by a temporal type as above that we denote here by $\theta_{ab}$. For example, an entry $(\kappa_{ab},\theta_{ab})=(1,A_t)$ means that fixing the colors to $(a,b)$ costs at least one extra hint. This cost is attained if $j$ is colored by time $t$; otherwise a second extra hint is needed. The type of the whole message is thus the array 
\begin{equation}
\Theta=\bigl(\Theta_{ab}\bigr)_{a\ne b}, \qquad \Theta_{ab}=(\kappa_{ab},\theta_{ab}). 
\end{equation}
Two messages belong to the same type when these arrays agree, even if their exact-time tables differ. Each incoming message contributes one such array to the update, so the recursion is over probabilities $p_y(\Theta)$ of whole arrays. At fixed $H$, the set of temporal types is finite. To obtain a finite set of arrays, we must also control the offsets, for which we have no general bound. We introduce a cutoff $C$: after each update, a pair with $\kappa_{ab}\leq C$ retains its offset and type, whereas a pair with $\kappa_{ab}>C$ is marked unavailable ($\Theta_{ab}=\infty$). Thus, a pair above the cutoff cannot be used in the next update; its cost is not rounded down to $C$. We construct the family from two kinds of initial arrays. For each temporal type $\theta$, we include the homogeneous array $\Theta_{ab}=(0,\theta)$ for all $a\ne b$. For each choice of root color $a_0$, we also include its fixed-color counterpart, 
\begin{equation}
\Theta_{ab}= \begin{cases} (0,\theta), & a=a_0,\\ \infty, & a\ne a_0, \end{cases} \qquad a\ne b .
\end{equation}
Starting from these arrays, we apply the energetic update to every admissible tuple of $d-1$ incoming types, apply the cutoff, and add the resulting array if it is new. Iterating until no new array appears gives the family reachable from the initial arrays. This family is closed under the capped update, but closure alone does not imply that the cutoff leaves the predicted minimum density unchanged. Even with the cutoff, the family can be prohibitively large: before imposing normalization and reachability, there are $\bigl[1+(C+1)(2H+1)\bigr]^{q(q-1)}$ possible arrays. Thus, we do not have numerically solvable equations for each $q,d$ and $H$ value. We leave the question of whether a smaller family of types can represent the uncapped update and of the exactness of the cutoff approach for future work.

\textbf{Energetic 1RSB for static WP.}
We also consider the minimum hint density in the ensemble of fully forced WP fixed points of Appendix~\ref{app:WP_fast_branch}. We take the same energetic limit as at finite $H$, but replace the times by the two directed warnings. Writing $(a,b)=(x_i,x_j)$ and $(u,v)=(u_{i\to j},u_{j\to i})$, the energetic message is defined by
\begin{equation}
  \tilde\psi^{i\to j}(a,b;u,v)
  \asymp \exp\!\left[\mu h_{ab}^{uv}\right].
\end{equation}
For each proper color pair $a\ne b$, only three entries can be finite. We call $uv$ a \textit{sector}. In sector $01$, vertex $i$ needs the warning from $j$ to be forced. In sectors $10$ and $11$, vertex $i$ is forced without $j$; the two sectors distinguish whether $j$ also sends a warning. This distinction matters because the warning from $j$ can affect what $i$ sends to its \emph{other} neighbors. Sector $00$ is incompatible with full forcing.

Taking the energetic limit of Eq.~\eqref{eq:wp_bp} gives the local update
\begin{equation}
 E_{ab}^{uv}
 =
 \min_{\substack{
   \sigma_i,\{x_k,r_k,s_k\}_{k\in\partial i\setminus j}\\
   x_k\ne a,\;\mathcal B_i=1}}
 \left[
   \sigma_i+
   \sum_{k\in\partial i\setminus j}(h_k)_{x_k a}^{r_k s_k}
 \right],
 \qquad
 (r_k,s_k)=(u_{k\to i},u_{i\to k}).
\end{equation}
Here $\mathcal B_i$ is evaluated at the fixed boundary values $(a,b;u,v)$. Thus the minimization chooses whether to hint $i$ and how to assign the other incident warnings, subject to the WP update and full forcing at $i$. An infeasible sector has cost $+\infty$. The normalization is common to the entire message:
\begin{equation}
 \Delta E_{\rm msg}
 =\min_{\substack{a\ne b\\uv\in\{01,10,11\}}} E_{ab}^{uv},
 \qquad
 h_{ab}^{uv}=E_{ab}^{uv}-\Delta E_{\rm msg}.
\end{equation}
In particular, normalizing each color pair separately would discard the extra cost of imposing one pair rather than another.

We compare two message families. In the color-symmetric family, every proper color pair shares the same triplet $(h^{01},h^{10},h^{11})$. We start from the three triplets with one zero entry and two infinite entries. In the full family, one message retains the triplets for \emph{all} proper color pairs simultaneously, giving $3q(q-1)$ entries. We start from messages with a fixed root color and use a cutoff $C$. After normalization, each entry with cost greater than $C$ is set to $+\infty$. The cutoff acts on individual warning sectors:
for a given color pair, one sector can be discarded while another remains available. Both families use the same WP constraint, including the requirement that incoming warnings cover distinct colors. We apply the update to all admissible tuples of $d-1$ incoming messages and add each new output until the family is closed. We then solve Eq.~\eqref{eq:rsb_energetic_probabilities} on this family with weight $e^{-y\Delta E_{\rm msg}}$. The node and edge shifts are obtained by the same minimization as previously. The zero-complexity criterion now estimates the minimum hint density of the static WP ensemble within the capped calculation. We recall that we do not impose that the fully forced fixed point be reached by iterating WP from the hints. Thus, its minimum density therefore does not need to coincide with that of DD-solvable instances.

\textbf{1RSB and minimal $\rho$ in the finite-$H$ case.} 
Table~\ref{tab:q4d7_finite_T_thresholds} gives the RS zero-entropy densities corresponding to Figure~\ref{fig:entropy_vs_rho}, together with the dynamical and static 1RSB thresholds. At the dynamical transition the solutions cluster while the entropy retains its RS value; at the static transition the measure condenses. This is done only for $H=1,2,3$ as the population dynamics become numerically expensive for larger $H$.

\begin{table}[t]
\centering
\begin{tabular}{crrr}
\hline
$H$ & $\rho_{\min}^{\rm RS}$ & $\rho_{\rm s1RSB}$ & $\rho_{\rm d1RSB}$ \\
\hline
1 & $0.3948$ & $0.3963(8)$&$0.4285(2)$ \\
2 & $0.27157$ & $0.2726(7)$ &$0.30539(8)$ \\
3 & $0.21533$ & $0.216(4)$&$0.24671(7)$ \\
\hline
\end{tabular}
\caption{Finite-time thresholds for $q=4$, $d=7$.
The RS minimum density is in this case the zero of the RS entropy. Dynamical and static 1RSB thresholds are estimated using population dynamics. For each threshold, we report the midpoint of the final density bracket $[\rho_-,\rho_+]$, whose lower and upper endpoints delimit the corresponding transition. The uncertainty in parentheses is $(\rho_+-\rho_-)/2$ and excludes finite-population and finite-iteration effects.}
\label{tab:q4d7_finite_T_thresholds}
\end{table}

The presence of the s1RSB phase indicates that the RS prediction of the minimal hint density for a given $H$ has to be corrected. In particular, the RS entropy corresponds to an upper-bound to the exact entropy \cite{jankola2026minority}. This explains the discrepancy of our results with the minimal density of active sites leading to the activation of the full graph obtained for bootstrap percolation \cite{guggiola2015contagious}. Indeed, the bootstrap percolation dynamics only considers active and inactive nodes, and an inactive node becomes active if $l$ of its neighbors are active. Every hint set that succeeds under DD also activates the graph under bootstrap percolation with threshold $q-1$: DD requires $q-1$ distinct earlier colors, whereas bootstrap percolation requires only $q-1$ earlier activated  neighbors. At the same number of update rounds, the bootstrap-percolation minimum is therefore a lower bound on the (DD-solvable) Sudoku minimum. The two RS estimates need not respect this ordering. For instance, for $k=2, d=3, H=1$, \cite{guggiola2015contagious} reports a minimal density of $0.4223$ at the RS level, while our result for $q-1=2$ gives a minimal hint density of $0.4108$. The static transition happens at $\rho_{\rm{s1RSB}}=0.4269(2)$, above the minimal density predicted by bootstrap percolation. Thus, by the time the two RS predictions appear to violate the bound, the RS entropy of the Sudoku ensemble is already incorrect. A similar phenomenon appears for different values of $q,d$ and $H$. For $(q,d)=(4,7)$ shown in Table~\ref{tab:q4d7_finite_T_thresholds}, the estimated static thresholds are close to the corresponding RS minimum hint densities for all three horizons. For $H=3$, the error on $\rho_{\rm s1RSB}$ (due to the size of the population and fluctuations) overlaps $\rho_{\min}^{\rm RS}$, so our result does not distinguish a narrow condensed phase from a direct transition from the clustered phase to UNSAT, as occurs in locked constraint satisfaction problems~\cite{zdeborova2008constraint}.

We test whether the color-symmetric messages (i.e. using Eq. \eqref{eq:th_uniform_messages}) reproduce the minimum hint density by comparing them with the color-dependent 1RSB messages (using the update Eq. \eqref{eq:BP}) at $H=1$. For each fixed $\mu$, we vary $m_{\rm P}$ to locate the zero of the complexity in the RSB phase, $\Sigma(m_{\rm s},\mu)=0$, and record the corresponding density $\rho(m_{\rm s},\mu)$. We repeat this procedure for increasingly negative $\mu$ to probe the approach to the minimum density. For $(q,d)=(3,3)$, the full and color-symmetric 1RSB calculations agree within numerical precision over the tested range of $\mu$. For the smallest $\mu=-50$, we obtain $\rho=0.4253(7)$ for the full calculation and $\rho=0.4252(7)$ for the color-symmetric version. Their evolution with decreasing $\mu$ is consistent with a limiting density of $0.4243$, the energetic 1RSB prediction for one round of bootstrap percolation~\cite{guggiola2015contagious}. For $(q,d)=(3,4)$, the two calculations give distinct densities: the color-symmetric calculation gives $\rho=0.3643(9)$ at $\mu=-57.5$, whereas the full calculation gives $\rho=0.377(3)$ at $\mu=-40$. The first is compatible with the bootstrap percolation value of $0.3638$, while the second is not. Thus, retaining the colors has no discernible effect on the estimated minimum for $d=3$, but gives a higher estimate for $d=4$. Moreover, our full energetic computation with a cutoff $C=1$ introduced in the previous subsection gives $\rho_{\rm min}^{1RSB}\approx 0.3765$. While this color-aware energetic calculation with a cutoff is compatible with the finite $\mu$ and $m_{\rm P}$ calculations, extending it to larger values of $q$, $d$ or $\Th$ proved difficult, as our method to construct the family $\mathcal H$ grows fast even with the cutoff $C$.

\textbf{1RSB and minimal $\rho$ of the WP formulation.} We locate the onset of a nontrivial population with the conditioned $m_{\rm P}=1$ solver. The population size per active conditioning state is $5000$ for $q=3$, $2000$ for $q=4$, and $800$ for $q=5$. Each run at a new $\mu$ starts from a new hard-message population. We use a replacement fraction of $0.25$ and perform up to $10^4$ iterations. If the population did not collapse to the RS solution by then, we classify the associated density as having a non-trivial 1RSB solution. In that case, the RS predictions discussed above might not hold. 

For most parameter pairs with a depth transition in Table~\ref{tab:wp_d1rsb_thresholds}, a nontrivial WP population is detected only below $\rho_{\rm c}$. In particular, this is the case for both $(4,5)$ and $(4,7)$ studied in the main text. Exceptions include $(3,5)$, where the WP threshold lies above $\rho_{\rm c}$, as well as $(4,9)$ and $(5,14)$, where ordinary coloring already exhibits RSB at $\rho=1$.

For the $q=d$ case, we found that there is no deep reasoning phase. Thus, analyzing the minimal hint density in these cases can be done via the analysis of the fast branch, or the static WP formulation. For the $q=d=3$ case, \cite{dippel2025playing} proved that the minimal hint density is at most $1/3+o(1)$ asymptotically almost surely, and they conjecture that the exact minimal hint density is $1/4$ (for $q=d$, DD recovers every unique completion~\cite{mozhdeh2005defining}). The RS formulation of the fast branch recovers this $1/4$ exactly (see Table \ref{tab:critical_rho}). Moreover, this prediction is robust to RSB. As indicated in Table~\ref{tab:wp_d1rsb_thresholds}, the whole range $\rho\in ]1/4,1]$ is replica symmetric, and dynamical replica symmetry breaking appears only exactly at the point $\rho=1/4$. More precisely, we did not resolve a nontrivial $m_{\rm P}=1$ population at finite $\mu$. Convergence towards RS becomes slow as $\rho$ approaches $1/4$ from above. Both the color-symmetric energetic calculation and the color-dependent calculation with $C=1$ give a minimum density consistent with $1/4$. This provides strong evidence for the conjecture proposed by \cite{dippel2025playing}.

For the $q=d=4$ case on the other hand, the color-symmetric and color-dependent RSB calculations do not match, similarly to the finite $H$ case. The color-symmetric energetic RSB calculation again predicts $1/3$ (the bootstrap percolation result for $l=3$). In contrast, the RS calculation predicts $0.3342$.  In the color-dependent finite-$\mu$ calculation, our lowest reliable density is $0.342(2)$ at $\mu=-160$ and $m_{\rm P}=0.0625$. The complexity there is still positive, $\Sigma=0.10(2)$, so this point does not locate the minimum. The energetic calculation gives $\rho=0.337(6)$ and $\Sigma=0.05(8)$ at $y=15$. Here the complexity is compatible with zero, but the density does not resolve a difference from $1/3$. The quoted uncertainties are standard deviations of repeated measurements after equilibration within a single run. Our estimates for both cases are very noisy, as solving the finite $\mu$ population dynamics in this case leaves large fluctuations, in addition to the need to scan over large negative $\mu$ and small $m_{\rm P}$. Similarly, the family of messages to consider for the energetic static case is too large, so that we needed to approximate the probabilities in \eqref{eq:rsb_energetic_probabilities_types} by a finite population. We leave for future work a better estimation of these values, as well as the analysis of other $q, d$ values.

\begin{table}[t]
\centering
\begin{tabular}{cccc}
\hline
$q$ & $d$ & $\rho_{\rm c}$ & $\rho_{\rm d1RSB}^{\rm WP}$ \\
\hline
3 & 3 & -- & $1/4^{**}$ \\
3 & 4 & $0.2299$ & $0.03982(6)$ \\
3 & 5 & $0.1107$  & $0.2814(2)$ \\
\hline
4 & 4 & -- & $0.35272(3)$ \\
4 & 5 & $0.4638$ & $0.19684(5)$ \\
4 & 6 & $0.3710$ & $0.0752(1)$ \\
4 & 7 & $0.2705$ & $0.04603(9)$ \\
4 & 8 & $0.2029$ & $0.09218(9)$ \\
4 & 9 & $0.1575 $ & $1^*$ \\
\hline
5 & 5 & -- & $0.439(1)$ \\
5 & 6 & $0.5528$ & $0.33(2)$ \\
5 & 7 & $0.5392$ & $0.19(4)$ \\ 
5 & 8 & $0.4730$ &$0.1108(2)$ \\
5 & 9 & $0.3922$ & $0.0638(9)$\\
5 & 10 & $0.3270$ & $0.049(2)$\\
5 & 11 & $0.2757$ & $0.08(6)$\\
5 & 12 & $0.2354$ & $0.1157(1)$\\
5 & 13 & $0.2034$ & $0.37239(6)$\\
5 & 14 & $0.1779$ & $1^*$\\
\hline
\end{tabular}
\caption{Shallow-to-deep transition densities $\rho_{\rm c}$ from
Table~\ref{tab:table_main} and numerical estimates of $\rho_{\rm d1RSB}^{\rm WP}$, the density marking the onset of a nontrivial $m_{\rm P}=1$ population for the static WP formulation. The central values are rounded bracket midpoints. The uncertainties in parentheses indicate the rounded half-widths of the numerical brackets. $1^*$ indicates that ordinary coloring already exhibits 1RSB at $\rho=1$ (see Table \ref{tab:fall-phases}). $1/4^{**}$ comes from the energetic 1RSB calculation discussed above for $q=d=3$.}
\label{tab:wp_d1rsb_thresholds}
\end{table}

\textbf{The RS formulation fails when the graph is not colorable. }
The applicability of the cavity solution also depends on the colorability of the underlying graph. For example, a uniformly
random $6-$regular graph is not $3-$colorable with high probability \cite{krzkakala2004threshold, zdeborova2007phase, shi2007colouring}. For $q=3$, $d=6$ there is therefore no typical Sudoku ensemble, irrespective of the hint density. We find a positive entropy from our RS solution at large hint density, but this solution is unphysical. Instead, the measured 1RSB complexity is negative at both $m_{\rm P}=0$ and $m_{\rm P}=1$ throughout the sampled density range, consistent with the known uncolorability. This is a limitation of the RS coloring calculation, separate from the transition in deduction depth on colorable graphs.

\section{Defining and strong defining sets on \texorpdfstring{$d-$}{d-}regular graphs}\label{app:app_H}
We give some more details about the difference between defining and strong defining sets on $d-$regular graphs (using the graph coloring terminology of \cite{farr1994problems,mahmoodian1997defining,mahmoodian1999defining,mozhdeh2005defining,cambie2024bounds,mahmoodian1998defining,farr2026forced}). 

\textbf{Defining sets are strong for $d\leq q$.}
For $q\geq d+2$, every vertex admits at least two possible colors even when all its neighbors' colors are fixed, so every vertex must be a hint. For $q=d+1$, if the neighbors of an unhinted vertex fail to display all $q-1$ other colors in the full coloring, that vertex admits at least two possible colors, contradicting uniqueness. Thus every unhinted vertex sees each of the other colors exactly once. If two unhinted vertices were adjacent, swapping their colors would give a second proper completion. Hence all neighbors of every unhinted vertex are hints, and DD completes the coloring in the first round. For $d=q$, every defining set is strong~\cite{mozhdeh2005defining}.

\textbf{A counterexample for the  $d>q$ case: building a defining set that is not strong.}
We give an explicit example of a Sudoku whose partial coloring admits a unique proper extension that DD fails to recover. Using the graph-coloring terminology, we now show that there exists a defining set that is not a strong defining set. We operate as follows. We consider a large random $d-$regular graph $G$. We select an edge with endpoints $u$ and $v$ and consider two cycles with an odd number of nodes that share exactly this edge and its endpoints. We can restrict ourselves to pairs of cycles such that every edge of $G$ joining two of their nodes connects consecutive nodes on one of the cycles. For fixed $d\geq 3$, cycles with an odd number of nodes occur with high probability in random $d-$regular graphs~\cite{mckay2004short}. We consider $q<d$ colors and take $q$ so that  $d<d_{\rm unsat}(q)$, where $d_{\rm unsat}(q)$ is the predicted degree at which typical random regular graphs become uncolorable with $q$ colors~\cite{zdeborova2007phase}. For instance, we can take $q=5$ and $d=6$. After having chosen an appropriate  proper coloring (see below) of the sampled graph we reveal all the colors of all nodes except those on the two cycles. We chose the colors of the nodes that are not on the cycles so that the allowed colors are $\{1,2\}$ on the first cycle except at $u$, and $\{1,3\}$ on the second cycle except at $v$. Thus $u$ has allowed colors $\{1,3\}$ and $v$ has allowed colors $\{1,2\}$. For $q=5$, the hinted neighbors of a node with allowed colors $\{1,2\}$ display exactly the colors $\{3,4,5\}$, and those of a node with allowed colors $\{1,3\}$ display exactly $\{2,4,5\}$. If $u$ had color $1$, the first cycle would have to be colored using only colors $1$ and $2$, which is impossible because it has an odd number of nodes. The same argument on the second cycle rules out color $1$ at $v$. Hence $u$ has color $3$ and $v$ has color $2$, and the remaining colors are uniquely determined by alternation along the two cycles. Every unrevealed node initially has two allowed colors, so DD makes no deduction. Still, revealing the color of either endpoint $u$ or $v$  (or of any other node on either cycle) makes the defining set strong. For instance, if we reveal that $u=3$, then DD is able to determine all the rest of the nodes. On a graph with $N$ nodes, adding this extra hint raises the hint density by only $1/N$, which vanishes in the thermodynamic limit. Now suppose that analogous examples could be constructed at hint densities approaching $\rho_{\rm min}$, the limiting minimum hint density for DD-solvable Sudokus. If a sub-extensive number of additional hints sufficed to make these examples DD-solvable, their hint density would still converge to $\rho_{\rm min}$ after adding those hints. 

In practice, once a graph is sampled we check that we can find these motifs and that for each motif we can find a proper coloring of the graph whose hints give the allowed colors described above. In the next section we show that Belief Propagation can actually recover this unique color, while DD can not. 

\textbf{Belief Propagation reconstructs this coloring  pattern.}
 We use replica-symmetric belief propagation (RS BP) to estimate the number of proper colorings compatible with the original hints in the two-cycle construction. Since the completion is unique, the exact coloring entropy is zero. We want to check if RS BP can recover this unique proper coloring. We initialize the cavity messages uniformly over the colors allowed by the hints and check whether the Bethe entropy approaches zero and whether the messages develop hard fields. We then compute the marginal probability distribution of the color at each node and check whether it concentrates on the correct color. If this happens at every node, selecting the most probable color at each node allows RS BP to recover the full coloring in a setting where DD makes no deduction.

We focus on the two-cycle pattern described above. We denote by $T=\{t_1,\ldots,t_{n_T}\}$ and $B=\{b_1,\ldots,b_{n_B}\}$ the nodes on the two cycles, excluding the shared endpoints $u$ and $v$. In each set, the nodes are indexed in order along the path from $u$ to $v$ (so $t_1$ will be near $u$ and $t_{n_T}$ near $v$, for instance). In practice, we sample a random $d-$regular graph with $N$ nodes and search for this pattern. For the BP calculation, the colors outside the pattern are fixed (they are the hints) and do not matter, and their effect is to determine the allowed colors at each node. The hinted neighbors of each node in $T\cup\{v\}$ display exactly the colors $\{3,\ldots,q\}$, leaving $\{1,2\}$ available. The hinted neighbors of each node in $B\cup\{u\}$ display exactly the colors $\{2,4,\ldots,q\}$, leaving $\{1,3\}$ available. As shown above, these lists admit a unique completion, so the exact coloring entropy is zero. To write the BP recursion, we can therefore restrict the graph to $V_{\rm example}=T\cup B\cup\{u,v\}$ and the edges of the two cycles, including the shared edge $(u,v)$. For each directed edge $i\to j$ in this graph, $\psi^{i\to j}(x)$ is the cavity probability that node $i$ takes color $x$ when the connection to  $j$ is cut (for every $i,j\in V_{\rm example}$, with $i,j$ an edge of the graph). Of course the color $x$ can take values only on the list of admissible colors. The cavity probabilities are given by
\begin{equation}\label{eq:H1}
    \psi^{i\to j}(x) \propto \prod_{\substack{k\in \partial i\setminus\{j\}\\ k\in V_{\rm example}}} \bigl(1-\psi^{k\to i}(x)\bigr)
    \quad \text{for all } x\in C_i,
\end{equation}
where $\partial i$ is the set of neighbors of $i$ and $C_i$ is the set of colors admissible at $i$ (for instance, $C_u=\{1,3\}$). The messages are zero for colors outside $C_i$.

We denote by $\psi_i(x)$ the marginal probability that node $i$ takes color $x$ and write it in terms of the BP messages as
\begin{equation}
    \psi_i(x) \propto \prod_{\substack{j\in \partial i\\ j\in V_{\rm example}}} \bigl(1-\psi^{j\to i}(x)\bigr)
    \quad \text{for all } x\in C_i,
\end{equation}
with $\psi_i(x)=0$ for colors outside $C_i$. At each iteration, both messages and marginals are normalized to one over $C_i$.

We then iterate the recursion in \Eq{eq:H1} using a fixed-point solver with damping. We initialize the messages uniformly over the admissible colors by setting $\psi^{i\to j}(x)=\frac{1}{|C_i|}$ for every directed edge $i\to j$ in the pattern and every $x\in C_i$. This initialization thus uses only the information provided by the hints. If the marginal at each node concentrates on a single color as BP iterates and these colors form a proper coloring, then BP recovers the unique completion even though DD makes no deduction.
The Bethe estimate of the total coloring entropy is given by
\begin{equation}
  N\Phi =\sum_{i\in V_{\rm example}} \log\!\left[\sum_{x\in C_i} \prod_{\substack{j\in\partial i\\j\in V_{\rm example}}} \bigl(1-\psi^{j\to i}(x)\bigr)\right] - \sum_{\substack{\{i,j\}\in E(G)\\i,j\in V_{\rm example}}} \log\!\left[\sum_{\substack{x\in C_i,\;y\in C_j\\x\ne y}} \psi^{i\to j}(x)\,\psi^{j\to i}(y)\right]
\end{equation}
Here $\Phi$ is the Bethe estimate of the coloring entropy density, and $N\Phi$ is the corresponding total Bethe entropy. We check whether $N\Phi$ is compatible with zero. In practice, we sample random $d-$regular graphs with up to $5\times10^6$ nodes and search for these motifs. Once the allowed colors are fixed, the reduced BP recursion depends only on the lengths of the two cycles and is the same for different values of $q$ and $d$. For each pair of cycle lengths, we iterate \Eq{eq:H1} with damping and monitor the largest change in the messages proposed by a BP update. As the iterations proceed, this change decreases and $N\Phi$ approaches zero for all the motifs tested. At the same time, the marginal at each node approaches a hard field on the correct color. In particular, with $\ell$ indexing the nodes along each path from $u$ to $v$, we find
\begin{equation}
\begin{aligned}
\psi_u(3)&\to 1, & \psi_v(2)&\to 1,\
\psi_{t_\ell}(1)&\to 1, & \psi_{b_\ell}(1)&\to 1 \qquad \text{for odd }\ell,\
\psi_{t_\ell}(2)&\to 1, & \psi_{b_\ell}(3)&\to 1 \qquad \text{for even }\ell.
\end{aligned}
\end{equation}
Selecting the most probable color at each node thus recovers the unique completion from the original hints, for which DD makes no deduction.

\clearpage
\bibliography{main/bib}

\end{document}